\documentclass[11pt,letterpaper]{article}

\usepackage[margin=1in]{geometry}
\usepackage[T1]{fontenc}
\usepackage{mathpazo}
\usepackage{amsmath,amssymb,amsthm,mathtools}
\usepackage{thm-restate}
\usepackage{booktabs}
\usepackage{enumitem}
\usepackage{float}
\usepackage{microtype}
\usepackage{xcolor}
\usepackage{nicefrac}
\usepackage[style=alphabetic,natbib=true,maxalphanames=9,minalphanames=3,maxcitenames=9,mincitenames=3,maxbibnames=99]{biblatex}
\AtBeginBibliography{\sloppy}
\usepackage{tikz}
\usetikzlibrary{arrows.meta,backgrounds,fit,positioning}
\usepackage[colorlinks=true,linkcolor=blue!45!black,citecolor=blue!45!black,urlcolor=blue!55!black]{hyperref}

\usepackage[nameinlink,capitalize,noabbrev]{cleveref}

\allowdisplaybreaks

\newtheorem{theorem}{Theorem}
\newtheorem{lemma}{Lemma}
\newtheorem{corollary}{Corollary}
\newtheorem{proposition}{Proposition}
\newtheorem{claim}{Claim}
\crefname{claim}{Claim}{Claims}
\theoremstyle{definition}
\newtheorem{definition}{Definition}
\theoremstyle{remark}

\newtheorem{example}{Example}

\newcommand{\EFoneone}{\mathrm{EF}[1,1]}
\newcommand{\swapEF}{\textup{swapEF}}
\newcommand{\R}{\mathbb{R}}
\newcommand{\calL}{\mathcal{L}}
\newcommand{\calC}{\mathcal{C}}
\newcommand{\emdash}{\,---\,}

\title{Balanced Fair Division}
\author{Benjamin Cookson\\University of Toronto \and Jakob de Raaij\\Harvard University \and Max Dupr\'{e} la Tour\\ RIKEN AIP, University of Tokyo \and Nisarg Shah\\University of Toronto}
\makeatletter
\let\@date\@empty
\makeatother

\begin{document}
\maketitle

\begin{abstract}
We study balanced allocations of indivisible items among agents with arbitrary valuations over bundles. An allocation is balanced if the numbers of items received by any two agents differ by at most one. It is envy-free up to one good and one chore (EF[1,1]) if envy between any two agents can be eliminated by removing at most one item from the envied agent's bundle and at most one from the envious agent's bundle. For monotone valuations (pure goods or pure chores), this is the usual envy-freeness up to one item (EF1) as only one bundle needs to be modified. A major open question in fair division is whether a balanced EF[1,1] allocation always exists for any number of agents with arbitrary heterogeneous combinatorial valuations. We prove that it always exists for any number of agents with arbitrary identical valuations and for a prime-power number of agents with arbitrary heterogeneous valuations. For the case when the number of items is a multiple of the number of agents, another compelling fairness notion is swap-envy-freeness: envy between any two agents can be eliminated by exchanging one item between their bundles. We show that balanced swap-envy-free allocations need not exist for arbitrary valuations. For each common bundle size, we determine the sharp swap threshold that guarantees existence for every number of agents.

\vspace{1em}
\noindent\textbf{AI-written addendum with stronger results:}\\
\hspace*{1.5em}\url{https://www.cs.toronto.edu/~nisarg/papers/balanced-ef1-addendum.pdf}

\noindent\textbf{Lean verification:}\\
\hspace*{1.5em}\url{https://github.com/nisarg89/Lean/tree/main/manuscripts/BalancedFairDivision}
\end{abstract}

\clearpage

\section{Introduction}

The classic problem of fair division of indivisible items asks how to fairly divide a set $M$ of $m$ items among a set of $n$ agents who all have differing preferences for those items. In these problems, the standard way to define fairness is in terms of the \emph{envy} that the agents feel for each other's assigned items in the final allocation. The simplest such fairness criterion is \emph{envy-freeness}, which asserts that no agent should value the bundle of items assigned to another agent strictly more than the bundle of items assigned to herself. However, when the items being considered are indivisible, there are simple examples where no possible allocation that allocates all the items meets this definition (consider the case of a single item valued positively by two agents). 

This has led to the consideration of approximate envy-freeness guarantees. When all the items in an instance are considered \emph{goods} by the agents (their value for a bundle is monotonically non-decreasing when adding items), the standard relaxation is \emph{envy-freeness up to one item} (EF1), which asserts that the envy between any pair of agents disappears after removing at most one item from the envied agent's bundle~\citep{lipton2004,Budish2011}. When all the items are considered \emph{chores} by the agents (non-increasing valuations), EF1 is defined to allow the removal of at most one item from the envious agent's bundle. In general, when the valuations are arbitrary, EF1 is still defined to allow at most one removal, but now from either bundle.   

For additive valuations, each agent's value for a bundle is the sum of her values for its items. For goods, where all item values are nonnegative, and for chores, where they are nonpositive, a simple algorithm for finding an EF1 allocation is \emph{round robin}. It fixes an ordering of the agents and lets them take turns choosing their favorite remaining item, cycling through the ordering until all items have been assigned. The resulting allocation is EF1~\citep{caragiannis2019unreasonable,aziz2018fair} and balanced: every agent receives either $\lfloor \nicefrac{m}{n}\rfloor$ or $\lceil \nicefrac{m}{n}\rceil$ items.

There are many practical settings where returning a balanced allocation is a strict requirement. Allocating shifts to workers, partitioning players into sports teams, and assigning conference submissions to reviewers are all scenarios where it would not be acceptable to assign agents bundles whose sizes differ massively, regardless of what other formal fairness guarantees are achieved by that allocation. Balancedness could also be viewed as an additional fairness condition in itself. It is reasonable that agents may view allocations that give them roughly the same number of items as other agents more favorably than ones that may be very uneven, all other fairness guarantees being held equal.

When the items to be divided include both goods and chores (the \emph{mixed manna} case), however, the aforementioned round robin algorithm no longer achieves EF1, and a natural fix that restores its EF1 guarantee loses balancedness~\cite{aziz2018fair}. This is not surprising because EF1 is incompatible with balancedness for mixed manna. Consider an instance with two agents and two items, one that both agents value strictly positively and one that both agents value strictly negatively. In any balanced allocation, each agent must receive exactly one of these items. However, the agent who receives the chore will feel envy regardless of whether she removes the chore from her own bundle or the good from the other agent's bundle. Motivated by this, \citet{shoshan2023efficient} define $\EFoneone$, which allows an envious agent to remove up to one item from both her own bundle \emph{and} the bundle of the agent she envies, and prove that balanced $\EFoneone$ allocations of mixed manna, which also satisfy an additional efficiency criterion, exist for two agents with additive valuations. \citet{igarashi2024fair} extend the existence of balanced $\EFoneone$ allocations of mixed manna to any number of agents with additive valuations by modifying round robin. 

While round robin is adept at producing fair balanced allocations in the additive setting, there are many problems where agents' preferences may not be additive. Taken to the most general extreme, a fair division instance is said to have arbitrary preferences when each agent $i$ has a valuation function $v_i: 2^M \rightarrow \mathbb{R}$, which can map every subset of items to an arbitrary real value. \citet{KSV2020} establish the existence of balanced EF1 allocations for two agents with arbitrary monotone valuations using a simple exchange argument. For an unrestricted number of agents with arbitrary valuations, even the existence of $\EFoneone$ allocations without the balancedness constraint remains open. Recently, \citet{DupreIgarashi2026} prove that $\EFoneone$ allocations exist for any number of agents with (arbitrary) identical valuation functions, and for a prime-power number of agents with (arbitrary) heterogeneous valuation functions. For the latter case, they also establish the existence of $\mathrm{EF}[2,2]$ allocations whose bundle sizes differ by at most two. Here, $\mathrm{EF}[2,2]$ allows envy to be eliminated by removing at most two items from each of the two compared bundles. They round envy-free divisions of the problem with \emph{divisible} items (the \emph{cake cutting} setting), but this approach does not seem to work easily for our target of balanced $\EFoneone$ allocations. \citet{Dupre2026} proves the existence of balanced $\EFoneone$ allocations for three agents with arbitrary valuations using a topological argument that does not appear to extend directly to more than three agents. This raises the following question:

\begin{quote}
\emph{Does a balanced $\EFoneone$ allocation always exist for any number of agents with arbitrary valuations over any number of items?}
\end{quote}

Our work makes significant progress towards resolving this question.

\subsection{Our Results}

First, we prove that balanced $\EFoneone$ allocations exist for any prime-power number of agents with an (arbitrary) identical valuation function. In terms of both the result and the techniques used, this forms the basis of our work; our two subsequent results generalize this in two different directions.

\begin{restatable}[Identical valuations and a prime-power number of agents]{theorem}{identicalprimepower}
\label{thm:identical-prime-power}
For every prime-power number $n$ of agents, every set $M$ of $m$ items, and every common valuation $v:2^M\to\R$, there exists a balanced $\EFoneone$ allocation.
\end{restatable}

Our first extension removes the restriction on the number of agents, while keeping an identical valuation. 

\begin{restatable}[Identical valuations and any number of agents]{theorem}{identicalalln}
\label{thm:identical-all-n}
For every number $n$ of agents, every set $M$ of $m$ items, and every common valuation $v:2^M\to\R$, there exists a balanced $\EFoneone$ allocation.
\end{restatable}

Our second extension allows arbitrary heterogeneous valuations, while retaining the prime-power requirement.

\begin{restatable}[Heterogeneous valuations and a prime-power number of agents]{theorem}{heterogeneousallm}
\label{thm:heterogeneous-all-m}
For every prime-power number \(n\) of agents, every set \(M\) of \(m\) items, and arbitrary valuations \(v_i:2^M\to\R\), there exists a balanced \(\EFoneone\) allocation.
\end{restatable}

Both extensions hold for every number of items. In particular, they give balanced EF1 for general monotone goods and chores in the stated regimes. Whether balanced $\EFoneone$ allocations exist for heterogeneous valuations and all $n$ remains open.

\paragraph{Fairness through swaps.}
In $\EFoneone$ allocations, items are \emph{removed} from agents' bundles to eliminate envy. A different, incomparable approach is to swap items between agents. This makes particular sense when $m$ is divisible by $n$, so balancedness forces all bundles to have the same size of $q=\nicefrac{m}{n}$. Since swapping any number of items between two agents' bundles keeps the sizes of both bundles equal to $q$, one can define and evaluate this fairness criterion using agents' values for only bundles of size $q$. An allocation is $t$-$\swapEF$ if envy between any two agents can be eliminated by exchanging at most $t$ items in the envious agent's bundle with an equal number of items in the envied agent's bundle.  

The existence of $t$-$\swapEF$ allocations follows using a simple argument when $q \le 2t$ (half of the items can be swapped). Our main result is that $t$-$\swapEF$ allocations need not exist if any fewer swaps are allowed, even if agents share a common valuation and $n | m$.

\begin{restatable}[Sharp threshold for the common bundle size]{theorem}{exchangethreshold}
\label{thm:swap}
Fix any integers \(t\ge1\) and \(q\ge0\). Consider balanced allocations of $m=nq$ items into bundles of size $q$ each.
\begin{enumerate}[label=(\roman*)]
\item If \(q\le2t\), a balanced \(t\)-\(\swapEF\) allocation exists for any number of agents $n$ with arbitrary heterogeneous valuations.
\item If \(q\ge2t+1\), then for every sufficiently large \(n\), there exists a common valuation \(v\) on \(nq\) goods for which no balanced \(t\)-\(\swapEF\) allocation exists. \end{enumerate}
\end{restatable}

\subsection{Balanced Partitions and Graph Applications}
\label{subsec:applications}
The existence of balanced $\EFoneone$ allocations has consequences beyond the fair division of items to agents. Applying \Cref{thm:identical-all-n} to a common valuation whose value changes by a bounded amount when one item is added yields a balanced partition with similar values on all parts. We measure this similarity by the \emph{spread}: the largest value on a part minus the smallest.

\begin{restatable}[Balanced partitions with bounded value spread]{corollary}{applicationdiscrepancy}
\label{thm:applications-discrepancy}
Let $M$ be a finite set, $L\ge0$, and $f:2^M\to\mathbb{R}$ satisfy
\(|f(S\cup\{x\})-f(S)|\le L
\text{ for every }S\subseteq M\text{ and }x\notin S.
\)

For every integer $k\ge1$, there are pairwise disjoint sets
$A_1,\dots,A_k$ whose union is $M$, such that
\[
|A_s|\in
\left\{
\left\lfloor\frac{|M|}{k}\right\rfloor,
\left\lceil\frac{|M|}{k}\right\rceil
\right\}
\qquad\text{for every }s\in\{1,\dots,k\},
\]
and
\[
\max_{1\le s\le k} f(A_s)-\min_{1\le s\le k} f(A_s)\le 2L.
\]
If $f$ is monotone, the bound improves to $L$. Both constants are best possible, even when $k=2$ and the two parts
have equal size.
\end{restatable}

We next give two applications to graph partitions. Full proofs appear in \Cref{sec:applications-proofs}.

\paragraph{Integer graph parameters of induced subgraphs.}
\citet{CaroYuster2009} study large disjoint induced subgraphs that have equal order and agree on a graph parameter. For an integer-valued parameter that decreases by at most one when a vertex is deleted, their generic bound guarantees two such subgraphs of order $\lfloor N/3\rfloor$. We obtain order $\lfloor N/2\rfloor-1$. Moreover, we extend the guarantee to $k$ subgraphs. This theorem applies, in particular, to the independence number, clique number, and chromatic number.
\begin{theorem}[Equal graph parameters]
\label{thm:applications-parameters}
Let $P$ be an integer-valued graph parameter satisfying $0\le P(H)-P(H-x)\le1$ for every graph $H$ and vertex $x$. Every $N$-vertex graph and $1\le k\le N/2$ admit $k$ pairwise disjoint induced subgraphs, each of order $\lfloor N/k\rfloor-1$, with exactly equal values of $P$. 
\end{theorem}

\paragraph{Induced graph densities.}
For a graph $G$ and a nonempty vertex set $S$, let $\rho(S)=|E(G[S])|/|S|$ be the density of the induced subgraph on $S$. If we partition an $N$-vertex graph into $k$ parts, how closely can we equalize the densities of the parts? \citet{BarmanVerma2026} obtain density spread\emdash the difference between its largest and smallest value\emdash at most $4$, and \citet[Corollary~5.6]{HosseiniEtAl2025Equitable} improve the bound to $1$, for every $k\le |V(G)|$. We further improve the bound while also ensuring that the $k$ induced subgraphs have balanced orders ($\lfloor N/k \rfloor$ or $\lceil N/k \rceil$); our bounds are sharp for balanced partitions for every graph order and number of parts.

\begin{restatable}[Sharp balanced density partitions]{theorem}{applicationdensity}
\label{thm:applications-density}
Let $G$ be an $N$-vertex simple graph and $2\le k\le N$. Write $N=kr+s$, where $0\le s<k$. There is a balanced partition into $k$ parts with density spread at most
\[
\begin{cases}
1-1/r,&\text{if }s=0\text{, or }s=1\text{ and }r\ge2,\\
1-1/(r+1),&\text{otherwise}.
\end{cases}
\]
For every fixed $N,k$, this bound is best possible.
\end{restatable}

The sharp examples include stars and cliques with an isolated vertex.

\subsection{Our Techniques}\label{subsec:techniques}

Our central idea is to use restricted lotteries over partial allocations as an intermediary between discrete allocations and continuous equalization arguments. For identical valuations, we first define compatible lotteries and show how to convert such a lottery into a balanced $\EFoneone$ allocation whenever all bundle positions have the same expected value. We then use topological arguments to establish the existence of such a lottery for a prime-power number of agents. To extend this result to any number of agents, we use a recursion over prime factors. 
Finally, we adapt the approach to heterogeneous valuations by introducing virtual valuations under which an envy-free lottery can be converted into a balanced $\EFoneone$ allocation. For a prime-power number of agents, our topological arguments guarantee the existence of such a lottery.

\subsubsection{Reformulating the problem for identical valuations}

$\EFoneone$ demands that no agent envies another agent's allocation, if we can remove up to one item from both agents' bundles. Naturally, to make this condition hold, we will remove up to one item from the envious agent's bundle to make it as valuable as possible (in their own eyes), and we will remove up to one item from the envied agent's bundle to make it as undesirable as possible (still, in the envious agent's eyes). 

Now, assume all agents have identical valuations. The item (if any) to remove from a bundle to make it as valuable as possible will be the same for all agents. Let's denote the resulting value for a bundle $B$ as $U(B)=\max_{X \subseteq B, |X|\le 1} v(B \setminus X)$. Similarly, the item (if any) to remove from a bundle to make it as undesirable as possible will also be the same. We denote the resulting value as $L(B)=\min_{X \subseteq B, |X|\le 1} v(B \setminus X)$. Consequently, $\EFoneone$ demands (precisely) that an allocation into bundles $B_1,\ldots, B_n$ satisfies \begin{equation}\label{eq:deletion_bound_weak}
    \max_{i \in [n]} L(B_i) \le \min_{i\in [n]} U(B_i).
\end{equation} No matter which two agents we consider, we can remove some item from both bundles so that the envy disappears.

\paragraph{Dummy items and exact deletions.} \Cref{eq:deletion_bound_weak} may require comparing bundles of different cardinalities. To aid the analysis, we introduce dummy items and prove a slightly stronger statement, which only requires comparing bundles of exactly equal cardinality.

Specifically, we let $q=\lceil \nicefrac{m}{n} \rceil$ and add a set $D$ of $d=nq-m<n$ \emph{dummy items} to the instance. The common valuation function is extended by ignoring dummy items. Moreover, we strengthen the fairness conditions to requiring that \emph{exactly} one item is removed from the agents' bundles. Consequently, let $U^1(B)$ and $L^1(B)$ denote the largest and smallest valuation, respectively, achievable from removing an item from $B$. 

We thus seek a balanced partition of $M\cup D$ into bundles $B_1, \ldots, B_n$ such that each bundle contains at most one dummy item and \begin{equation}\label{eq:deletion_bound_strong}
    \max_{i \in [n]} L^1(B_i) \le \min_{i\in [n]} U^1(B_i).
\end{equation}
Removing all dummy items thus gives a balanced allocation of $M$. Furthermore, it is not hard to convince oneself that if \Cref{eq:deletion_bound_strong} holds on the instance with dummies, then \Cref{eq:deletion_bound_weak}, and thus $\EFoneone$, holds for the allocation without dummies. Crucially, \Cref{eq:deletion_bound_strong} only requires us to compare bundles of size $q-1$.

Finally, note that the cases $n=1$ and $m\le n$ are immediate: give the only agent every item in the first case, and give each agent exactly one item (real or a dummy) in the second. We will therefore assume $n\ge2$ and $q \ge2$ moving forward.

\subsubsection{Equitable and compatible lotteries}

We now have $nq$ augmented items and seek $n$ bundles of size $q$. Let a \emph{partial allocation} be an assignment of the items to $n$ disjoint bundles that may leave items unassigned; a \emph{lottery} is a probability distribution over partial allocations. We refer to the bundle indices as \emph{positions}.

We seek a lottery with three properties:
\begin{enumerate}[label=(\roman*)]
\item Every position receives exactly $q-1$ items in every outcome.
\item The pools $P_s$, each consisting of all items that appear at position $s$ in any outcome, are pairwise disjoint and contain at most one dummy item each.
\item The expected value of the bundle at position $s$ is the same number $t$ at every position.
\end{enumerate}
The first two properties define what we call an \emph{$(n,q-1,1)$-compatible lottery}; the third makes such a lottery \emph{equitable} with \emph{common expected value} $t$. 

Equal expected values alone can be achieved by starting from any allocation and assigning equal probability to each permutation of its positions. However, such a lottery would be far from having disjoint pools. Thus, compatibility ensures that we can easily convert an equitable lottery into an allocation: By the condition on pools, we can choose a bundle separately from each pool and combine the choices without assigning an item twice or adding more than one dummy item to a bundle.

\paragraph{From equitable lotteries to allocations.} It turns out that we can convert any equitable $(n,q-1,1)$-compatible lottery into a balanced allocation such that $L^1(B) \le t \le U^1(B)$ for every bundle $B$. This implies \Cref{eq:deletion_bound_strong}, and thus $\EFoneone$.

Fix a position $s$. Since the expected value at this position is $t$, either the bundle at this position in some outcome has value exactly $t$, or the bundles in two outcomes have values strictly below and strictly above $t$. In the first case, we leave the bundle $B$ as-is for now; it has size $q-1$ and $v(B)=t$. In the second case, consider turning one of the bundles into the other by exchanging one item at a time. Every intermediate bundle has size $q-1$ and lies within this position's pool. Moreover, some pair of consecutive bundles has values on opposite sides of $t$. Denote the lower-valued bundle by $F$ and the higher-valued bundle by $G$, so that $v(F)\le t\le v(G)$. Their union $B=F\cup G$ has size $q$ because the two sets differ by one exchange. Deleting one exchanged item from $B$ gives $F$; deleting the other gives $G$. Hence, $L^1(B)\le t\le U^1(B)$. Repeating this construction at every position gives pairwise disjoint bundles with at most one dummy item each.

There remain $h$ unassigned items; consequently, $h$ chosen bundles contain only $q-1$ items. If a real item is unassigned, we add it to one of the bundles with $q-1$ items. Similarly, if a dummy item is unassigned and there remains a bundle containing only $q-1$ items with no dummy item, we add the dummy item to the bundle. In both cases, the resulting bundle $B$ now contains $q$ items, at most one dummy, and deleting the added item recovers value $t$, so $L^1(B)\le t\le U^1(B)$. 

Unfortunately, we cannot do the same for unassigned dummy items if all bundles of $q-1$ items already contain a dummy item, since this may lead to a bundle containing two dummy items. However, in this case we know that there exists a bundle $B$ of $q$ items with no dummy item. We show that we can add an unassigned dummy $e$ to $B$ and remove a real item $z$ from it, so that $L^1(B')\le t\le U^1(B')$ still holds for the resulting bundle $B' = B \cup\{e\}\setminus\{z\}$. We can now add the real item $z$ to one of the bundles of $q-1$ items as before.

Thus, we obtain $n$ bundles of $q$ items, such that each bundle $B$ contains at most one dummy item and satisfies $L^1(B)\le t\le U^1(B)$. This implies \Cref{eq:deletion_bound_strong}. The complete, formal argument is presented in \Cref{subsec:identical-conversion}.

\subsubsection{Equitable lotteries for a prime power number of agents}

It remains to show that an equitable $(n,q-1,1)$-compatible lottery always exists. We first do so for the case of $n$ being a prime power.

The set of all $(n,q-1,1)$-compatible lotteries forms a simplicial complex\footnote{It is worth noting that this simplicial complex is similar to (and, when there are no dummy items, a special case of) a simplicial complex considered by \citet{AlonFranklLovasz1986}. We discuss this similarity in detail in \Cref{subsec:related_work}.}. Any (deterministic) partial allocation with bundles of $q-1$ items and at most one dummy item per bundle is a vertex; a set of partial allocations is a face if they can be the support of an $(n,q-1,1)$-compatible lottery. While the values of the bundles in outcomes of a lottery may be arbitrary, the expected valuation varies continuously with the lottery probabilities, so is a continuous map from the simplicial complex to $\R^n$.

We prove that\emdash for a prime-power number of positions, under some additional assumption that the expected valuation satisfies\emdash every such map admits a point in which all its coordinates are equal, given that the simplicial complex is sufficiently connected. This is a consequence of \citet{Volovikov1996}. The resulting \emph{equalizing} point is exactly an equitable lottery. By the definition of the simplicial complex, this lottery is also $(n,q-1,1)$-compatible.

It remains to show that the simplicial complex is sufficiently connected. If we naively map each partial allocation to a vertex, this is not the case. To overcome this, we instead construct an \emph{auxiliary complex} in which partial allocations map to the same vertex whenever they agree on the real items and dummy \emph{counts} at every position. The allocations may differ in which dummy items occupy those places. Every point of this complex can still be realized by a compatible lottery and its expected valuations do not depend on the choice of dummies; thus, the argument works unchanged.

We prove sufficient connectivity of the auxiliary complex via induction. We first extend the definition of compatibility to require the bundles at position $s$ to contain $r_s$ items and at most $c_s$ dummies. We then induct over the number of real items added to the total number of items allocated in every partial allocation. In the main induction step, we cover the auxiliary complex so that each covering subcomplex and each intersection reduces to a smaller instance. The \emph{nerve theorem} \citep[Theorem 10.6(ii)]{Bjorner1995} combines their connectivity bounds to give the bound for the original complex. This proves the existence of equitable $(n,q-1,1)$-compatible lotteries for prime-power $n$. \Cref{subsec:compatible-connectivity} presents the complete argument.

\paragraph{Comparison with the three-agent approach.}
Like the three-agent argument of \citet{Dupre2026}, our proof uses equivariant topology on a sufficiently connected configuration space. As Appendix~A of that paper shows, the natural extension of its partition complex can already fail to have the required connectivity for four agents. We overcome this obstacle by working with partial allocations: each outcome of our lottery gives only $q-1$ items to each position, leaving $n$ items unassigned, counting dummies. Leaving these items unassigned gives the space enough connectivity. After treating dummy items as indistinguishable, the auxiliary complex is $(n-1)$-connected for every $n$. The prime-power restriction comes from the equalizing-scores lemma.

Leaving items unassigned helps with connectivity, but makes the conversion back to an allocation more involved. Once we have an equalizing lottery, we still need to choose bundles, assign the remaining real items, and remove the dummies. We must carry out these steps without losing the fairness comparisons, while ensuring that the final allocation is balanced.

\subsubsection{Combining lotteries along the prime factorization}

For arbitrary $n$, we organize the construction along a recursion tree determined by its prime factorization $p_1\ldots p_r=n$. The root node splits into $p_r$ children corresponding to $p_1\ldots p_{r-1}$ agents each, which each split into $p_{r-1}$ children, and so on, down to the $n$ leaves which correspond to the individual agents.

At a node of the recursion tree corresponding to $a$ agents, we record for any pool of $aq$ items with at most $a$ dummy items and some value $t$ that an equitable $(a,q-1,1)$-compatible lottery of these $aq$ items into $a$ positions with common expected valuation $t$ exists. This is achieved by the \emph{recording function} $\Phi_a$. It takes as input a real $t$ and a set of $aq-1$ items or a (nontrivial) convex combination of two such sets that differ in one item. The pool of items available is the given set or the union of the two sets, respectively, and must contain at most $a$ dummy items; thus, the available pool has $aq-1$ or $aq$ items. This definition allows $\Phi_a$ to vary continuously along single-item exchanges between sets of $aq-1$ items. Consequently, we can (and do) require $\Phi_a$ to be continuous in both inputs.

We require that every zero of $\Phi_a$ certifies an equitable $(a,q-1,1)$-compatible lottery within the available pool, with common expected value $t$. We also require $\Phi_a$ to be strictly negative at $t=L$ and strictly positive at $t=H$, where $I=[L,H]$ strictly contains all bundle values. Thus, $\Phi_a$ contains a zero for every possible input pool.

\paragraph{Moving up the recursion tree.}
For $a=1$, it is not difficult to construct the recording function $\Phi_a$: the function simply compares $t$ with the value of the set of items and interpolates linearly along exchanges. The main challenge now is showing that they exist for the other values of $a$ in the recursion tree.

We proceed inductively from the bottom. Suppose $\Phi_a$ has been constructed. At a parent node corresponding to $ap$ agents, with $p$ children, we now consider $(p,aq-1,a)$-compatible lotteries\emdash these are $(p,aq-1,1)$-compatible lotteries with the one difference that instead of 1, up to $a$ dummy items are allowed per pool. For any $t$, we define the \emph{score} of a bundle at a child position as the value of $\Phi_a$ at this bundle and $t$. We seek an outer $(p,aq-1,a)$-compatible lottery whose expected child scores are all zero, at the same $t$. Such a zero expected score guarantees either a supported bundle with score zero or two supported bundles with opposite signs. In the latter case, continuity along item exchanges inside their union gives a zero of $\Phi_a$. Each child can therefore recover an equitable $(a,q-1,1)$-compatible lottery within its outer pool, with common expected value $t$. Since the child pools are disjoint, the product of these lotteries is an equitable $(ap,q-1,1)$-compatible lottery.

Equalizing the scores alone using the machinery from prior sections is insufficient, since their common score can be nonzero. The needed stronger conclusion follows from \citet[Claim 5.4]{AAK2026}: every continuous path from $t=L$ to $t=H$ encounters a point at which some outer $(p,aq-1,a)$-compatible lottery has all expected child scores zero, even if the available items change along the path. This separation lets us construct the next recording function $\Phi_{ap}$ with the required zeros and endpoint signs.

Repeating the multiplication step through the root gives $\Phi_n$. With the full pool $M\cup D$ available, its opposite endpoint signs give a zero for some $t$. This certifies the existence of an equitable $(n,q-1,1)$-compatible lottery.
\Cref{sec:identical-any-n} carries out this construction.

\subsubsection{Extending to heterogeneous valuations}

For heterogeneous valuations, the main difficulty is converting a lottery into bundles while preserving every agent's comparisons. In the identical-valuation argument, a bundle with value at most the common expected value serves as a lower comparison for everyone. With different valuations, a bundle below one agent's expected value may be above another's. For example, when $q=2$, two singleton bundles with value vectors $(0,2)$ and $(2,0)$ for two agents have an equally weighted lottery with expected value one for both agents, but neither singleton has value at most one for both.

We therefore retain the same auxiliary complex with $n$ positions but replace expected values by continuous \emph{virtual valuations}. These are designed so that an envy-free lottery under the virtual valuations can be converted into a balanced $\EFoneone$ allocation.

\paragraph{Preserving comparisons when selecting bundles.}
For each agent $i$, we construct a virtual valuation $\tilde v_i$ that agrees with $v_i$ on deterministic $(q-1)$-item bundles. Given a random $(q-1)$-item bundle $x$ and any proposed owner $i$, we can select a bundle $B$ from its pool, of size $q-1$ or $q$, with subsets $F^-,F^+\subseteq B$ of size $q-1$ satisfying
\[
v_j(F^-)\le\tilde v_j(x)\quad(j\in[n]),
\qquad
v_i(F^+)\ge\tilde v_i(x).
\]
The upper comparison is required only for the chosen owner, whereas the same lower subset $F^-$ must work for every observer. Each subset is obtained by deleting at most one item from $B$. Since agents will be assigned to positions only later, we must be able to choose such a bundle and its subsets for any proposed owner.

Suppose now that each agent $i$ receives a random bundle $x_i$ that she weakly prefers to all others under $\tilde v_i$. Selecting bundles for their assigned owners gives
\[
v_i(F_j^-)\le\tilde v_i(x_j)
\le\tilde v_i(x_i)\le v_i(F_i^+)
\qquad(i,j\in[n]).
\]
These inequalities give the required $\EFoneone$ comparisons between the selected bundles, which are disjoint by compatibility. To obtain the desired allocation, we must still assign the remaining real items and remove the dummies while preserving fairness. Ensuring that the resulting allocation is balanced requires one further property of the virtual valuations.

\paragraph{Completing the allocation requires an additional property.}
Assigning unused real items to short bundles preserves the comparisons, since deleting an added item recovers the original bundle. Removing dummies also preserves the comparisons, but may leave a bundle with only $q-2$ real items. We must then restore balancedness by transferring an item from a $q$-item bundle. The recipient can preserve its comparisons by deleting the received item, but we also need to ensure that the donor can safely release it.

To do so, we require an additional \emph{shortening property}: a selected $q$-item bundle containing no dummy can lose a suitable item while keeping its owner's upper comparison and every observer's lower comparison attainable by at most one further deletion. A bundle made full by adding an unused real item can simply give up that same item. This ensures that we can repair every bundle of size $q-2$.

\paragraph{Constructing the virtual valuations.}
We first define the virtual valuations on the edges of the simplex of lotteries over $(q-1)$-item bundles, adapting the earlier item-exchange argument used for identical valuations. We then extend them continuously over higher-dimensional faces while preserving both the selection and shortening guarantees.

\paragraph{Finding an envy-free lottery.}
It remains to find a compatible lottery whose positions can be assigned to agents in an envy-free way under the virtual valuations. To this end, we construct continuous equivariant position scores whose equalization yields an almost envy-free lottery.

Each agent distributes one unit of weight continuously among positions whose virtual values are within a given tolerance of her maximum. The score of a position is the total weight it receives. For prime-power $n$, the equalizing-scores lemma gives a compatible lottery where every position receives total weight one. The Birkhoff--von Neumann theorem then matches agents to distinct positions using only positive weights, giving an almost envy-free assignment. Letting the tolerance tend to zero and passing to a limit yields exact envy-freeness under the virtual valuations. This construction of equivariant scores follows the preference-weight argument of \citet{JojicPaninaZivaljevic2021}, as adapted by \citet{DupreIgarashi2026}.

Applying the selection and completion steps described above to this lottery and assignment of owners yields a balanced $\EFoneone$ allocation. \Cref{sec:heterogeneous} gives the full argument.

\subsubsection{A threshold for swaps}

Our final result concerns tight thresholds for the number of swaps required to eliminate envy in perfectly balanced instances (we assume here that $n \mid m$). The swap threshold comes from a simple symmetry. If $q\le t$, exchanging entire bundles eliminates any envy. If $t<q\le2t$, split each of two bundles as evenly as possible. Exchanging the smaller halves or exchanging the larger halves produces the same two resulting bundles with their owners reversed. Both exchanges are allowed, so one can always choose a swap that gives the envious agent her weakly preferred bundle. Thus every balanced allocation is $t$-$\swapEF$ when $q\le2t$.

For $q>2t$, every allowed swap leaves each agent with a strict majority of the items from her original bundle. We exploit this to construct a counterexample by the probabilistic method. Assign every $q$-item set an independent value drawn uniformly from $(0,1)$, and give all agents this common valuation over balanced bundles.

Fix a balanced allocation and reveal the values of its bundles. For each pair, there is a positive probability, bounded below in terms of $q$ alone, that every new bundle retaining a majority from the initially lower-valued bundle is less valuable than every new bundle retaining a majority from the higher-valued bundle. On this event, the initially envious agent remains envious after every allowed swap.

Each new bundle contains items from exactly two original bundles, so different pairs involve disjoint collections of random values. The events above are therefore independent once the original bundle values are fixed. Consequently, a fixed allocation is $t$-$\swapEF$ with probability at most $\exp(-\Omega(n^2))$. For fixed $q$, there are only $\exp(O(n\log n))$ allocations. A union bound therefore shows that, for sufficiently large $n$, some valuation admits no balanced $t$-$\swapEF$ allocation.

Finally, adding a suitable increasing, concave function of bundle size makes the valuation strictly monotone and submodular. This modification leaves every comparison between $q$-item bundles unchanged, so the impossibility persists. \Cref{sec:exchange} gives the full argument.

\subsubsection{Outline} In \Cref{sec:prelim} we introduce the preliminaries needed for the formal proofs. \Cref{sec:identical-prime-power} develops the lottery reduction and connectivity bounds for the prime-power result with identical valuations, proving \Cref{thm:identical-prime-power}. \Cref{sec:identical-any-n,sec:heterogeneous} extend this result using recording functions to prove \Cref{thm:identical-all-n} and virtual valuations to prove \Cref{thm:heterogeneous-all-m}, respectively. 
\Cref{sec:exchange} treats envy-freeness from swaps independently.

\subsection{Related Work}\label{subsec:related_work}
\paragraph{Approximate envy-freeness.}
EF1 was formalized by \citet{Budish2011}. The envy-cycle-elimination algorithm of \citet{lipton2004} yields EF1 allocations for arbitrary nondecreasing valuations; for additive goods, round-robin picking also suffices. Moving to nonmonotone valuations, \citet{aziz2018fair} establish EF1 for additive instances containing both goods and chores through a double round-robin algorithm. For arbitrary valuations, \cite{BercziEtAl2024} prove EF1 existence for two agents, while existence for general valuations remains open for three or more agents. The weaker requirement $\EFoneone$ allows removing at most one item from each of the two compared bundles. \citet{BiloEtAl2026} prove its existence for normalized valuations that are all nonnegative or all nonpositive. \citet{DupreIgarashi2026} obtain $\EFoneone$ for arbitrary identical valuations and for arbitrary heterogeneous valuations with a prime-power number of agents, using a transfer from continuous fair division.

\paragraph{Balancedness.}
Round-robin picking gives EF1 for additive goods or additive chores, and ensures balancedness. For general nondecreasing valuations, \citet{KSV2020} prove balanced EF1 existence for two agents. For any number of agents, \cite{AmanatidisEtAlRoundRobin2025} obtain balanced $\frac12$-EF1 for normalized monotone submodular valuations, while \citet{BarmanEtAl2025} obtain this guarantee for monotone subadditive valuations. For additive mixed manna, balanced $\EFoneone$ is established for two agents by \citet{shoshan2023efficient} and for any number of agents by \citet{igarashi2024fair}. For arbitrary valuations and a prime-power number of agents, \citet{DupreIgarashi2026} obtain $\mathrm{EF}[2,2]$ with bundle sizes differing by at most two. \citet{Dupre2026} proves balanced $\EFoneone$ for three agents. Our results give balanced $\EFoneone$ for every prime-power number of agents and, with a common valuation, for every number of agents.

For additive goods, a line of work studies a combination of balancedness and Pareto optimality. \citet{CooksonEbadianShah2025} obtain balanced $\frac12$-EF1 allocations that are Pareto optimal among balanced allocations. Balanced EF1 with fractional Pareto optimality among balanced fractional allocations is obtained in special cases by \citet{KawaseMahara2026} and for arbitrary nonnegative additive valuations by \citet{CooksonEtAl2026}. Our results allow arbitrary valuations without an efficiency guarantee.

More general feasibility constraints are surveyed by \citet{Suksompong2021}. For nonnegative additive valuations, \citet{BiswasBarman2018} prove EF1 under common capacity bounds on disjoint categories of goods, whenever a complete feasible allocation exists. For normalized monotone submodular valuations and individual capacity bounds, \cite{AmanatidisEtAl2025} obtain a feasibility-adjusted $\frac12$-EF1 guarantee, with either all goods allocated or every agent's capacity filled.

\paragraph{Fairness through exchanges.}
Swapping items provides fairness comparisons that preserve bundle sizes. \citet{CaragiannisNarang2024} study swap envy-freeness in repeated matching. For equal-size bundles, \citet{BogomolnaiaEtAl2025} obtain envy-freeness up to one flip under additive valuations. \citet{EcheniqueEtAl2025} show that round-by-round drafts satisfy both EF1 and swap envy-freeness under monotone responsive preferences, where replacing items by weakly preferred items cannot worsen an equal-size bundle. Under nonnegative additive valuations, \citet{ManchoEtAl2025} study limitations of standard algorithms for envy-freeness up to any flip and derive approximation guarantees, including a one-half approximation to swap-envy-freeness together with Pareto optimality among equal-size allocations. Our impossibility result concerns the existence of allocations themselves: even for a common strictly monotone submodular valuation, $t$-$\swapEF$ need not be attainable when the common bundle size exceeds $2t$.

\paragraph{Topological methods.}
Topological arguments also yield fairness guarantees for indivisible items arranged on a path. \cite{BiloEtAlConnected2022} use Sperner-type methods for approximately envy-free allocations with connected bundles, and \citet{Igarashi2023} proves connected EF1 existence for arbitrary nondecreasing valuations and any number of agents. The same approach was extended by \citet{BiloEtAl2026} to establish the existence of connected $\EFoneone$ allocations for normalized non-negative and non-positive valuations.

An approach closely related to ours has been used in continuous cake-cutting and necklace-splitting, where Volovikov's theorem is applied to equivariant maps from sufficiently connected configuration spaces~\citep{JojicPaninaZivaljevic2021,PaninaZivaljevic2023}.

It is worth noting that our complex has a particularly direct antecedent: without dummy items, it is the disjoint-set complex of \citet{AlonFranklLovasz1986}, whose connectivity bound underlies their theorem on the chromatic number of Kneser hypergraphs. Specifically, \citet{AlonFranklLovasz1986} define a complex for Kneser hypergraphs, whose vertices are all $k$-tuples of pairwise disjoint sets of size $r$ from some underlying ground set of $m$ items. In their complex, a set of $t$ vertices $(X^1_1,\dots,X^1_k),\dots,(X^t_1,\dots,X^t_k)$ forms a simplex whenever the \emph{pools} $P_s = \bigcup_{i \in [t]} X^i_s$ are pairwise disjoint. It is easy to see that in our setting, when there are no dummy items, taking the ground set to be the $m$ items, setting $k = n$ and $r = q - 1$, we recover our complex over compatible lotteries.

\citet{AlonFranklLovasz1986} prove that their complex is $(m - kr - 1)$-connected. Plugging in our values for our $(n, q-1, 1)$-compatible lottery in the case with no dummy items gives our $(n-1)$-connectedness result. Further, the more general, parameterized version of our lottery complex which we define in \Cref{def:configuration-complex} can be seen as the full parameterized family of complexes of \citet{AlonFranklLovasz1986} defined above, extended to also accommodate dummy items. Unsurprisingly, due to this relationship, our proof of connectivity for our complex in \Cref{thm:configuration-connectivity} uses the same standard topological techniques as the proof of \citet{AlonFranklLovasz1986}. The main technical difference comes from the additional complexities introduced by the dummy items in our lotteries.

For an arbitrary number of agents with identical valuations, we use the prime-factor recursion and rectangle-separation result of \citet{AAK2026}. A related recursion appears in the segment-equipartition theorem of \citet{AvvakumovKarasev2023}.

\paragraph{Lotteries.}
For additive goods, \citet{FreemanShahVaish2020} construct lotteries that are envy-free in expectation and EF1 in every realized allocation. In our proofs, lotteries over partial allocations provide a continuous domain on which to equalize scores. Restrictions on their supports allow a suitable lottery to be converted into one balanced $\EFoneone$ allocation for arbitrary valuations.

\paragraph{Nonadditive discrepancy.}
Our corollary on balanced partitions with bounded value spread can be interpreted as a non-additive discrepancy guarantee for two functions: the common valuation $f$ and cardinality $S\mapsto |S|$. \citet{HollenderEtAl2026} and \citet{DupreFujii2025} study discrepancy for general families of nonadditive functions with bounded marginals. Their proofs also use topological equalization of continuous extensions.

\paragraph{Graph partitions.}
\citet{CaroYuster2009} study disjoint induced subgraphs of equal order and size, and also give a criterion for equality of more general graph parameters. Our application gives $k$ disjoint induced subgraphs of equal order and equal parameter value when deleting a vertex decreases the integer-valued parameter by at most one. For induced-subgraph densities, \citet{BarmanVerma2026} obtain partitions with spread at most $4$, improved to $1$ by \citet{HosseiniEtAl2025Equitable}; we obtain sharp bounds under balancedness.

\section{Preliminaries}
\label{sec:prelim}

Let $M$ be a set of $m$ \emph{items} and $[n]=\{1,\ldots,n\}$ the \emph{agents}, where $n\ge1$. A \emph{partial allocation} $A=(A_1,\ldots,A_n)$ is an ordered tuple of pairwise disjoint subsets of $M$, where $A_i$ typically denotes the bundle of items allocated to agent $i$. The allocation is \emph{complete} if all items are allocated, i.e., $\cup_{i \in [n]} A_i = M$; hereinafter, all allocations will be assumed to be complete unless stated otherwise. An allocation $A$ is \emph{balanced} if every bundle $A_i$ has size $\lfloor \nicefrac{m}{n}\rfloor$ or $\lceil \nicefrac{m}{n}\rceil$. For the original allocation instance, let $q=\lceil \nicefrac{m}{n}\rceil$; in auxiliary constructions, $q$ may instead be a prescribed target bundle size.

Each agent $i$ has a valuation $v_i:2^M\to\R$, which is arbitrary unless stated otherwise. We say that $v_i$ is \emph{nondecreasing} (the goods setting) if $v_i(S)\le v_i(T)$ whenever $S\subseteq T$, and \emph{nonincreasing} (the chores setting) if the reverse inequality holds. Crucially, we make \emph{no} such monotonicity assumptions, and we also do \emph{not} assume normalized valuations which assign zero value to the empty bundle. 

\subsection{Fairness}\label{sec:prelim-fairness}
The following fairness criterion is central to our work. 

\begin{definition}[Envy-freeness up to one good and one chore]
An allocation $A$ is \emph{envy-free up to one good and one chore}, denoted $\EFoneone$, if, for every $i,j \in [n]$, there are $C\subseteq A_i$ and $G\subseteq A_j$ with $|C|,|G|\le1$ such that
\[
v_i(A_i\setminus C)\ge v_i(A_j\setminus G).
\]
\end{definition}

In words, this requires that no agent $i$ envies any other agent $j$ after removing at most one item from agent $j$'s bundle and at most one item from her own bundle. The item removed from agent $j$'s bundle $A_j$ will be one that agent $i$ assigns a positive marginal value in $A_j$ (a good) and the item removed from her own bundle $A_i$ will be one agent $i$ assigns a negative marginal value in $A_i$ (a chore). 

For a nondecreasing valuation (goods), restoring any item removed from $A_i$ keeps agent $i$ envy-free of agent $j$, so we only need to remove an item from $A_j$. In this setting, $\EFoneone$ coincides with the more popular EF1 criterion. Similarly, for a nonincreasing valuation (chores), restoring any item removed from $A_j$ keeps agent $i$ envy-free of agent $j$, so we only need to remove an item from $A_i$, making $\EFoneone$ coincide with how EF1 is defined for chores. In general, $\EFoneone$ is weaker than EF1 as the latter is traditionally defined to allow the removal of at most one item from $A_i \cup A_j$ (i.e., one from either $A_i$ or $A_j$, not one from each). However, as we argued in the introduction, this stronger criterion is incompatible with balancedness, making $\EFoneone$ the leading choice.

Let us dissect the $\EFoneone$ definition a bit further. For a bundle $B$, define
\[
L_i(B)=\min_{D\subseteq B,\ |D|\le1}v_i(B\setminus D),
\qquad
U_i(B)=\max_{D\subseteq B,\ |D|\le1}v_i(B\setminus D).
\]
These are the least and greatest values obtainable by removing at most one item; both equal $v_i(\varnothing)$ when $B=\varnothing$. In the $\EFoneone$ definition, the two deletions can be chosen independently, so
\[
A\text{ is }\EFoneone
\quad\Longleftrightarrow\quad
U_i(A_i)\ge L_i(A_j)\quad\text{for all }i,j.
\]
If all agents share the same valuation $v$, we omit the agent subscript and write $L$ and $U$. In this case the comparison criterion simplifies further to
\begin{equation}
\max_j L(A_j)\le\min_i U(A_i)
\quad\Longleftrightarrow\quad
\bigcap_{i=1}^n[L(A_i),U(A_i)]\ne\varnothing.
\label{eq:common-threshold}
\end{equation}
Thus, $\EFoneone$ becomes equivalent to the existence of a common number $t$ such that $L(A_i)\le t\le U(A_i)$ for all agents $i$. 

Throughout the paper, we use the shorthand $B-x$ for $B\setminus\{x\}$ and $B+x$ for $B\cup\{x\}$. 

\subsection{Dummy items}\label{sec:prelim-dummy}
Because it is easier to work with \emph{exactly balanced} allocations where bundle sizes are equal, we introduce a set $D$ of $d = nq-m$ dummy items, which do not affect the value of any agent in any bundle. That is, we extend the valuation of each agent $i$ to $v_i:2^{M \cup D} \to \R$ such that for all $S \subseteq M \cup D$, $v_i(S) = v_i(S \cap M)$. Note that balancedness for $M \cup D$ becomes exact, demanding that each bundle have size exactly $q$. We refer to the items in $M$ as \emph{real items} and a bundle from $M \cup D$ as an \emph{augmented bundle}. 

We seek a balanced $\EFoneone$ allocation $B=(B_1,\ldots,B_n)$ of $M \cup D$ in which each bundle $B_i$ contains at most one dummy item, since the allocation $A=(A_1,\ldots,A_n)$ of $M$ resulting from removing all dummy items from $B$ is also balanced and $\EFoneone$. Each $B_i$ consists of $q$ items with at most one dummy item, so removing the dummy items yields $A_i$ of size either $q$ or $q-1$. Dummies do not affect values, so $L_i(A_j)=L_i(B_j)$ and $U_i(A_i)=U_i(B_i)$ for all $i,j\in[n]$.

\subsection{Compatible lotteries}
\label{subsec:compatible-lotteries}

In order to construct a deterministic balanced $\EFoneone$ allocation of $M \cup D$ with at most one dummy item per bundle, our proofs first construct a special lottery over near-balanced partial allocations of $M\cup D$, use it to choose a bundle for each agent, and then assign the unallocated items to make the allocation complete.

First, we define a common lottery structure that all our proofs use. Formally, a \emph{lottery} is a probability distribution over a finite family of partial allocations of $M \cup D$; its \emph{support} consists of the partial allocations with strictly positive probability. We consider partial allocations $X = (X_1,\ldots,X_k)$ of $M \cup D$ into $k$ pairwise disjoint bundles, where $k$ need not be equal to the number of agents. We refer to the indices in $[k]$ as \emph{positions}. We use $s,s'$ to index positions before owners are assigned, and $i,j$ to index agents and their assigned bundles.

\begin{definition}[Compatible lotteries]
\label{def:compatible-lottery}
Fix any number of positions $k\ge1$, bundle size $r\ge1$, and dummy bound $c\ge0$. A family $\mathcal S$ of partial allocations of $M\cup D$ to $k$ positions is $(k,r,c)$-\emph{compatible} if the following conditions hold.
\begin{enumerate}
    \item $|X_s|=r$ for every $X\in\mathcal S$ and $s\in[k]$.
    \item Its \emph{pools}, given by $P_s=\bigcup_{X\in\mathcal S}X_s$ for $s\in[k]$, are pairwise disjoint and contain at most $c$ dummy items each, i.e., $P_s \cap P_{s'} = \emptyset$ for all $s,s' \in [k]$ with $s \neq s'$ and $|P_s\cap D|\le c$ for all $s \in [k]$. 
\end{enumerate}
A lottery $\lambda$ is $(k,r,c)$-compatible if its support is $(k,r,c)$-compatible. We will omit stating the parameters when their choices are clear from the context.  
\end{definition}

Compatible lotteries are useful because we can easily convert them into partial allocations over the $k$ positions by allocating some subset $B_s\subseteq P_s$ to each $s\in [k]$. The pools being disjoint implies that no item is allocated more than once.

\subsection{A Topological View}\label{sec:prelim-topology}
We view compatible families of partial allocations as a \emph{simplicial complex}, and then view probability distributions over compatible families as points in the geometric space induced by the simplicial complex. This allows us to apply topological arguments to compatible lotteries.

\begin{definition}[Simplicial complex]
A finite \emph{simplicial complex} on a finite vertex set $V$ is a nonempty collection $K\subseteq 2^V$ that contains every singleton ($\{v\}\in K$ for $v\in V$) and is closed under taking subsets (if $F\in K$ and $F'\subseteq F$, then $F'\in K$). The members of $K$ are its \emph{faces}. Its \emph{dimension} is $\max_{F\in K}(|F|-1)$. A \emph{subcomplex} is a subcollection of faces that is itself a simplicial complex on a subset of $V$.
\end{definition}

Fix $k,r,c$ and a nonempty finite family $\mathcal U$ of partial allocations of $M\cup D$ to $k$ positions, with each bundle in each partial allocation in $\mathcal U$ having size $r$ and containing at most $c$ dummy items. The family $\mathcal U$ need not itself be $(k,r,c)$-compatible. Define
\[
K=\{\mathcal S\subseteq\mathcal U:\mathcal S\text{ is compatible}\}.
\]
Every singleton is compatible by the assumptions on $\mathcal U$, and every subfamily of a compatible family is compatible. Thus $K$ is a simplicial complex whose vertices are the partial allocations in $\mathcal U$ and whose faces are their compatible subfamilies.

The \emph{geometric realization} of this complex is
\[
|K|=\left\{(\lambda_X)_{X\in\mathcal U}\in\R_{\ge0}^{\mathcal U}:
\sum_{X\in\mathcal U}\lambda_X=1,\quad
\operatorname{supp}(\lambda)\in K\right\}.
\]
A point of $|K|$ is a probability distribution over a compatible subset of $\mathcal U$. For each nonempty face $\mathcal S$, the lotteries with support contained in $\mathcal S$ form a simplex of dimension $|\mathcal S|-1$. These simplices meet along their common faces. We use a finite complex and its geometric realization interchangeably.

\begin{example}[Understanding the simplicial complex of compatible lotteries]\label{ex:complex}
Let $M=\{a,b,c,d\}$ and consider $k=2$ positions. Then $q=m/k=2$ and $r=q-1=1$. There are no dummy items, so the dummy constraint is vacuous. Consider a family $\mathcal U$ of three partial allocations, each assigning one item to each position (i.e., one item short of balancedness):
\[
A=(\{a\},\{b\}),\qquad
B=(\{a\},\{c\}),\qquad
C=(\{b\},\{d\}).
\]
The pairs $\{A,B\}$ and $\{B,C\}$ are compatible. The pair $\{A,C\}$ is not: its pools $P_1=\{a,b\}$ and $P_2=\{b,d\}$ overlap at $b$. The resulting complex has vertices $A,B,C$, two edges $\{A,B\}$ and $\{B,C\}$, and no two-dimensional face. Its realization consists of the two solid segments in \Cref{fig:compatibility-complex}. For coordinates ordered as $(A,B,C)$, note that lotteries of the form $(\alpha,1-\alpha,0)$ and $(0,1-\beta,\beta)$, for $\alpha,\beta \in [0,1]$, are in the geometric realization of this complex but no lottery that places a positive probability on both $A$ and $C$ is. 

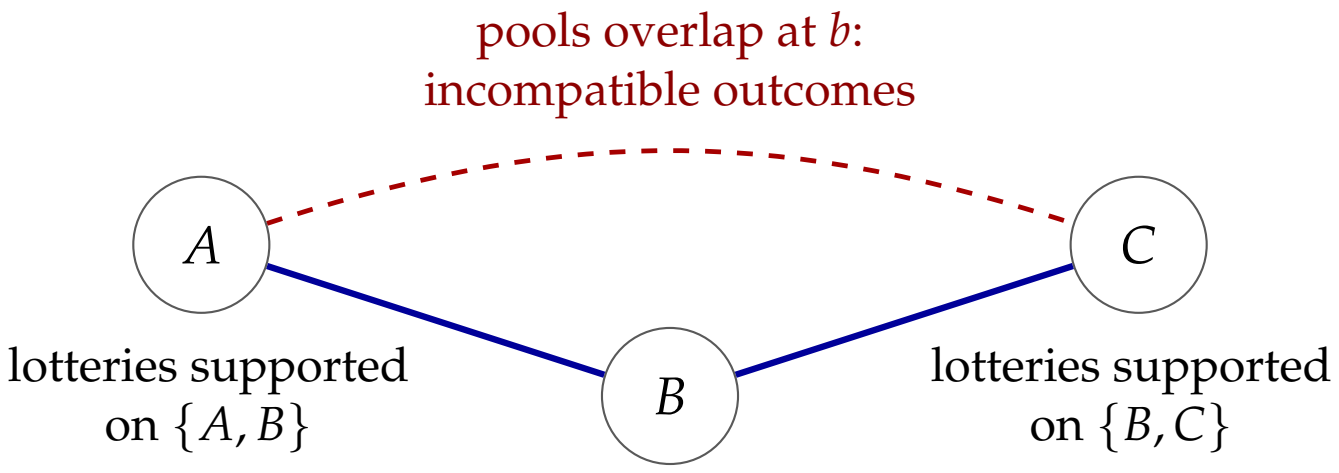
\begin{figure}[H]
\centering
\begin{tikzpicture}[
  >=Latex,
  outcome/.style={draw=black!65,fill=white,circle,minimum size=9mm,inner sep=1pt,font=\small},
  allowed/.style={draw=blue!60!black,line width=1.2pt},
  forbidden/.style={draw=red!65!black,dashed,line width=.9pt}
]
\node[outcome] (A) at (-3.1,0) {$A$};
\node[outcome] (B) at (0,-1.0) {$B$};
\node[outcome] (C) at (3.1,0) {$C$};
\draw[allowed] (A) -- node[below left=1pt,font=\footnotesize,align=center] {lotteries supported\\on $\{A,B\}$} (B);
\draw[allowed] (B) -- node[below right=1pt,font=\footnotesize,align=center] {lotteries supported\\on $\{B,C\}$} (C);
\draw[forbidden] (A) to[bend left=18] node[above=2pt,font=\footnotesize,align=center,text=red!55!black] {pools overlap at $b$:\\incompatible outcomes} (C);
\end{tikzpicture}
\caption{The simplicial complex of compatible lotteries on three partial allocations. Each solid segment is a probability simplex. The dashed segment and the filled triangle are absent.}
\label{fig:compatibility-complex}
\end{figure}
\end{example}

\subsection{Connectivity and symmetry}
\label{subsec:topological-definitions}

Our topological existence arguments use symmetry together with sufficiently high connectivity.

\begin{definition}[Connectivity]
For $\kappa\ge0$, (the geometric realization of) a nonempty simplicial complex $K$ is $\kappa$-connected if every continuous map from a sphere of dimension at most $\kappa$ into $|K|$ extends continuously over the ball bounded by that sphere. By convention, $(-1)$-connected means nonempty.
\end{definition}

0-connected means path connected, 1-connected additionally means that every loop can be filled, and so on. 

Throughout the paper, we use families of partial allocations that are closed under permuting the $k$ positions (i.e., relabeling the bundles). Our topological arguments exploit this symmetry. We also heavily use continuous maps from one simplicial complex to another which respect relabelings.

\begin{definition}[Group action and equivariance]
Let $S_k$ be the group of permutations of $[k]$, with identity $e$. An \emph{action} of $S_k$ on a finite simplicial complex $K$ assigns a continuous map $x\mapsto\sigma x$ from $|K|$ to itself to each $\sigma\in S_k$, such that $ex=x$ and $(\sigma\tau)x=\sigma(\tau x)$ for all $\sigma,\tau\in S_k$ and $x\in|K|$.

A continuous map $f:|K|\to|L|$ between simplicial complexes $K$ and $L$, both with $S_k$-actions, is \emph{equivariant} if $f(\sigma x)=\sigma f(x)$ for every $\sigma\in S_k$ and $x\in|K|$. The same definition applies to maps into $\R^k$, where $S_k$ acts by permuting coordinates.
\end{definition} 

Our primary use of this definition is to relabel bundle positions: a permutation $\sigma$ moves the bundle at position $s$ to position $\sigma(s)$, for each $s \in [k]$. On lotteries, it relabels each supported allocation while keeping the probability of the allocation unchanged. If our family of partial allocations $\mathcal U$ is closed under relabelings, this defines an $S_k$-action on the corresponding simplicial complex and its geometric realization. 
Equivariance means that relabeling the input partial allocation or lottery before applying a map gives the same result as relabeling the output allocation or lottery after applying the map.

\begin{example}[Illustrating connectivity and permutation symmetry.]\label{ex:connect-permute}
Let us return to the family of partial allocations $\mathcal U=\{A,B,C\}$ from \Cref{ex:complex}. The space $|K|$ is connected in every dimension. Indeed, sliding every point toward $B$ lets us continuously shrink any loop to $B$, and the same motion gives fillings for continuous maps from higher-dimensional spheres. However, $\mathcal U$ is not closed under swapping the two bundle labels. 

So, let us consider the three partial allocations obtained by swapping bundles in $A$, $B$, and $C$:
\[
A'=(\{b\},\{a\}),\qquad
B'=(\{c\},\{a\}),\qquad
C'=(\{d\},\{b\}).
\]

The expanded family $\mathcal U'=\{A,B,C,A',B',C'\}$ is now closed under the $S_2$-action. As shown in \Cref{fig:symmetric-compatibility-complex}, the maximal faces of its compatibility complex $K'$ are the two filled triangles $\{A,B,C'\}$ and $\{A',B',C\}$, together with the edges $BC$ and $B'C'$. For example, $\{A,B,C'\}$ is compatible because its pools are $\{a,d\}$ and $\{b,c\}$. The space $|K'|$ is path connected but not $1$-connected: the loop $B\to C\to B'\to C'\to B$ does not extend to a disk in $|K'|$. 

The permutation $\sigma\in S_2$, which swaps the two bundle positions, maps the left triangle to the right triangle via a half-turn (e.g., sending the midpoint of the $A$-$B$ edge, i.e., lottery that uniformly randomizes between $A$ and $B$, to the midpoint of the $A'$-$B'$ edge), and maps the $B$-$C$ edge to the $B'$-$C'$ edge.

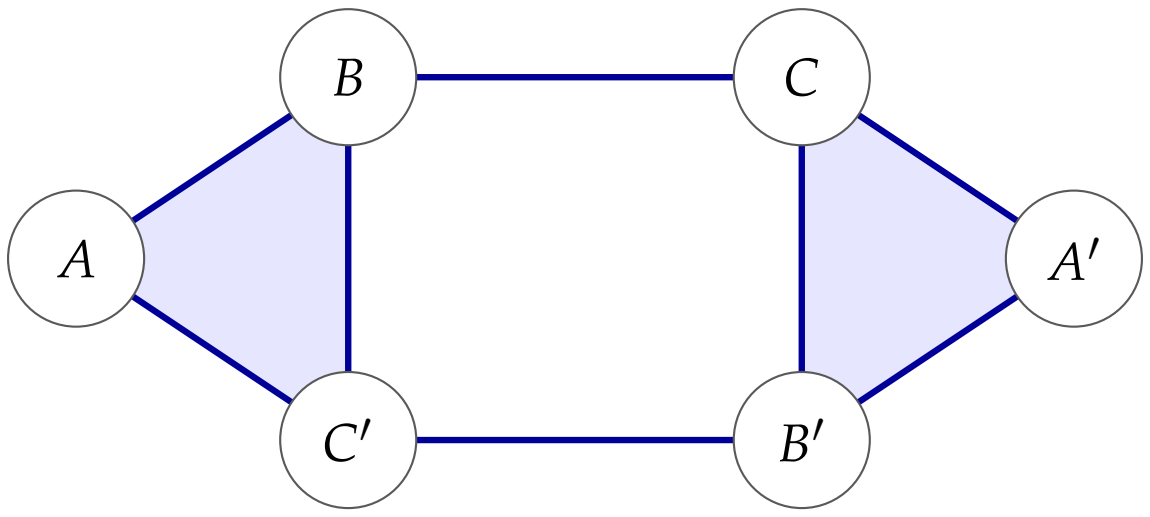
\begin{figure}[H]
\centering
\begin{tikzpicture}[
  outcome/.style={draw=black!65,fill=white,circle,minimum size=9mm,inner sep=1pt,font=\small},
  allowed/.style={draw=blue!60!black,line width=1.2pt}
]
\coordinate (a) at (-3.3,0);
\coordinate (b) at (-1.5,1.2);
\coordinate (cp) at (-1.5,-1.2);
\coordinate (ap) at (3.3,0);
\coordinate (c) at (1.5,1.2);
\coordinate (bp) at (1.5,-1.2);
\fill[blue!10] (a) -- (b) -- (cp) -- cycle;
\fill[blue!10] (ap) -- (bp) -- (c) -- cycle;
\draw[allowed] (a) -- (b) -- (cp) -- cycle;
\draw[allowed] (ap) -- (bp) -- (c) -- cycle;
\draw[allowed] (b) -- (c) (cp) -- (bp);
\node[outcome] at (a) {$A$};
\node[outcome] at (b) {$B$};
\node[outcome] at (cp) {$C'$};
\node[outcome] at (ap) {$A'$};
\node[outcome] at (c) {$C$};
\node[outcome] at (bp) {$B'$};
\end{tikzpicture}
\caption{The enlarged compatibility complex $K'$: two filled triangles $ABC'$ and $A'B'C$, joined by the edges $BC$ and $B'C'$. The central loop $B\to C\to B'\to C'\to B$ is not filled.}
\label{fig:symmetric-compatibility-complex}
\end{figure}
\end{example}

If the set of underlying items in a compatible lottery changes, it will be useful to continuously transform one equivariant map to a new equivariant map, while preserving equivariance.

\begin{definition}[Homotopy]
A \emph{homotopy} between maps $f_0,f_1:K\to L$ is a continuous map $H:K\times[0,1]\to L$ with $H(x,0)=f_0(x)$ and $H(x,1)=f_1(x)$. It is equivariant if every map $H(\cdot,t)$ is equivariant. A \emph{deformation retraction} onto a subspace $K_0\subseteq K$ is a homotopy from the identity to a map into $K_0$ that leaves every point of $K_0$ fixed throughout.
\end{definition}

A useful fact about deformation retractions is that they preserve connectivity in both directions. Intuitively, the deformation slides $K$ onto $K_0$ without creating or removing an unfillable loop or higher-dimensional sphere. 

\begin{proposition}[Connectivity under deformation retraction]
\label{prop:deformation-retraction}
Let $K$ be a finite simplicial complex and $K_0$ a subcomplex.
If $K$ deformation retracts onto $K_0$, then, for every integer
$\kappa\ge-1$, $K$ is $\kappa$-connected if and only if $K_0$ is.
\end{proposition}

\begin{example} Return to the lottery space in \Cref{ex:complex}, consisting of the edges $AB$ and $BC$. Take any lottery and gradually transfer its probability on $A$ or $C$ to $B$. Halfway through, half of that probability has moved to $B$; at the end, the lottery chooses $B$ with certainty. Every intermediate lottery stays on its original edge, so compatibility is preserved.
Apply this procedure to every lottery simultaneously. At each stage, it defines a continuous map from the lottery space to itself. Initially, this map leaves every lottery unchanged; finally, it sends every lottery to $B$. Thus, this transformation is a homotopy.

The example has an additional property: the lottery concentrated on $B$ stays unchanged throughout. Thus we have continuously collapsed the whole lottery space onto a smaller space, here a single point, while keeping that smaller space fixed. This is a {deformation retraction}. Thus, the corresponding simplicial complex has the same connectivity as a point: it is $\kappa$-connected for every $\kappa$.\end{example}

\subsection{Equalizing scores}
\label{sec:equalize-scores}

We are interested in finding not just any compatible lottery, but one with some desired fairness property. Generally, this property will take the form of equalizing some scores across the bundle positions. 

Specifically, we assign one real score to each labeled position. Each score may depend on the whole lottery, but it must vary continuously with the probabilities, and relabeling positions must permute the scores. We use two consequences of equivariant topology. The first shows the existence of a lottery that equalizes these scores whenever the space is sufficiently connected. The second controls simultaneous zeros as additional parameters vary. 
Their proofs are given in \Cref{sec:topology-proofs}.

\begin{restatable}[Equalizing scores]{lemma}{equalizingscores}
\label{lem:equalizing-scores}
Let $k\ge2$ be a prime power, and let $K$ be a $(k-2)$-connected finite simplicial complex with an $S_k$-action. Let $c:K\to\R^k$ be continuous and equivariant under permutation of coordinates. Then some $x\in K$ satisfies
\[
c_1(x)=\cdots=c_k(x).
\]
\end{restatable}

When $k=2$, the lemma is the intermediate-value argument. Take any point $y \in K$ with scores $(c_1,c_2)$ and swap its two positions to obtain $z \in K$ with permuted scores $(c_2,c_1)$. The score difference changes from $c_1-c_2$ to $c_2-c_1$. Since $K$ is path connected, take any path connecting $y$ to $z$. The score difference changes continuously along this path, so it must vanish at some point $x$ along the path. The lemma extends this conclusion to prime-power numbers of positions more generally, and can be proved as a consequence of Volovikov's theorem~\citep{Volovikov1996}, a topological generalization of the more well-known Borsuk-Ulam theorem.

In \Cref{sec:identical-prime-power}, where we consider a prime-power number of agents sharing an identical valuation $v$, the score at position $s$ under a lottery $\lambda$ is simply the expected utility $c_s(\lambda)=\mathbb E_\lambda[v(X_s)]$. Equalizing this score yields equal expected utility at every position, which is why we denote compatible lotteries with this property as \emph{equitable lotteries}. We also use this lemma in \Cref{sec:heterogeneous}, with a more elaborate choice of scores that accounts for heterogeneous valuations of the agents and the mapping that matches each agent to their most preferred bundle in an allocation. 

In \Cref{sec:identical-any-n}, we extend the identical valuations guarantee to an arbitrary number of agents $n$ using a recursion along the prime factorization of $n$. At each level of the recursion, we build a continuous \emph{recording function}, whose zero at a subset of items and a real value $t$ certifies the existence of an equitable compatible lottery using those items with common expected value $t$. We require the recording function to be negative at the lower endpoint of the target interval and positive at the upper endpoint. 

Consider a node in the recursion that divides a set of items between its $p$ children, where $p$ is a prime. It needs to find a compatible lottery using its available items into $p$ positions such that the (identical) recording functions of all its $p$ children have zeros for the items in their respective pools at the same value $t$. At each position, use the expected value of the child’s recording function as the score. The equalizing-scores lemma can make these expected scores equal, but their common value need not be zero. Continuously varying $t$ does not directly resolve this as the lemma gives no continuous choice of equalizing lotteries. The following \emph{pathwise separation} lemma guarantees that every continuous path from a low target to a high target encounters a point at which some compatible lottery makes all expected child scores zero, even as the available items change. This lets us construct a continuous recording function at the parent node and work our way up the recursion tree.

In the lemma statement, we use a finite graph $J$ to record item exchanges and rescale the interval of possible values of $t$ to $[0,1]$.

\begin{restatable}[Pathwise separation]{lemma}{pathwiseseparation}
\label{lem:pathwise-separation}
Let $p$ be prime, let $K$ be a $(p-2)$-connected finite simplicial complex with a continuous $S_p$-action, and let $J$ be a finite graph, with each edge realized as a copy of $[0,1]$. Suppose
$
T:K\times J\times[0,1]\longrightarrow\R^p
$
is continuous and satisfies $T(\sigma x,j,t)=\sigma T(x,j,t)$, where the action on $\R^p$ permutes coordinates. Assume that
\[
T_s(x,j,0)<0<T_s(x,j,1)
\qquad(x\in K,\ j\in J,\ s\in[p]).
\]
Then the set
\[
Z=\{(j,t)\in J\times[0,1]:T(x,j,t)=0\text{ for some }x\in K\}
\]
meets every continuous path from $J\times\{0\}$ to $J\times\{1\}$.
\end{restatable}

The group $S_p$ relabels $x$ and permutes the output coordinates $T_s$, while leaving the target $t$ and the item parameter $j$ fixed. At any fixed $(j,t)$, \Cref{lem:equalizing-scores} gives an $x$ with $T_1(x,j,t)=\cdots=T_p(x,j,t)$. The stronger conclusion of \Cref{lem:pathwise-separation} concerns the simultaneous zeros: $Z$ consists of parameter pairs $(j,t)$ for which all $T_s$ vanish at some $x$. This witnessing point $x$ may differ from one pair to another and need not be chosen continuously.

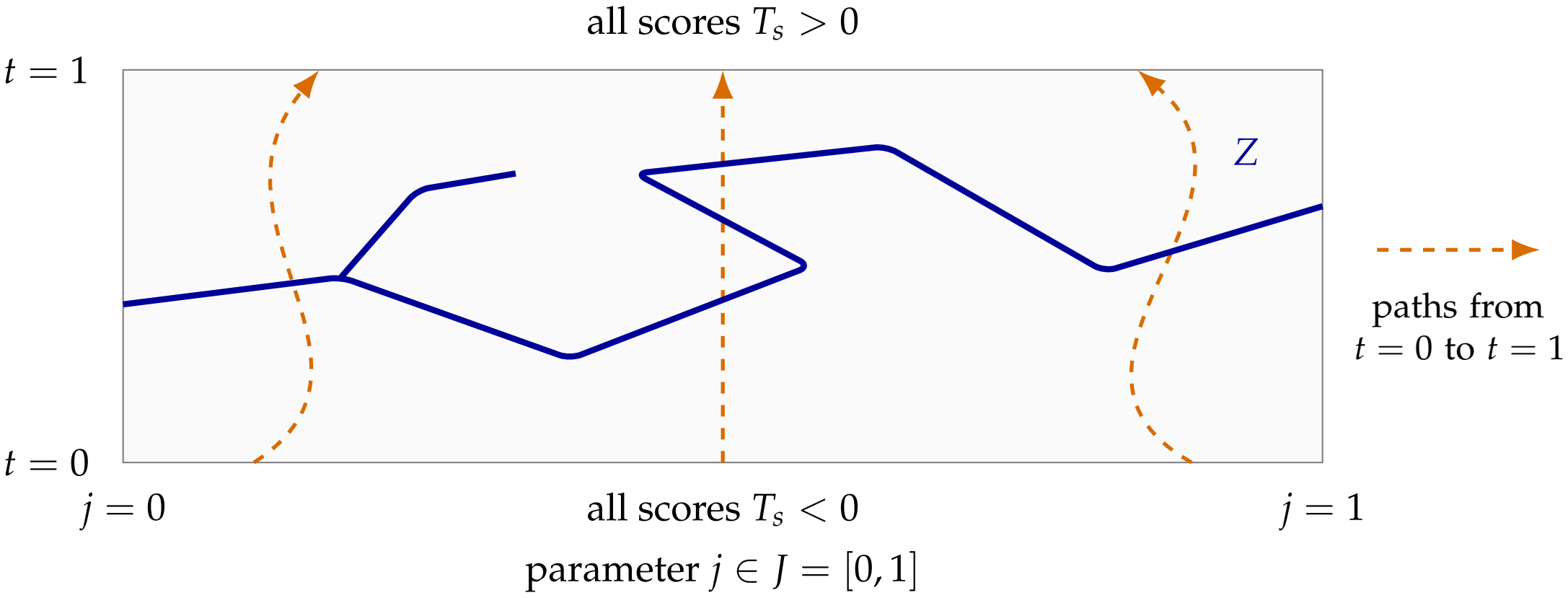
\begin{figure}[H]
\centering
\begin{tikzpicture}[
  >=Latex,
  font=\small,
  zero/.style={draw=blue!60!black,line width=1.6pt,rounded corners=3pt},
  crossing/.style={draw=orange!85!black,line width=1pt,dashed,->}
]
\fill[black!2] (0,0) rectangle (11,3.6);
\draw[black!50] (0,0) rectangle (11,3.6);
\node[left=5pt] at (0,0) {$t=0$};
\node[left=5pt] at (0,3.6) {$t=1$};
\node[above=4pt] at (5.5,3.6) {all scores $T_s>0$};
\node[below=4pt] at (5.5,0) {all scores $T_s<0$};
\node[below=4pt] at (0,0) {$j=0$};
\node[below=4pt] at (11,0) {$j=1$};
\node at (5.5,-1.0) {parameter $j\in J=[0,1]$};

\draw[crossing] (1.2,0)
  .. controls (2.6,.9) and (.65,2.2) .. (1.8,3.6);
\draw[crossing] (5.5,0) -- (5.5,3.6);
\draw[crossing] (9.8,0)
  .. controls (8.2,.9) and (10.7,2.4) .. (9.3,3.6);

\draw[zero] (0,1.45) -- (2,1.7) -- (4.1,.95) -- (6.3,1.8)
  -- (4.7,2.65) -- (7,2.9) -- (9,1.75) -- (11,2.35);
\draw[zero] (2,1.7) -- (2.7,2.5) -- (3.6,2.65);
\node[text=blue!60!black,fill=black!2,inner sep=2pt] at (10.3,2.85) {$Z$};

\draw[crossing] (11.5,1.95) -- (13.0,1.95);
\node[align=center,text width=2cm,font=\footnotesize] at (12.25,1.25)
  {paths from\\$t=0$ to $t=1$};
\end{tikzpicture}
\caption{Pathwise separation in the illustrative case $J=[0,1]$. The projected zero set $Z$ meets every path from the lower threshold boundary to the upper one, as in \Cref{lem:pathwise-separation}.}
\label{fig:pathwise-separation}
\end{figure}

An affine change of the threshold parameter gives the same statement on any interval $[L,H]$ with $L<H$. The proof in \Cref{sec:aak-diffs} derives the lemma from AAK's rectangle separation result \citep[Claim 5.4]{AAK2026}. \Cref{fig:pathwise-separation} illustrates the conclusion when $J$ is a single edge, identified with $[0,1]$.

\section{Identical Valuations with a Prime-Power Number of Agents}
\label{sec:identical-prime-power}

We begin with the case of a prime-power number of agents having an identical valuation $v$. This case has the cleanest (but still quite nontrivial) proof, which helps the reader build intuition for the core argument: using topological existence results to prove the existence of a compatible lottery with an additional equitability criterion, and proving that the existence of such a lottery implies the existence of a balanced $\EFoneone$ allocation. 

Later, \Cref{sec:identical-any-n} will generalize this result to any number of agents with identical valuations by adding the extra recursion ingredient and using the pathwise separation lemma (\Cref{lem:pathwise-separation}) to coordinate various compatible lotteries along the recursion tree. \Cref{sec:heterogeneous} will generalize this result in a different direction, retaining a prime-power number of agents, but allowing them to have heterogeneous preferences, which will require replacing the simpler equitability criterion in the compatible lottery with a more careful extension. 

Let us state the main result of this section.

\identicalprimepower*

As we argued in \Cref{sec:prelim-fairness}, for identical valuations, $\EFoneone$ is equivalent to finding a single common threshold $t$ that simultaneously upper bounds each agent's lowest one-deletion value and lower bounds each agent's highest one-deletion value: 
\begin{equation}\label{eq:common-threshold-atmost-one}
\exists t \in \R, \forall i \in [n] : L(A_i) \le t \le U(A_i). 
\end{equation}

Further, we will follow the convention set in \Cref{sec:prelim-dummy}, in which we add a set $D$ of $nq-m$ dummy items and seek an $\EFoneone$ allocation $A$ of $M \cup D$ that is exactly balanced (each bundle has size exactly $q$) and each bundle contains at most one dummy item. Subsequently removing the dummy items will establish \Cref{thm:identical-prime-power} via \Cref{sec:prelim-dummy}.

For the case of exact balancedness, it turns out that we will be able to strengthen \emph{at most one deletion} to \emph{exactly one deletion}. For a nonempty bundle $B$, define
\[
L^1(B)=\min_{x\in B}v(B-x),
\qquad
U^1(B)=\max_{x\in B}v(B-x).
\]
Then, we will prove
\begin{equation}\label{eq:common-threshold-exactly-one}
\exists t \in \R, \forall i \in [n] : L^1(A_i) \le t \le U^1(A_i). 
\end{equation}
Since $L(B) \le L^1(B)$ and $U^1(B) \le U(B)$ for all bundles $B$ trivially, \Cref{eq:common-threshold-exactly-one} implies \Cref{eq:common-threshold-atmost-one}, proving the desired result. 

Our argument will use compatible lotteries (\Cref{def:compatible-lottery}) as an intermediary. Specifically, we will focus on $(n,q-1,1)$-compatible lotteries and seek one that equalizes the expected values of all $n$ bundles. 

\begin{definition}[Equitable compatible lottery]
\label{def:equitable-partial-lottery}
Recall that a lottery $\lambda$ over partial allocations is $(n,q-1,1)$-compatible if its support $\mathcal S$ consists of partial allocations $X$ of $M \cup D$ into $n$ bundles with $|X_s| = q-1$ for all $s \in [n]$, and the pools $P_s = \cup_{X \in \mathcal S} X_s$ are pairwise disjoint with at most one dummy item in each ($|P_s \cap D| \le 1$ for all $s \in [n]$). We say that such a lottery is \emph{equitable} if there exists a \emph{common expected value} $t\in\R$ such that $\mathbb E_\lambda[v(X_s)]=t$ for all $s \in [n]$. 
\end{definition}

Our argument is decomposed into two steps: (1) proving that the existence of an equitable $(n,q-1,1)$-compatible lottery implies the existence of an allocation satisfying \Cref{eq:common-threshold-exactly-one}, and (2) proving that an equitable $(n,q-1,1)$-compatible lottery exists by proving that an auxiliary complex representing these lotteries is sufficiently connected and invoking \Cref{lem:equalizing-scores}. The former is a purely combinatorial fair division argument that is presented in \Cref{subsec:identical-conversion}, while the latter is a topological argument that is presented in \Cref{subsec:compatible-connectivity}.

Throughout this section, we assume $q \ge 2$ without loss of generality. If the number of real items is at most $n$, then allocating at most one item to each agent yields the desired balanced $\EFoneone$ allocation (more specifically, after adding $n-m$ dummy items, allocating one to each agent satisfies \Cref{eq:common-threshold-exactly-one} because $L^1(A_i) = U^1(A_i) = v(\emptyset)$ for all $i \in [n]$). We will also refer to a bundle with exactly $q-1$ items as a \emph{short} bundle and one with exactly $q$ items as a \emph{full} bundle; dummy items are counted in both cases. 

\subsection{From an equitable lottery to an allocation}
\label{subsec:identical-conversion}

Our argument will start with an equitable compatible lottery, and choose a bundle of size either $q-1$ or $q$ for each agent. Then, it will try to add the unallocated items to the short bundles to make them full. This will run into an issue if an unallocated item $e$ is a dummy item but the short bundle $A_i$ already contains a dummy item. The following lemma allows swapping $e$ with a real item $z$ from a full bundle $A_j$ which has no dummy items, and adding $z$ to $A_i$ instead, all without breaking \Cref{eq:common-threshold-exactly-one} established for $A_j$. 

\begin{lemma}[Replacing one item]
\label{lem:replacement}
Let $t \in \R$, $B$ be a bundle such that $L^1(B)\le t\le U^1(B)$, and $e\notin B$. Then, some $z\in B$ satisfies $L^1((B-z)+e)\le t\le U^1((B-z)+e)$.
\end{lemma}
\begin{proof}
Choose $x,y\in B$ with $v(B-x)\ge t\ge v(B-y)$, this is possible by the definitions of $L^1$ and $U^1$. If $x=y$, then $v(B-x)=t$. Taking $z=x$ gives $B'=(B-x)+e$, and deleting $e$ from $B'$ yields a bundle of value exactly $t$, proving the claim. Suppose now that $x\ne y$, and let $C=(B-\{x,y\})+e$. 

If $v(C)\le t$, take $z=x$ and $B'=(B-x)+e$. Deleting $y$ from $B'$ gives $C$, while deleting $e$ gives $B-x$, so
\[
v(B'-y)=v(C)\le t\le v(B-x)=v(B'-e).
\]

If $v(C)>t$, take $z=y$ and $B'=(B-y)+e$. Deleting $e$ from $B'$ gives $B-y$, while deleting $x$ gives $C$, so
\[
v(B'-e)=v(B-y)\le t<v(C)=v(B'-x).
\]

In either case, we get that deleting some element from $B'$ can leave value at most $t$ and deleting some element can leave value at least $t$, so $L^1(B')\le t\le U^1(B')$.
\end{proof}

We are now ready to transform an equitable lottery into a balanced $\EFoneone$ allocation.

\begin{lemma}[From a lottery to an allocation]
\label{lem:lottery-to-integral}
Given an equitable \((n,q-1,1)\)-compatible lottery with common expected value \(t\), there is an allocation \(A\) of \(M\cup D\) with \(|A_i|=q\), at most one dummy item per bundle, and \(L^1(A_i)\le t\le U^1(A_i)\) for every \(i\). Removing the dummy items yields a balanced EF[1,1] allocation of \(M\).
\end{lemma}

\begin{figure}[htbp]
\centering
\begin{tikzpicture}[>=Latex,font=\small,
  witness/.style={draw=black!55,rounded corners=2pt,fill=blue!5,inner sep=4pt},
  selected/.style={circle,fill=orange!85!black,inner sep=2pt}]
\node[font=\small\bfseries] at (3.3,3.65) {An exchange path inside the pool $\mathbf{P_s}$};
\draw[->,black!65] (0,0) -- (6.7,0);
\draw[->,black!65] (0,0) -- (0,3.1) node[above] {value};
\draw[dashed,black!60] (0,1.4) node[left] {$t$} -- (6.5,1.4);
\draw[black!55,line width=.8pt] (.55,.6) -- (1.6,1.0) -- (2.7,.35)
  -- (3.8,2.2) -- (4.9,1.2) -- (6,2.7);
\draw[orange!85!black,line width=1.8pt] (2.7,.35) -- (3.8,2.2);
\foreach \x/\y in {.55/.6,1.6/1.0,4.9/1.2,6/2.7}
  \fill[black!65] (\x,\y) circle (1.6pt);
\node[selected] at (2.7,.35) {};
\node[selected] at (3.8,2.2) {};
\foreach \x/\lab in {0.55/F_0=X_s^\ell,6/F_\ell=X_s^h} 
  \node[below] at (\x,0) {$\lab$};
\foreach \x/\lab in {2.7/F_r,3.8/F_{r+1}}
  \node[below] at (\x,-.08) {$\lab$};
\foreach \x in {1.6,4.9}
  \node[below] at (\x,-.15) {$\ldots$};
\node at (3.3,-.8) {successive one-item exchanges};

\node[font=\small\bfseries] at (11.9,3.65) {Union of a crossing consecutive pair works};
\node at (11.9,3.05) {$B_s=F_r\cup F_{r+1}$,\quad $|B_s|=q$};
\draw[rounded corners=3pt,draw=black!55,fill=blue!5] (9.6,1.85) rectangle (14.2,2.65);
\node at (10.2,2.25) {$a$};
\node at (11.9,2.25) {$F_r \cap F_{r+1}$};
\node at (13.6,2.25) {$b$};
\draw[->,black!70] (10.4,1.85) -- (9.8,.85) node[midway,left] {delete $b$};
\draw[->,black!70] (13.4,1.85) -- (14,.85) node[midway,right] {delete $a$};
\node[witness] at (9.8,.45) {$F_r$};
\node[witness] at (14,.45) {$F_{r+1}$};
\node at (11.9,-.55) {$v(B_s-b)\le t\le v(B_s-a)$};
\end{tikzpicture}
\caption{Selecting a full bundle inside one position's pool in \Cref{lem:lottery-to-integral}. Supported bundles $F_0,F_\ell$ have values on opposite sides of $t$. Along a sequence of one-item exchanges, two consecutive bundles $F_r=R\cup\{a\}$ and $F_{r+1}=R\cup\{b\}$ have values bracketing $t$. Their union has size $q$, and deleting $a$ or $b$ recovers the two bundles.}
\label{fig:lottery-to-bundle}
\end{figure}
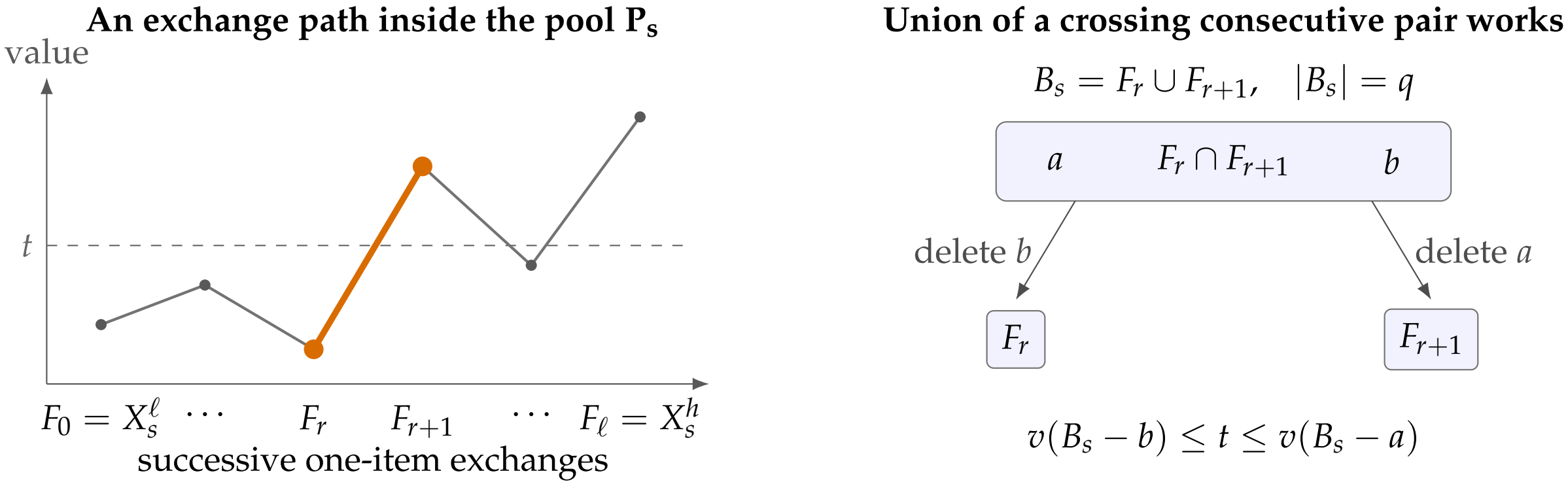

\begin{proof}
Let $\lambda$ be the given equitable $(n,q-1,1)$-compatible lottery with common expected value \(t\). Let $\mathcal S$ be the support of $\lambda$ with the pool at position $s$ defined as $P_s=\bigcup_{X\in \mathcal S}X_s$. Since $\lambda$ is compatible, we have that $|X_s| = q-1$ for all $s \in [n]$ and $X \in \mathcal S$, and that $(P_1,\ldots,P_n)$ are pairwise disjoint with each $P_s$ containing $|P_s \cap D| \le 1$ dummy item for all $s \in [n]$. 

\medskip\noindent\textbf{Selecting short or full bundles.} We will construct a partial allocation $B$ at the $n$ positions with the following property. Each $B_s$ will be selected from the corresponding pool $P_s$, and it will be either a short bundle ($|B_s|=q-1$) with value exactly $v(B_s) = t$ or a full bundle ($|B_s|=q$) with $L^1(B_s) \le t \le U^1(B_s)$.

Fix any position $s \in [n]$. Since $\mathbb E_\lambda[v(X_s)]=t$, either some $X_s$ occurring at this position has value exactly $v(X_s) = t$, or two such bundles $X_s^\ell$ and $X_s^h$ have values $v(X_s^\ell) < t$ and $v(X_s^h) > t$. In the first case, choose $B_s = X_s$; we have $|B_s| = q-1$ because every bundle in every realization of a compatible lottery is short and $v(B_s) = t$. 

In the second case, note that $|X_s^\ell| = |X_s^h| = q-1$. Take any bijection $\sigma$ between $X_s^\ell \setminus X_s^h$ and $X_s^h \setminus X_s^\ell$. Start with $X_s^\ell$, and iteratively swap each $e \in X_s^\ell \setminus X_s^h$ with $\sigma(e)$. This joins $X_s^\ell$ and $X_s^h$ via a sequence of bundles, $F_0 = X_s^\ell, F_1, \ldots, F_{\ell-1}, F_\ell = X_s^h$, where $|F_r| = q-1$ for each $r \in \{0,1,\ldots,\ell\}$, any consecutive pair of bundles $(F_r,F_{r+1})$ differs by a one-item exchange, and $\cup_{r=0}^\ell F_r \subseteq P_s$ (though intermediate bundles may not be realized in the support). This is illustrated in \Cref{fig:lottery-to-bundle}. Since $v(F_0) < t$ and $v(F_\ell) > t$, let $F_{r+1}$ be the first bundle in the sequence with value at least $t$, so $v(F_r)<t\le v(F_{r+1})$. Let $F_r \setminus F_{r+1} = \{a\}$ and $F_{r+1} \setminus F_r = \{b\}$. Choose the bundle $B_s = F_r\cup F_{r+1}$. Note that $|B_s| = q$ and deleting $b$ recovers $F_r$ with value below $t$ (so $L^1(B_s) < t$) and deleting $a$ recovers $F_{r+1}$ with value at least $t$ (so $U^1(B_s) \geq t$), as needed. 

Thus, we now have a partial allocation $B$ such that, for each $s \in [n]$, $B_s \subseteq P_s$, and either $|B_s| = q-1$ with $v(B_s) = t$ or $|B_s| = q$ with $L^1(B_s) \le t \le U^1(B_s)$. Note that each pool $P_s$, and hence each $B_s$, contains at most one dummy item. Assign each selected bundle $B_s$ to agent $i=s$. From this point onward, $B_i$ denotes the bundle owned by agent $i$. We will now turn this into a complete balanced allocation $A$ with at most one dummy item per bundle in which $L^1(A_i) \le t \le U^1(A_i)$ for all $i \in [n]$. 

\medskip\noindent\textbf{Completing short bundles directly.} Suppose $h$ bundles are short in $B$. Then, exactly $nq-h$ items are allocated in $B$ and $h$ items remain unallocated. We will turn all the short bundles in $B$ into full bundles. Note that any short bundle $B_i$ satisfies $v(B_i) = t$, so we can add any item $e$ to construct $B'_i = B_i+e$, and we will have the guarantee that
\[
L^1(B'_i) \le v(B_i) = t \le U^1(B'_i).
\]
First, take every unallocated real item and add it to a distinct short bundle arbitrarily. Since each short bundle contained at most one dummy item, the resulting bundle will also contain at most one dummy. Next, take every short bundle that contains no dummy items, and add an arbitrary unallocated dummy item to it. The resulting bundles contain exactly one dummy item.

\medskip\noindent\textbf{Completing the allocation using replacements.} At this point, we are left with some unallocated dummy items and an equal number of short bundles that already contain one dummy item each. Consider any short bundle $B_i$ with a dummy item and any unallocated dummy item $e$. Since there are at most $n$ dummy items and $e$ remains unallocated, there must be a bundle $B_j$ that contains no dummy items. Further, $B_j$ must be full, since we already completed all short bundles with no dummy items, and satisfy $L^1(B_j) \le t \le U^1(B_j)$. By \Cref{lem:replacement}, there exists a real item $z \in B_j$ such that $B'_j = (B_j-z)+e$ satisfies $L^1(B'_j) \le t \le U^1(B'_j)$. Hence, we can swap $z$ with $e$ in $B_j$, and add $z$ to $B_i$ to complete it, such that both resulting bundles contain exactly one dummy item and satisfy the condition on deleting one item.  Doing this for all remaining short bundles $B_i$ and unallocated items $e$ produces a complete allocation $A$ in which each bundle contains at most one dummy item, is full (i.e., $A$ is balanced), and $L^1(A_i) \le t \le U^1(A_i)$ for all $i\in [n]$. \Cref{sec:prelim-dummy} implies that removing the dummy items from $A$ yields a complete allocation of real items that is both balanced and $\EFoneone$.
\end{proof}

\subsection{Connectivity of compatible lotteries}
\label{subsec:compatible-connectivity}

Given \Cref{lem:lottery-to-integral}, it remains to prove that an equitable $(n,q-1,1)$-compatible lottery exists. The strategy is simple: assign each position a score that is the expected value of the bundle at that position and invoke \Cref{lem:equalizing-scores} to equalize these scores. This requires the space of $(n,q-1,1)$-compatible lotteries to be $(n-2)$-connected. 

Unfortunately, this does not generally hold. However, we can circumvent this by treating the dummy items as equivalent. More precisely, we identify partial allocations that agree on the real items assigned to every position and differ only in the labels of their dummy items. This gives an auxiliary complex whose points can still be represented by compatible lotteries with well-defined expected values. We prove that this complex with unlabeled dummies is $(n-1)$-connected, so
\Cref{lem:equalizing-scores} gives a point at which all expected values
agree. Any compatible lottery representing that point is equitable. 

The recursion in \Cref{sec:identical-any-n} requires connectivity bounds
for the auxiliary complex associated with more general
$(k,r,c)$-compatible lotteries. We now give its formal definition. 

\begin{definition}[Auxiliary complex of compatible lotteries]
\label{def:configuration-complex}
Fix integers $k\ge1$, $r\ge1$, and $c\ge0$. Let $M$ be a finite set of real items and $D$ a disjoint finite set of dummy items. The auxiliary complex $\calC_{k,r,c}(M,D)$ of $(k,r,c)$-compatible lotteries is defined as follows.
\begin{enumerate}
    \item Every partial allocation $X=(X_1,\ldots,X_k)$ of $M\cup D$ with $|X_s|=r$ and $|X_s\cap D|\le c$ for all $s\in[k]$ maps to a vertex. Two partial allocations $X$ and $X'$ map to the same vertex if and only if $X_s\cap M=X'_s\cap M$ for every $s\in[k]$.
    \item A family of vertices is a face if one can choose one partial allocation mapping to each vertex so that the chosen family is $(k,r,c)$-compatible in the sense of \Cref{def:compatible-lottery}.
\end{enumerate}
A compatible lottery maps to the point of the geometric realization of $\calC_{k,r,c}(M,D)$ obtained by assigning to each vertex the total probability of the allocations mapping to it. 
\end{definition}

A point of $\calC_{k,r,c}(M,D)$ assigns probabilities to the vertices of a face. Replacing those vertices by partial allocations that form a compatible family (which is possible due to condition 2 in \Cref{def:configuration-complex}) gives a compatible lottery. All partial allocations $X$ that map to the same vertex have the same value vector $(v(X_1),\ldots,v(X_k))$ because dummy items do not affect values. Hence, each vertex has a well-defined associated value vector, so every point in $\calC_{k,r,c}(M,D)$ has a well-defined expected value vector. Finally, relabeling positions preserves both the identification of vertices and the face condition, so it defines an $S_k$-action on the auxiliary complex.

The following lemma gives us the desired connectivity guarantee. This section needs only the first part ($M$ and $D$ as defined above, so $|M| + |D|=nq$) and $a=1$. While we use instance-specific variables $n$, $M$, and $D$ in the statement, the lemma and its proof use them independently of the original instance; in particular, $M$ and $D$ denote arbitrary finite pools of real and dummy items and $n$ can be any positive integer. This slight abuse of notation is intended to increase readability. The more general setting is used in \Cref{sec:identical-any-n} to extend the result to an arbitrary number of agents. 

As stated previously in \Cref{subsec:related_work}, this proof follows the same standard topological techniques used by \citet{AlonFranklLovasz1986} to prove connectivity of the similar complex they define for establishing bounds on Kneser hypergraph coloring. The main technical addition we introduce is the handling of dummy items present in our structure.

\begin{lemma}[Connectivity of the auxiliary complex]
\label{thm:configuration-connectivity}
Let $\calC_{n/a,aq-1,a}(M,D)$ be the auxiliary complex defined in \Cref{def:configuration-complex}, where $n\ge1$ and $q\ge2$ are integers, $a$ is a positive divisor of $n$, $|D|\le n$, and $|M|+|D|=nq$. Then $\calC_{n/a,aq-1,a}(M,D)$ is $(n/a-1)$-connected. Further, if instead $|M|+|D|=nq-1$, then $\calC_{n/a,aq-1,a}(M,D)$ is $(n/a-2)$-connected.
\end{lemma}

To prove the lemma, we will use the following special case of a well-known topological result, called the nerve theorem \citep[Theorem 10.6(ii)]{Bjorner1995}. A \emph{subcomplex} of a simplicial complex $K$ is a collection of its faces closed under taking subsets. A family of subcomplexes \emph{covers} $K$ if every face of $K$ belongs to at least one member of the family. We call each member a \emph{covering subcomplex}.

\begin{proposition}[Connectivity from a cover]
\label{prop:nerve}
Let a simplicial complex be covered by a nonempty finite family of subcomplexes with nonempty common intersection, and let $\kappa\ge0$. If every intersection of $h$ covering subcomplexes is $(\kappa-h+1)$-connected whenever $\kappa-h+1\ge0$, then the covered complex is $\kappa$-connected.
\end{proposition}

To prove \Cref{thm:configuration-connectivity}, we reduce the connectivity question to the same question for complexes with fewer available real items or smaller bundle sizes. To achieve this, we extend compatible lotteries (and their auxiliary complexes) to heterogeneous bundle sizes and dummy bounds: The bundle at position $s$ contains $r_s$ items, at most $c_s$ of which are dummies. We present this reduction via an induction on $m + \sum_s r_s$, where $m$ is the number of real items in the current instance. 

The base case is $r_s = 0$ for all $s$, in which case the auxiliary complex consists of a single vertex and thus has unbounded connectivity. For a general instance, we reduce it to an instance with smaller $m + \sum_s r_s$ based on $d$. If enough dummy items are available to max out every dummy bound, we show that all dummy items can be deleted (while reducing the size requirements $r_s$ and dummy bounds $c_s$ accordingly) without changing the connectivity, thus obtaining a smaller  $m + \sum_s r_s$. Otherwise, we construct a cover of the simplicial complex, such that the covering subcomplexes and their intersections all lead to instances with smaller  $m + \sum_s r_s$. Here, connectivity of the subcomplexes (by induction) along with \Cref{prop:nerve} gives the desired connectivity bound.

\begin{proof}[Proof of \Cref{thm:configuration-connectivity}]
Generalize the definition of a $(k,r,c)$-compatible family of partial allocations so that each position $s\in[k]$ has its own bundle size $r_s \ge 0$ and dummy bound $0\le c_s\le r_s$. Put $m=|M|$ and $d=|D|$. Define the corresponding auxiliary complex
as in \Cref{def:configuration-complex}, using the size requirement
$r_s$ and dummy-pool bound $c_s$ at each position $s$. For any partial allocation $X=(X_1,\ldots,X_k)$ meeting the bundle size and dummy constraints, let $d_s(X)=|X_s\cap D|$ for each $s\in[k]$ be the number of dummies used in $X_s$.

\medskip\noindent\textbf{Characterizing faces.} We want to characterize when a set of vertices forms a face in the auxiliary complex. By definition, a nonempty family $\mathcal S$ of vertices forms a face if there exist representative partial allocations $X$ for each vertex in $\mathcal S$ that are compatible. We claim that this is the case if and only if
$$
X_s\cap X'_{s'} \cap M=\emptyset\quad\forall(X,X'\in\mathcal S,\ s\ne s'),
\qquad \sum_{s\in[k]}\max_{X\in\mathcal S}d_s(X)\le d.
$$

For real items, it is clear that the first condition is an exact characterization of the requirement that a compatible family of partial allocations must use disjoint pools. For dummy items, the necessity of the second condition is immediate. Its sufficiency follows from the fact that having flexibility to choose a representative at each vertex amounts to the dummy items being unlabeled: we can assign, to each pool $P_s$, an arbitrary set of $\max_{X\in\mathcal S}d_s(X)$  many dummy items, disjoint for each $s \in [k]$. The condition implies that we do not run out of dummy items. Then, within each pool, every representative allocation $X$ can use an arbitrary subset of $d_s(X)$ many dummy items assigned to pool $P_s$. Now, each pool contains disjoint real items and at most $c_s$ disjoint dummy items. Thus, the chosen set of representative allocations form a compatible family. 

\medskip\noindent\textbf{Setting up the induction.} We lower bound connectivity in terms of the number of real items that can remain unassigned in a partial allocation that meets all bounds. At position $s$, at most $c_s$ items can be dummy items and there are $d$ dummy items available. Thus, at least $\sum_{s \in [k]} r_s - \min\{  d,\sum_{s \in [k]} c_s \}$ items in a partial allocation need to be real items.  We write \[\textstyle  \theta = m - \sum_{s \in [k]} r_s + \min\{d, \sum_{s \in [k]} c_s \}\] for the number of available real items in excess of this minimum requirement.

We prove that whenever $\theta\ge0$, the auxiliary complex is $(\theta-1)$-connected, by induction on $m+\sum_s r_s$. When every $r_s=0$, the complex consists of a single vertex, which has unbounded connectivity, so the claim holds. Henceforth, assume that some $r_s>0$. 
Based on $d$ in relation to $\sum_{s\in[k]}c_s$, we will either reduce the bundle size requirements by deleting dummy items, or reduce the number of real items through a cover to which \Cref{prop:nerve} applies.

\medskip\noindent\textbf{Induction step, case 1.} We first handle the case in which enough dummy items are available to fill every permitted dummy place, and there is at least one dummy permitted: $d\ge \sum_{s\in[k]}c_s>0$. Our goal is to reduce to an instance without dummy items. 

Pick any fixed order on $M$. At every vertex, retain only the first $r_s-c_s$ real items in the order and increase the dummy count to $c_s$, at each position $s$. 
For any face, its original and modified vertices together still satisfy the characterization of faces above: the real pools do not grow, and the maximum dummy counts sum to \(\sum_{s\in[k]}c_s\le d\). We can therefore linearly transfer probability from each original vertex to its modified vertex while remaining in the auxiliary complex. 
Vertices already having the maximum dummy count at every position remain unchanged. 
This gives a deformation retraction onto the subcomplex where every position $s$ includes $c_s$ dummy items. Thus, by \Cref{prop:deformation-retraction}, the subcomplex has the same connectivity as the original complex.

This subcomplex is isomorphic to the auxiliary complex with no dummy items, required bundle sizes $r_s-c_s$, and dummy bounds zero. The sum of the bundle requirements decreases by $\sum_{s\in [k] }c_s>0$, so this is a smaller instance for induction. Its value of $\theta$ is unchanged, because
$$
m-\sum_{s\in[k]}\bigl(r_s-c_s\bigr)
=m-\sum_{s\in[k]}r_s+\sum_{s\in [k] }c_s
=\theta.
$$
Induction gives $(\theta-1)$-connectivity of the smaller complex, and hence of the original complex.

\medskip\noindent\textbf{Induction step, case 2.} In the remaining case, $d<\sum_{s\in [k]} c_s$ or $\sum_{s\in [k] }c_s=0$, we will reduce the number of real items. Since some bundle requirement is positive, we have $\min\{d,\sum_{s\in [k] }c_s\}<\sum_s r_s$, so $\theta\ge0$ implies $m\ge1$. Choose a real item $e\in M$. For each position $s$ with $r_s>0$, let $\mathcal U_s$ be the subcomplex consisting of faces in which $e$ can occur only at position $s$, including faces in which $e$ is never allocated. These subcomplexes cover the auxiliary complex: within any face, disjointness of the real pools permits $e$ to occur at at most one position.

We first establish the connectivity of each covering subcomplex $\mathcal U_s$. To obtain a smaller instance, we will force $e$ into the bundle at position $s$ and then delete it. Leave every vertex already assigning $e$ to position $s$ unchanged. At any other vertex of $\mathcal U_s$, the item $e$ is unallocated. Insert it into the bundle at position $s$, replacing a dummy item if one is present, and otherwise replacing a real item chosen according to a fixed order on $M$. A removable item exists because $r_s>0$.

The original and modified vertices of any face again admit compatible representatives. Indeed, dummy counts do not increase, and the only real item added to a pool is $e$, which enters only the pool at position $s$. Linearly transferring probability to the modified vertices therefore gives a deformation retraction onto the subcomplex where every supported allocation assigns $e$ to position $s$.

Deleting $e$ identifies this subcomplex with the auxiliary complex on $M-e$ in which the requirement at position $s$ decreases from $r_s$ to $r_s-1$, and its dummy bound becomes $\min\{c_s,r_s-1\}$. Truncating the dummy bound does not change the reduced complex, by the characterization of faces. Both $m$ and the sum of the bundle requirements decrease by one, so the induction parameter decreases by two. 
The update to the dummy bound decreases the total dummy capacity $\sum_{s\in [k]} c_s$ by at most one. If $d<\sum_{s\in [k]} c_s$, then $d\le \sum_{s\in [k]} c_s-1$, so the reduced capacity is still at least $d$. If $\sum_{s\in [k]} c_s=0$, the reduced capacity remains zero. In either case, the term $\min\{d,\sum_{s\in [k]} c_s\}$ is unchanged. Since $m$ and $\sum_s r_s$ both decrease by one, $\theta$ is unchanged as well. Induction and \Cref{prop:deformation-retraction} therefore show that every $\mathcal U_s$ is $(\theta-1)$-connected.

If $\theta=0$, these subcomplexes are nonempty, which proves the required nonemptiness of the whole complex. If the cover has only one member, that member's connectivity also proves the claim. We may therefore assume that $\theta\ge1$ and that the cover has at least two members.

We now establish the bounds for their intersections. A face belonging to two distinct covering subcomplexes cannot assign $e$ to any position. Consequently, every intersection of two or more covering subcomplexes is exactly the auxiliary complex on $M-e$ with all bundle requirements and dummy bounds unchanged. This instance has induction parameter smaller by one and number of excess real items ($\theta$) smaller by one. By induction, it is $(\theta-2)$-connected (and, thus, nonempty).

We can now apply \Cref{prop:nerve} with $\kappa=\theta-1$. Each covering subcomplex is $(\theta-1)$-connected. For an intersection of $h\ge2$ covering subcomplexes, the bound $\theta-2\ge\theta-h$ supplies the required $(\theta-h)$-connectivity whenever $\theta-h\ge0$. The proposition therefore gives $(\theta-1)$-connectivity of the whole auxiliary complex, completing the induction.

\medskip\noindent\textbf{Recovering the stated connectivity bounds.} Finally, specialize to $k=n/a$, $r_s=aq-1$, and $c_s=a$ for every $s\in[k]$. Since $q\ge2$, we have $r_s=aq-1\ge a=c_s$, and hence $\sum_{s\in [k]} c_s=n$. Using $d\le n$ and $m+d=nq$, we obtain
$$
\theta=m-\frac na(aq-1)+d
=nq-\frac na(aq-1)
=\frac na.
$$
The general bound therefore makes $\calC_{n/a,aq-1,a}(M,D)$ $(n/a-1)$-connected. If instead $m+d=nq-1$, the same calculation gives $\theta=n/a-1\ge0$, so the general bound makes $\calC_{n/a,aq-1,a}(M,D)$ $(n/a-2)$-connected.
\end{proof}

We can now obtain the equitable lottery needed for \Cref{lem:lottery-to-integral}.

\begin{lemma}[Existence of an equitable compatible lottery]
\label{lem:equitable-lottery-exists}
An equitable $(n,q-1,1)$-compatible lottery exists.
\end{lemma}
\begin{proof}
Consider the auxiliary complex $\calC=\calC_{n,q-1,1}(M,D)$ from \Cref{def:configuration-complex}. By \Cref{thm:configuration-connectivity}, it is $(n-1)$-connected, which implies the $(n-2)$-connectivity required by \Cref{lem:equalizing-scores}. 

Assign the score $v(X_s)$ to position $s$ at the vertex to which a partial allocation $X$ maps, and extend these scores linearly over each face (i.e., the score at each point becomes $\mathbb E_\lambda[v(X_s)]$ according to all compatible lotteries $\lambda$ mapped to that point). These scores are well-defined because all allocations mapping to the same vertex (resp., all lotteries mapping to the same point) have the same real bundle (resp., distribution over real bundles) at each position, and dummy items do not affect values. The resulting map $c:\calC\to\R^n$ is continuous and equivariant under relabeling positions. Since $n$ is a prime power, \Cref{lem:equalizing-scores} gives a point $\xi\in\calC$ with $c_1(\xi)=\cdots=c_n(\xi)=t$ for some $t\in\R$.

Consider any $(n,q-1,1)$-compatible lottery $\lambda$ mapped to $\xi$. For each position $s\in[n]$, its expected value is $\mathbb E_\lambda[v(X_s)]=c_s(\xi)=t$. Hence $\lambda$ is equitable.
\end{proof}

\begin{proof}[Proof of \Cref{thm:identical-prime-power}]
By \Cref{lem:equitable-lottery-exists}, an equitable $(n,q-1,1)$-compatible lottery exists. Applying \Cref{lem:lottery-to-integral} yields an exactly balanced $\EFoneone$ allocation of $M\cup D$ with at most one dummy item per bundle. Removing the dummy items gives a balanced $\EFoneone$ allocation of $M$, as required.
\end{proof}

\section{Identical Valuations with an Arbitrary Number of Agents}
\label{sec:identical-any-n}

The preceding proof applies \Cref{lem:equalizing-scores} to equalize scores once, with $n$ positions, and therefore requires $n$ to be a prime power. We now remove this restriction. 

\identicalalln*

\begin{figure}[t]
\centering
\begin{tikzpicture}[
  >=Latex,
  function/.style={draw=blue!65!black,fill=blue!5,rounded corners=2pt,inner sep=3pt,minimum width=9mm,font=\small,align=center},
  zero/.style={draw=orange!75!black,fill=orange!6,rounded corners=2pt,inner sep=3pt,minimum width=10mm,font=\scriptsize,align=center},
  functionleaf/.style={draw=blue!65!black,fill=white,circle,inner sep=.7pt,minimum size=5.4mm,font=\scriptsize},
  lotteryleaf/.style={draw=orange!75!black,fill=white,circle,inner sep=.7pt,minimum size=5.4mm,font=\footnotesize},
  upward/.style={->,draw=blue!65!black,line width=.65pt},
  downward/.style={->,draw=orange!75!black,line width=.65pt},
  stage/.style={font=\small\bfseries,align=center},
  explanation/.style={font=\footnotesize,align=center}
]
\node[stage,text width=7cm] at (0,1.05) {1. Build and pass up recording functions};
\node[stage,text width=2.1cm] at (4.6,1.05) {2. Choose $t$};
\node[stage,text width=7cm] at (9.2,1.05) {3. Realize lotteries at the same $t$};

\node[function] (up-root) at (0,0) {$\Phi_{12}$};
\node[zero] (down-root) at (9.2,0) {$\Phi_{12}=0$\\3 child pools};
\node[draw=black!50,fill=black!3,rounded corners=2pt,inner sep=5pt,font=\footnotesize,align=center] (choice) at (4.6,0) {$P(b)=M\cup D$\\$\Phi_{12}(b,t)=0,\quad t\in I$};
\draw[->,draw=black!65,line width=.75pt] (up-root.east) -- (choice.west);
\draw[->,draw=black!65,line width=.75pt] (choice.east) -- (down-root.west);

\foreach \s/\x in {1/-2.4,2/0,3/2.4} {
  \node[function] (up-four-\s) at (\x,-1.35) {$\Phi_4$};
  \node[zero] (down-four-\s) at (9.2+\x,-1.35) {$\Phi_4=0$\\2 child pools};
  \draw[upward] (up-four-\s.north) -- (up-root.south);
  \draw[downward] (down-root.south) -- (down-four-\s.north);
}
\foreach \s/\x in {1/-3,2/-1.8,3/-.6,4/.6,5/1.8,6/3} {
  \node[function] (up-two-\s) at (\x,-2.7) {$\Phi_2$};
  \node[zero] (down-two-\s) at (9.2+\x,-2.7) {$\Phi_2=0$\\2 pools};
}
\foreach \parent/\leftchild/\rightchild in {1/1/2,2/3/4,3/5/6} {
  \draw[upward] (up-two-\leftchild.north) -- (up-four-\parent.south);
  \draw[upward] (up-two-\rightchild.north) -- (up-four-\parent.south);
  \draw[downward] (down-four-\parent.south) -- (down-two-\leftchild.north);
  \draw[downward] (down-four-\parent.south) -- (down-two-\rightchild.north);
}
\foreach \s/\x in {1/-3,2/-1.8,3/-.6,4/.6,5/1.8,6/3} {
  \node[functionleaf] (up-left-\s) at (\x-.28,-4.05) {$\Phi_1$};
  \node[functionleaf] (up-right-\s) at (\x+.28,-4.05) {$\Phi_1$};
  \node[lotteryleaf] (down-left-\s) at (9.2+\x-.28,-4.05) {$t$};
  \node[lotteryleaf] (down-right-\s) at (9.2+\x+.28,-4.05) {$t$};
  \draw[upward] (up-left-\s.north) -- (up-two-\s.south);
  \draw[upward] (up-right-\s.north) -- (up-two-\s.south);
  \draw[downward] (down-two-\s.south) -- (down-left-\s.north);
  \draw[downward] (down-two-\s.south) -- (down-right-\s.north);
}
\node[explanation,text width=7cm] at (0,-4.75) {One recording function $\Phi_1$ per leaf};
\node[explanation,text width=7cm] at (9.2,-4.75) {One lottery per leaf, each with expected value $t$};
\end{tikzpicture}
\caption{The recursion for $n=12=3\cdot2\cdot2$. Recording functions are built upward, all the way to $\Phi_{12}$ at the root. With the full pool $M\cup D$ available at a root graph point $b$, choose $t\in I$ with $\Phi_{12}(b,t)=0$. On the right, the graph point varies from node to node while $t$ stays fixed. At each internal node, a compatible lottery with zero expected child scores supplies disjoint child pools containing zeros of the children's recording functions. Each leaf then realizes a $(1,q-1,1)$-compatible lottery of expected value $t$. Products of the leaf lotteries give equitable $(a,q-1,1)$-compatible lotteries for all $a$-leaf subtrees, including the root.}
\label{fig:recursive-lottery-tree}
\end{figure}
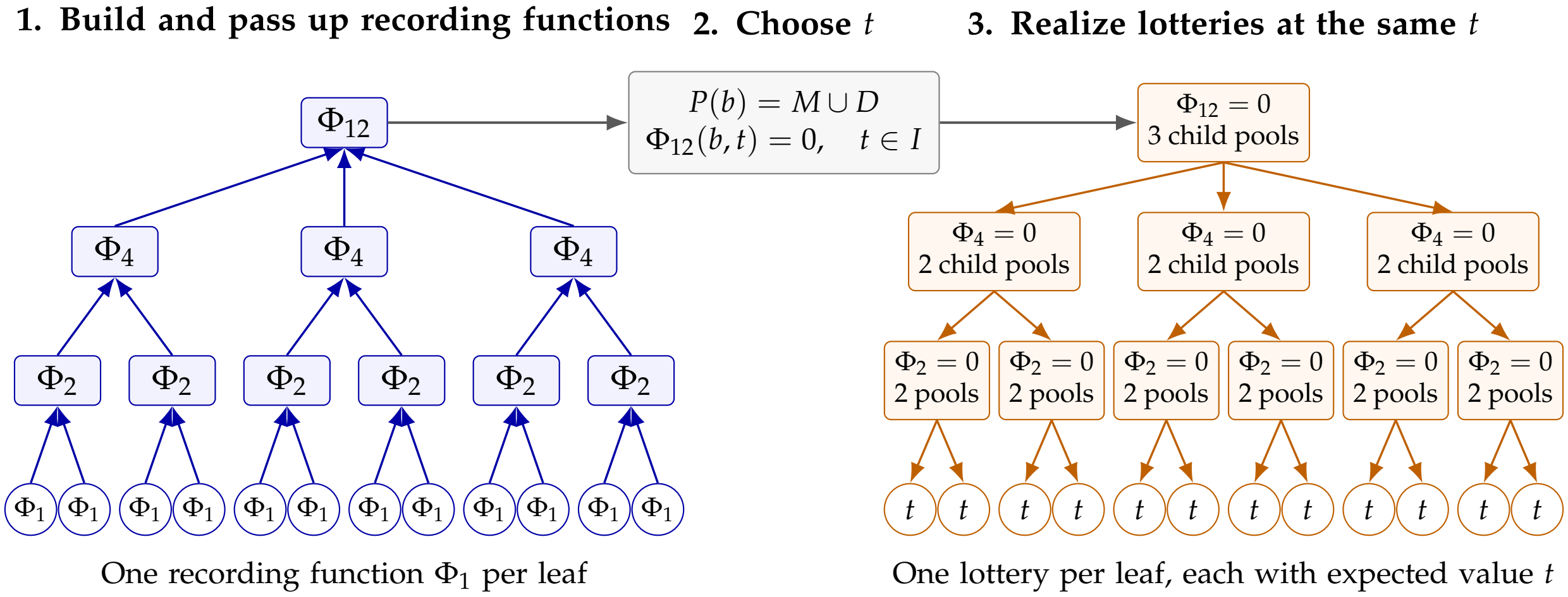

The proof proceeds inductively on a recursion tree along a prime factorization of $n$, depicted in \Cref{fig:recursive-lottery-tree}. To illustrate this, let $p$ be a prime factor of $n$. From \Cref{sec:identical-prime-power}, we know that for any $A\subseteq M \cup D$ of $pq$ items, at most $p$ of which are dummies, there exists an equitable $(p,q-1,1)$-compatible lottery using only items of $A$ for some common expected value. Now, it is tempting to take another prime factor $p'$ of $n$ and attempt to divide $pp'q$ items into $p'$ bundles of $pq$ items each, such that each bundle admits such a lottery, all with \emph{the same} common expected value. Making this idea work is the main technical contribution of this section: The recursion uses a $(p',pq-1,p)$-compatible lottery and recovers the child lotteries within its disjoint pools. The result is an equitable $(pp',q-1,1)$-compatible lottery; iterating this for further prime factors of $n$ leads to an equitable $(n,q-1,1)$-compatible lottery using only items of $M\cup D$.

To keep track of which pools admit an equitable compatible lottery for $t$, \Cref{subsec:recording-partitions} defines \emph{recording functions} $\Phi_a$. A zero certifies the existence of an equitable $(a,q-1,1)$-compatible lottery within the available pool with the specified common expected value. \Cref{subsec:prime-multiplication} gives the key inductive step that allows us to combine recording functions upwards in the recursion tree: each node receives the recording functions from its children and combines them into a recording function to pass to its parent. \Cref{subsec:complete-induction} completes the proof by finding a zero of the recording function at the root with the full item pool available. This zero certifies an equitable compatible lottery on all $n$ positions with a common expected value $t$. This composition of recording functions adapts the argument of \citet{AAK2026} for a continuous partitioning problem to the discrete setting. Finally, the equitable compatible lottery is converted into a balanced $\EFoneone$ allocation using the same technique as in \Cref{sec:identical-prime-power}.

\subsection{Recording partial lotteries continuously}
\label{subsec:recording-partitions}

Fix a target size $q\ge2$, a finite set $M$ of real items, and a common valuation $v:2^M\to\R$, extended by ignoring dummies as outlined in \Cref{sec:prelim-dummy}. Let $I=[L,H]$ be an interval that strictly contains every value of $v$. Both $q$ and $I$ remain fixed throughout the recursion.

Consider any subtree with $a$ leaves.
We first describe the sets of items that can be available to such a subtree. In the lottery chosen by its parent, this subtree is represented by one position, with bundles of size $aq-1$ and a pool containing at most $a$ dummies. The function must therefore accept any set of $aq-1$ items of which at most $a$ are dummy items. The recursive step that combines the functions passed by different children will also compare different such bundles by exchanging one item at a time, so we need the function to vary continuously along these exchanges. We represent the possible sets of items and their exchanges by a graph.

\begin{definition}[Graph and space of incomplete sets of items]
For $a\ge1$, define a graph $\calL_a(M)$. Its vertices are pairs $(A,\ell)$ satisfying
$$
A\subseteq M,\qquad 0\le \ell\le a,\qquad |A|+\ell=aq-1.
$$
The pair represents a subset $A$ of real items together with a count $\ell$ of dummy items. Two vertices are adjacent if they are $(A,\ell)$ and $(A-x+y,\ell)$ for some $A \subseteq M$, $x \in A$, and $y \in M \setminus A$ (i.e., one real item exchanged, $\ell$ stays fixed), or if they are $(A,\ell)$ and $(A-x,\ell+1)$ for some $A \subseteq M$ and $x\in A$ (i.e., one real item exchanged for a dummy count). Let $|\calL_a(M)|$ denote the topological space obtained by replacing every edge in $\calL_a(M)$ by a copy of the unit interval; points along the edge denote probability mixtures over the two endpoints. 
\end{definition}

To specify the pool available at each graph point, fix an infinite sequence of distinct auxiliary dummy items, disjoint from $M$, whose first $d$ items form the original dummy set $D$. For each $\ell\ge0$, let $D_\ell$ consist of its first $\ell$ items, with $D_0=\varnothing$. In particular, $D_d=D$, and the sets $D_\ell$ are nested. For a vertex $b=(A,\ell)$, let $B(b)=A\cup D_\ell$. Thus, $B(b)$ contains $aq-1$ items.

This choice makes the representatives consistent between the two endpoints of any edge. For adjacent vertices $b_0$ and $b_1$, the sets of dummy items in $B(b_0)$ and $B(b_1)$ are identical when their counts agree and nested when their counts differ. Hence, $B(b_0)$ and $B(b_1)$ differ by precisely one item exchange, and their union contains $aq$ items, including at most $a$ dummy items. We define the available pool at a graph point $b\in|\calL_a(M)|$ by
$$
P(b)=
\begin{cases}
B(b), & \text{if $b$ is a vertex},\\
B(b_0)\cup B(b_1), & \text{if $b$ lies in the interior of the edge $b_0b_1$}.
\end{cases}
$$
In particular, $|P(b)|=aq-1$ at a vertex and $|P(b)|=aq$ in an edge interior.

The lottery sought at point $b$ will be an equitable $(a,q-1,1)$-compatible lottery using only items from $P(b)$. Each realization assigns $q-1$ items to each of $a$ positions, for a total of $a(q-1)=aq-a$ items, leaving some items unassigned for the final conversion to a deterministic allocation.

The dummy items in a finite pool may be renamed by a single bijection to any equally sized dummy set, applied consistently to all bundle representatives and all outcomes of a lottery. This preserves values and compatibility. We use this convention when realizing child lotteries inside their corresponding available pools.

We are now ready to define the recording function, which crosses zero when the specified common expected value varies from $L$ to $H$, allowing us to apply \Cref{lem:pathwise-separation} to coordinate the child subtrees later.

\begin{definition}[Recording function]
\label{def:separator}
A function $\Phi_a:|\calL_a(M)|\times I\to\R$ is a recording function if it is continuous and has the following properties.
\begin{enumerate}[label=(\roman*)]
\item $\Phi_a(b,L)<0<\Phi_a(b,H)$ for every $b\in|\calL_a(M)|$.
\item A zero $\Phi_a(b,t)=0$ certifies the existence of an equitable $(a,q-1,1)$-compatible lottery, with common expected value $t$, using only items from $P(b)$.
\end{enumerate}
\end{definition}

To start the induction, consider a leaf, so $a=1$. At a vertex $(A,\ell)$, the represented items already form a bundle of size $q-1$ with value $v(A)$. We therefore put
\begin{equation}
\Phi_1((A,\ell),t)=t-v(A)
\label{eq:base-function}
\end{equation}
at vertices and interpolate linearly along each edge. The boundary signs hold because $I$ strictly contains every value of $v$. A vertex zero gives the represented $(q-1)$-item bundle deterministically, with value $t$. If an edge is parameterized by $s\in[0,1]$ and its endpoint bundles are $P$ and $Q$, its function value is $t-((1-s)v(P)+sv(Q))$. A zero therefore gives the lottery assigning $P$ with probability $1-s$ and $Q$ with probability $s$. The union $P\cup Q$ contains at most one dummy, so it is a valid pool for this single position. Thus $\Phi_1$ is a recording function.

\subsection{Multiplication by a prime}
\label{subsec:prime-multiplication}

Let $p$ be prime and consider an internal node of the recursion tree with $p$ child subtrees of $a$ leaves each. We use the same recording function $\Phi_a$ for all children to construct the parent's recording function $\Phi_{ap}$.

For each candidate common expected value $t\in I$, we consider a $(p,aq-1,a)$-compatible lottery with one position per child. The bundle at each position $s$ determines a vertex $(A,\ell)$ of $\calL_a(M)$ through its subset $A$ of real items and dummy count $\ell$, and evaluating $\Phi_a((A,\ell),t)$ gives the score of the child at position $s$. The construction will make each zero of $\Phi_{ap}$ certify the existence of such a lottery whose expected child scores are all zero. We can then recover equitable $(a,q-1,1)$-compatible lotteries in the disjoint child pools, all with common expected value $t$, and take their product to obtain an equitable $(ap,q-1,1)$-compatible lottery.

Continuity in $t$ follows from continuity of $\Phi_a$. The remaining difficulty is to coordinate candidate lotteries across item exchanges so that their expected child scores vary continuously and respect relabeling of the children. We use the connectivity bounds from \Cref{thm:configuration-connectivity} together with the following extension principle, proved in \Cref{sec:topology-proofs}.

Here, $S_p$ relabels the $p$ child positions. An $S_p$-action is \emph{free} if no nonidentity relabeling fixes a point, and \emph{simplicial} if relabelings permute vertices, send faces to faces, and extend linearly over them.

\begin{restatable}[Equivariant extension principle]{proposition}{equivariantextension}
\label{prop:cellular-extension}
Let $S_p$ act freely and simplicially on an $h$-dimensional finite simplicial complex $K$, where $h\ge0$, and let $L$ be a finite simplicial complex carrying an $S_p$-action.
\begin{enumerate}[label=(\roman*)]
\item \textbf{Existence.} If $L$ is $(h-1)$-connected, there is a continuous equivariant map $K\to L$.
\item \textbf{Homotopy.} If $L$ is $h$-connected, any two continuous equivariant maps $f_0,f_1:K\to L$ can be joined by an equivariant homotopy. More precisely, there is a continuous map $H:K\times[0,1]\to L$ such that
\[
H(x,0)=f_0(x),\qquad H(x,1)=f_1(x),\qquad
H(\sigma x,t)=\sigma H(x,t)
\]
for all $x\in K$, $t\in[0,1]$, and $\sigma\in S_p$.
\end{enumerate}
\end{restatable}

We apply the extension principle with a single complex $Q_p$, which we map into the auxiliary complex for each available pool. Define $Q_p$ to have vertex set $[p]\times S_p$; its faces are any subset of vertices containing at most one vertex from each copy $\{j\}\times S_p$. Thus $Q_p$ is the join of $p$ discrete copies of $S_p$. It has dimension $p-1$ and is $(p-2)$-connected \citep{Bjorner1995}. Relabeling the child positions by $\tau\in S_p$ sends $(j,\sigma)$ to $(j,\tau\sigma)$, extended linearly over faces. This action is free because fixing a point fixes the unique supported vertex in each occupied copy, forcing $\tau=e$.

\begin{lemma}[Multiplication by a prime]
\label{lem:prime-multiplication}
Suppose a recording function $\Phi_a$ exists, and let $p$ be prime. Then a recording function $\Phi_{ap}$ exists.
\end{lemma}

\begin{proof}
Put $J=|\calL_{ap}(M)|$ and assume $J$ is nonempty, since otherwise the conclusion is immediate. We first construct continuous child scores on a fixed domain and show that simultaneous zeros certify equitable lotteries. We then show that the projected zeros separate the target boundaries, allowing us to construct the parent's recording function.

\medskip\noindent\textbf{Continuous child scores on a fixed domain.} We first construct maps from $Q_p$ into the auxiliary complexes at graph vertices, then join the endpoint maps continuously along each edge. By \Cref{prop:cellular-extension}, the vertex maps require $(p-2)$-connectivity and joining them along edges requires $(p-1)$-connectivity. We obtain these bounds from the two conclusions of \Cref{thm:configuration-connectivity}.

At a vertex $b=(A,\ell)$, the available pool is $A\cup D_\ell$ of size $apq-1$. Since $|D_\ell|=\ell\le ap$, the second conclusion of \Cref{thm:configuration-connectivity} with $n=ap$ shows that $\calC_{p,aq-1,a}(A,D_\ell)$ is $(p-2)$-connected. By \Cref{prop:cellular-extension}, there is a continuous equivariant map $Q_p\to\calC_{p,aq-1,a}(A,D_\ell)$ under relabeling the $p$ positions.

An edge of $\calL_{ap}(M)$ makes one additional item available. Its real items and dummy items have total size $apq$, so the first conclusion of \Cref{thm:configuration-connectivity} makes the corresponding auxiliary complex $(p-1)$-connected. This complex contains both endpoint complexes. The second part of the equivariant extension principle therefore joins the endpoint maps continuously along the edge.

Embed each available auxiliary complex in $\calC_{p,aq-1,a}(M,D_{ap})$ by matching real bundles. We have constructed a continuous equivariant map
\begin{equation}
Q_p\times J\longrightarrow\calC_{p,aq-1,a}(M,D_{ap})
\label{eq:graph-to-configuration}
\end{equation}
whose value at $(x,b)$ lies in the auxiliary complex of the items available at $b$.

At an auxiliary vertex represented by a partial allocation $X$, the score for child $s$ is $\Phi_a((X_s\cap M,|X_s\cap D_{ap}|),t)$. This is well-defined because all representatives have the same real bundles and dummy counts. Extend each score linearly over faces by averaging the vertex scores with their lottery probabilities as weights. Composing with \Cref{eq:graph-to-configuration} then gives a continuous equivariant map
$$
T:Q_p\times J\times I\longrightarrow\R^p.
$$
Thus, $T_s(x,b,t)$ is the expected score of child $s$ at target $t$ in any compatible lottery represented by the image of $(x,b)$. Every coordinate is negative at $L$ and positive at $H$.

\medskip\noindent\textbf{Simultaneous zeros certify equitable lotteries.} We now show that a zero $T(x,b,t)=0$ certifies an equitable $(ap,q-1,1)$-compatible lottery with common expected value $t$, using only the items available at $b$. Choose compatible representatives of the supported vertices of the auxiliary point at $(x,b)$, using only the items available at $b$. As in the proof of \Cref{thm:configuration-connectivity}, choose disjoint dummy reserves and nested subsets within each child position. Give each representative the probability of its vertex to obtain a $(p,aq-1,a)$-compatible lottery $\lambda$ with the same child scores. Its expected child score is zero at every position. Thus, at each position, either a supported bundle $P$ has score zero, or two supported bundles $P,Q$ have opposite strict signs. In the first case, $\Phi_a$ certifies an equitable $(a,q-1,1)$-compatible lottery on $P$ with common expected value $t$.

In the second case, join $P$ to $Q$ by a path in $\calL_a(M)$, using the relabeling convention to interpret the standard dummy sets inside $P\cup Q$. Start with the bundle containing fewer dummy items. Insert the missing dummy items one at a time while removing real items absent from the destination, then exchange the remaining real differences. The dummy sets stay nested, and every vertex and edge on the path uses only $P\cup Q$. Continuity of $\Phi_a(\cdot,t)$ gives a zero on this path. By \Cref{def:separator}, it certifies an equitable $(a,q-1,1)$-compatible lottery within $P\cup Q$ with common expected value $t$.

Using the relabeling convention, realize each of these $p$ child lotteries within its corresponding outer pool, and take their product. The outer pools are pairwise disjoint, and each pool of a child lottery contains at most one dummy item. The product is therefore an equitable $(ap,q-1,1)$-compatible lottery with common expected value $t$, using only the items available at $b$.

\medskip\noindent\textbf{The projected zeros separate the target boundaries.} The parent's recording function has inputs $(b,t)$, so we record whether some $x\in Q_p$ makes all child scores zero. Let $Z$ be the projection of $T^{-1}(0)$ to $J\times I$. We show that $Z$ meets every path from $J\times\{L\}$ to $J\times\{H\}$, the two target boundaries. The set $Z$ is compact, being the projection of a closed subset of the compact domain of $T$. Apply \Cref{lem:pathwise-separation} with $K=Q_p$, using the map $(x,b,s)\mapsto T(x,b,L+(H-L)s)$ on $Q_p\times J\times[0,1]$. Since $Q_p$ is $(p-2)$-connected, the lemma shows that $Z$ meets every path between the two target boundaries.

\medskip\noindent\textbf{The parent's recording function.} We now record $Z$ as the zero set of a continuous function with the required strict boundary signs. Pathwise separation makes $Z$ nonempty, and the strict coordinate signs exclude both boundaries.

Let $V_-$ be the set of points outside $Z$ that can be joined to the $L$-boundary without meeting $Z$. The product of a finite graph and an interval is locally path connected, so this reachability property is locally constant outside $Z$. For any compatible metric, define
$$
\Phi_{ap}(b,t)=
\begin{cases}
-\operatorname{dist}((b,t),Z),&(b,t)\in V_-,\\
\phantom{-}\operatorname{dist}((b,t),Z),&(b,t)\notin V_-.
\end{cases}
$$
The function is continuous outside $Z$ because its sign is locally constant there, and it is continuous on $Z$ because its absolute value is the distance to $Z$. It has the required negative and positive boundary signs: a point on the $H$-boundary cannot be reached from the $L$-boundary without crossing $Z$. Its zero set is exactly $Z$. At every zero the preceding construction supplies the required equitable lottery. Thus $\Phi_{ap}$ is a recording function.
\end{proof}

\subsection{Obtaining the lottery on the full item set}
\label{subsec:complete-induction}

We apply the multiplication step along the entire prime factorization of $n$, obtaining a recording function at the root. A zero of this function then supplies the lottery needed for the final conversion to a deterministic allocation.

\identicalalln*

\begin{proof}
If $n=1$, give every item to the only agent. If $m\le n$, give every agent at most one item. Assume $m>n\ge2$, put $q=\lceil \nicefrac{m}{n}\rceil$, and choose an interval $I=[L,H]$ strictly containing all values of $v$. Starting with $\Phi_1$ from \Cref{eq:base-function}, apply \Cref{lem:prime-multiplication} along a prime factorization of $n$, including at the root. This constructs a recording function $\Phi_n$ on $|\calL_n(M)|\times I$.

Recall that $D$ consists of $d=nq-m<n$ dummy items. To use $M\cup D$ as the available pool, choose distinct $x,y\in M$ and let $b$ be the midpoint of the edge joining $(M-x,d)$ and $(M-y,d)$ in $\calL_n(M)$. Since $D_d=D$, the available pool at $b$ is exactly $M\cup D$. The boundary signs and the intermediate value theorem give a $t\in I$ with $\Phi_n(b,t)=0$. By \Cref{def:separator}, this zero supplies an equitable $(n,q-1,1)$-compatible lottery with common expected value $t$.

Applying \Cref{lem:lottery-to-integral} yields a balanced $\EFoneone$ allocation of $M$ to the $n$ agents. This proves the theorem.
\end{proof}

\begin{corollary}
Identical nondecreasing valuations and identical nonincreasing valuations admit balanced ordinary EF1 for every $n,m$.
\end{corollary}

\begin{proof}
Apply \Cref{thm:identical-all-n}. For a nondecreasing valuation, restore the item removed from the agent's own bundle; for a nonincreasing valuation, restore the item removed from the other bundle. Monotonicity preserves the comparison.
\end{proof}
\section{Heterogeneous Valuations with a Prime-Power Number of Agents}
\label{sec:heterogeneous}

In this section, we strengthen \Cref{thm:identical-prime-power} by allowing agents to have different valuations.

\heterogeneousallm*

If $m\le n$, giving each agent at most one item yields a balanced $\EFoneone$ allocation, since both bundles in any comparison can be reduced to the empty set.

For $m>n$, put $q=\lceil \nicefrac{m}{n}\rceil\ge2$ and $d=nq-m<n$, and add a set $D$ of $d$ dummies. Write $\calC=\calC_{n,q-1,1}(M,D)$ for the auxiliary complex of $(n,q-1,1)$-compatible lotteries from \Cref{def:configuration-complex}. Recall that its points represent compatible lotteries with dummy labels ignored.

By \Cref{thm:configuration-connectivity}, $\calC$ is $(n-1)$-connected, so the equalizing-scores lemma (\Cref{lem:equalizing-scores}) guarantees a point of $\calC$ equalizing any continuous position scores that respect position relabeling. The core of the proof is therefore to construct continuous position scores whose equalization guarantees the existence of a balanced $\EFoneone$ allocation. The proof proceeds in three steps.

\paragraph{Virtual valuations with bundle guarantees.}First, we construct for each agent $i$ a \emph{virtual valuation} $\tilde v_i$ on random $(q-1)$-item bundles. The construction must satisfy three requirements:
\begin{itemize}
    \item Each $\tilde v_i$ is continuous and agrees with $v_i$ on deterministic bundles.
    \item As with compatible lotteries, we define the \emph{pool} $P(x)$ of a random bundle $x$ as the union of the bundles in its support. For every $x$ and every chosen owner $i$, we must find a bundle $B\subseteq P(x)$ that is either \emph{short} ($|B|=q-1$) or \emph{full} ($|B|=q$), with two guarantees: after deleting at most one item, its value can be made simultaneously low enough for all agents comparing against its owner, or high enough for the owner itself. Formally, there must be subsets $F^-,F^+\subseteq B$ of size $q-1$ such that
\[
\begin{aligned}
v_j(F^-)&\le \tilde v_j(x) &&\text{for every }j\in[n],\\
v_i(F^+)&\ge \tilde v_i(x) &&\text{for the owner }i.
\end{aligned}
\]
The same $F^-$ must work for all agents; the owner may use a different subset $F^+$. For a short bundle, both subsets are simply $B$; for a full bundle, each is obtained by deleting one item.
\item Later, we may need to add an unused item to a short bundle or remove
a suitable item from a full bundle containing no dummy. After either
adjustment, the owner's upper comparison and every observer's lower
comparison must remain attainable by deleting at most one item.
Different observers may use different deletions.
\end{itemize}

We define the virtual valuations and prove these properties in \Cref{subsec:heterogeneous-scores}.

 \paragraph{From an envy-free lottery to an allocation.}
The properties of the virtual valuations stated above are chosen so that an envy-free point of $\calC$ can be converted into a balanced $\EFoneone$ allocation. For $\xi\in\calC$, let $\xi_s$ denote its \emph{marginal lottery} at position $s$, with any dummy item represented by a single placeholder $\star$. Thus each $\xi_s$ belongs to the probability simplex $\Delta$ on the $(q-1)$-item subsets of $M\cup\{\star\}$.

For the comparisons below, assign position $i$ to agent $i$, so $\xi_i$ is her random bundle. We call $\xi$ \emph{envy-free} if each agent weakly prefers her own random bundle to every other agent's random bundle according to her virtual valuation. If there exists $\xi\in\calC$ such that
\[
\tilde v_i(\xi_i)
\ge \tilde v_i(\xi_j)
\qquad(i,j\in[n]),
\]
then a balanced $\EFoneone$ allocation exists.
\Cref{subsec:heterogeneous-conversion} proves this guarantee using the properties of the virtual valuations stated above.

\paragraph{Position scores for almost envy-free lotteries.}
We turn to the construction of the scores used in our application of \Cref{lem:equalizing-scores}. Their equalization guarantees the existence of a point of $\calC$ that is almost envy-free according to the virtual valuations. More precisely, for every tolerance $\varepsilon>0$, we define continuous position scores that respect position relabeling and have the following property: if these scores can be equalized, then there is a point $\xi\in\calC$ satisfying
\[
\tilde v_i(\xi_i)
>\tilde v_i(\xi_j)-\varepsilon
\qquad(i,j\in[n]).
\]
Thus each agent's random bundle has virtual valuation within $\varepsilon$ of her maximum. \Cref{subsec:heterogeneous-position-scores} provides this guarantee.

Finally, we apply the equalizing-scores lemma (\Cref{lem:equalizing-scores}) to these position scores. Together with a limiting argument, this gives an envy-free point of $\calC$. The conversion described above then yields the desired balanced $\EFoneone$ allocation.

\subsection{Virtual valuations that permit shortening}
\label{subsec:heterogeneous-scores}

The next lemma constructs a continuous extension that satisfies the required bundle guarantees. We use a single dummy placeholder in the lemma, since each position's pool contains at most one dummy.

\begin{lemma}[Virtual valuations that permit shortening]
\label{lem:continuous-scores}
Let $n\ge1$, and fix valuations $v_i:2^M\to\R$, indexed by $i\in[n]$. Let $\star\notin M$ be a dummy, and extend each valuation by $v_i(F)=v_i(F\setminus\{\star\})$. Fix an integer $2\le q\le |M|+2$. For a lottery $x$ over subsets of $M\cup\{\star\}$ of size $q-1$, let its pool $P(x)$ be the union of the bundles in its support.

Each valuation $v_i$ admits a continuous extension $\tilde v_i$ to the simplex of these lotteries, agreeing with $v_i$ on deterministic bundles. These extensions can be chosen so that, for every lottery $x$ and every specified owner $i$, there is a bundle $B\subseteq P(x)$ of size $q-1$ or $q$ satisfying both properties below.
\begin{enumerate}
\item \emph{Bundle selection.} There are subsets $F^-,F^+\subseteq B$ of size $q-1$ such that
\begin{equation}
v_j(F^-)\le \tilde v_j(x)\quad(j\in[n]),\qquad
v_i(F^+)\ge \tilde v_i(x).
\label{eq:score-witnesses}
\end{equation}
If $|B|=q-1$, both witnesses equal $B$.
\item \emph{Shortening.} If $|B|=q$ and $B$ contains no dummy, there is a subset $C\subset B$ of size $q-1$ satisfying
\begin{equation}
L_j(C)\le \tilde v_j(x)\quad(j\in[n]),\qquad U_i(C)\ge \tilde v_i(x).
\label{eq:score-shortening}
\end{equation}
\end{enumerate}
\end{lemma}

In \Cref{sec:identical-prime-power}, we extended the common valuation from bundles to random bundles by taking expected values. With heterogeneous valuations, taking expectations separately for each agent need not provide a single $(q-1)$-item bundle that all agents value at most their respective expectations, as required for $F^-$.

For example, consider $q=2$ and a lottery $x$ assigning probability $\nicefrac{1}{2}$ to each of $\{a\}$ and $\{b\}$. Suppose $(v_1(\{a\}),v_2(\{a\}))=(0,2)$ and $(v_1(\{b\}),v_2(\{b\}))=(2,0)$. Both agents' expected values are $1$, but neither singleton in the pool $P(x)=\{a,b\}$ has value at most $1$ for both agents.

\begin{proof}
Use $\vee$ and $\wedge$ for maximum and minimum, respectively. Fix an agent $i$. We define $\tilde v_i$ on each edge in two steps: first subdivide using an exchange path, then subdivide each resulting segment again and interpolate linearly. The subdivisions are chosen once and used for every agent. At an original vertex $F$, set $\tilde v_i(F)=v_i(F)$; taking $B=F^-=F^+=F$ supplies the witnesses. After treating edges, we extend to higher-dimensional faces.

\paragraph{First subdivision: an exchange path.}
Consider an edge whose endpoint bundles are $F$ and $G$. As in \Cref{lem:lottery-to-integral}, fix a bijection $\sigma$ between $F\setminus G$ and $G\setminus F$, and swap each item $e\in F\setminus G$ with $\sigma(e)$, one at a time. This gives a sequence $F_0=F,F_1,\ldots,F_\ell=G$, where $|F_r|=q-1$ for every $r$, consecutive bundles differ by one exchange, and $\bigcup_{r=0}^\ell F_r\subseteq F\cup G$. Fix this sequence once for each edge.

Subdivide the edge into $\ell$ equal segments. Label subdivision vertex $r$ by $F_r$ and assign $\tilde v_i$ the value $v_i(F_r)$ there. These points are still lotteries over $F$ and $G$: the labels specify the assigned values, and need not be bundles in the lottery's support. This is the first row of \Cref{fig:virtual-exchange-path}.

\paragraph{Second subdivision: prescribing the intermediate values.}
Consider the segment between the vertices labelled $F_k$ and $F_{k+1}$. Write $F_k\setminus F_{k+1}=\{a\}$ and $F_{k+1}\setminus F_k=\{b\}$, so the exchange replaces $a$ by $b$. Insert the midpoint of this segment and assign it the value
\[
v_i(F_k)\vee v_i(F_{k+1}).
\]
If $F_k\cup F_{k+1}$ contains no dummy, also insert the quarter and three-quarter points, assigning them, respectively, the values
\begin{equation}
\begin{aligned}
&v_i(F_k)\vee\bigl(v_i(F_{k+1})\wedge v_i(F_k\cap F_{k+1})\bigr),\\
&v_i(F_{k+1})\vee\bigl(v_i(F_k)\wedge v_i(F_k\cap F_{k+1})\bigr).
\end{aligned}
\label{eq:score-exchange-path}
\end{equation}
We now interpolate linearly between consecutive vertices of this second subdivision, shown in the second row of \Cref{fig:virtual-exchange-path}. Repeating this for every exchange defines $\tilde v_i$ continuously on the whole edge.

\begin{figure}[htbp]
\centering
\begin{tikzpicture}[>=Latex,font=\small,
  bundlevertex/.style={circle,draw=black!65,fill=white,inner sep=2.1pt,line width=.7pt},
  valuevertex/.style={circle,fill=black!65,inner sep=1.9pt},
  extravertex/.style={circle,draw=black!65,fill=orange!35,inner sep=2.1pt,line width=.6pt}]
  \node[font=\small\bfseries] at (7.4,1.65)
    {1. Subdivide the original edge by one-item exchanges};

  \draw[black!55,line width=.8pt] (0,0) -- (14.8,0);
  \draw[blue!65!black,line width=1.5pt] (6.0,0) -- (8.8,0);
  \foreach \x in {0,2.2,6.0,8.8,14.8}
    \node[bundlevertex] at (\x,0) {};

  \node[above=7pt] at (0,0) {$F_0=F$};
  \node[above=7pt] at (2.2,0) {$F_1$};
  \node[above=7pt] at (6.0,0) {$F_k$};
  \node[above=7pt] at (8.8,0) {$F_{k+1}$};
  \node[above=7pt] at (14.8,0) {$F_\ell=G$};
  \node[above=7pt] at (4.1,0) {$\cdots$};
  \node[above=7pt] at (11.8,0) {$\cdots$};
  \node[text=blue!65!black,font=\footnotesize] at (7.4,1.0) {exchange $a$ for $b$};

  \node[below=7pt] at (0,0) {$v_i(F_0)$};
  \node[below=7pt] at (2.2,0) {$v_i(F_1)$};
  \node[below=7pt] at (6.0,0) {$v_i(F_k)$};
  \node[below=7pt] at (8.8,0) {$v_i(F_{k+1})$};
  \node[below=7pt] at (14.8,0) {$v_i(F_\ell)$};

\draw[dashed,blue!45!black] (6.0,-.85) -- (0,-3.15);
  \draw[dashed,blue!45!black] (8.8,-.85) -- (14.8,-3.15);
  \node[font=\small\bfseries] at (7.4,-1.7)
    {2. Subdivide the selected piece again};

  \draw[blue!65!black,line width=1.1pt] (0,-3.15) -- (14.8,-3.15);
  \node[bundlevertex] at (0,-3.15) {};
  \node[bundlevertex] at (14.8,-3.15) {};
  \node[valuevertex] at (7.4,-3.15) {};
  \node[extravertex] at (3.7,-3.15) {};
  \node[extravertex] at (11.1,-3.15) {};

  \node[above=8pt,fill=white,inner sep=2pt] at (0,-3.15) {$v_i(F_k)$};
  \node[above=8pt] at (7.4,-3.15)
    {$v_i(F_k)\vee v_i(F_{k+1})$};
  \node[above=8pt,fill=white,inner sep=2pt] at (14.8,-3.15) {$v_i(F_{k+1})$};
  \node[below=8pt] at (3.7,-3.15)
    {$\begin{gathered}
      v_i(F_k)\vee\\[2pt]
      \bigl(v_i(F_{k+1})\wedge v_i(F_k\cap F_{k+1})\bigr)
    \end{gathered}$};
  \node[below=8pt] at (11.1,-3.15)
    {$\begin{gathered}
      v_i(F_{k+1})\vee\\[2pt]
      \bigl(v_i(F_k)\wedge v_i(F_k\cap F_{k+1})\bigr)
    \end{gathered}$};
\end{tikzpicture}
\caption{Two stages of subdivision of the original edge from $F$ to $G$. First, exchange one item at a time and prescribe $v_i(F_r)$ at each subdivision vertex. The highlighted subinterval is enlarged below when $F_k\cup F_{k+1}$ contains no dummy. Prescribe the displayed values and interpolate linearly between consecutive vertices to define $\tilde v_i$. If the union contains a dummy, omit the two shaded off-center vertices.}
\label{fig:virtual-exchange-path}
\end{figure}
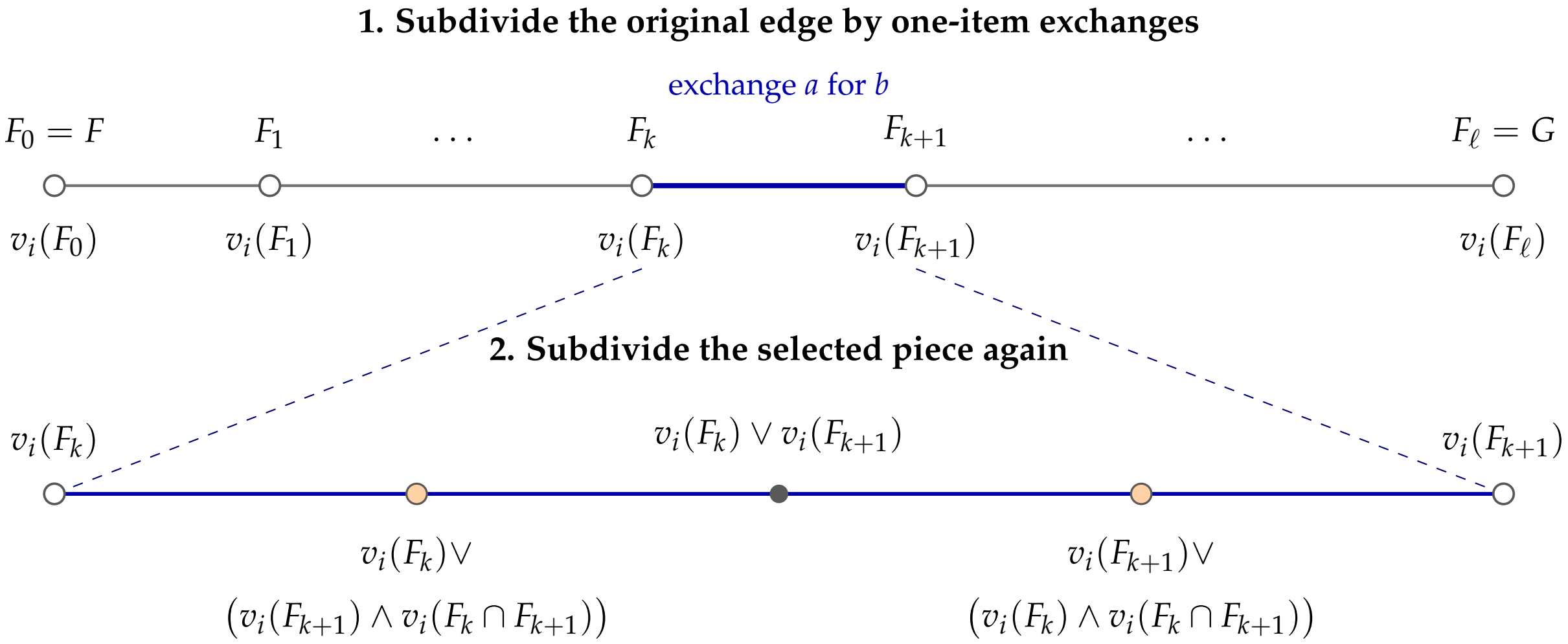

\paragraph{Verifying the witnesses.}
We verify that the required sets $F^-$ and $F^+$ exist at every point of the edge. Fix an owner $i$ and a lottery $x$ in the first half of the segment labelled by $F_k,F_{k+1}$. For every agent $j$, the values prescribed at the left endpoint, the midpoint, and the quarter point when present all lie between $v_j(F_k)$ and $v_j(F_k)\vee v_j(F_{k+1})$. Linear interpolation preserves these bounds, so
\[
v_j(F_k)\le\tilde v_j(x)\le v_j(F_k)\vee v_j(F_{k+1}).
\]
In particular, $F_k$ supplies a lower witness for every agent. If $\tilde v_i(x)=v_i(F_k)$, it also supplies the owner's upper witness, so we choose the short bundle $B=F_k$ with $F^-=F^+=F_k$.

Otherwise, $\tilde v_i(x)>v_i(F_k)$, and the upper bound above forces $v_i(F_{k+1})\ge\tilde v_i(x)$. We then choose $B=F_k\cup F_{k+1}$, which has size $q$ because the two bundles differ by one exchange. Taking $F^-=F_k$ and $F^+=F_{k+1}$ gives both required inequalities. As in \Cref{lem:lottery-to-integral}, deleting $b$ from $B$ gives the lower witness, while deleting $a$ gives the upper witness. The second half is symmetric, with the roles of $F_k$ and $F_{k+1}$ interchanged.

It remains to verify the shortening guarantee when the selected bundle $B$ is full and contains no dummy. On the first half, a full bundle is selected only when $\tilde v_i(x)>v_i(F_k)$. We distinguish the two parts of this half.

Up to the first quarter point, $\tilde v_i(x)$ interpolates between $v_i(F_k)$ and the value prescribed at that quarter point. Since $\tilde v_i(x)>v_i(F_k)$, the quarter-point value must also exceed $v_i(F_k)$. By \Cref{eq:score-exchange-path}, it therefore equals $v_i(F_{k+1})\wedge v_i(F_k\cap F_{k+1})$, giving $\tilde v_i(x)\le v_i(F_k\cap F_{k+1})$. Choose $C=F_k$, obtained from $B$ by deleting $b$. Keeping $C$ unchanged gives the lower bounds, while deleting $a$ from $C$ gives the owner's upper bound:
\[
\begin{aligned}
L_j(C)&\le v_j(F_k)\le\tilde v_j(x)\quad(j\in[n]),\\
U_i(C)&\ge v_i(F_k\setminus\{a\})=v_i(F_k\cap F_{k+1})\ge\tilde v_i(x).
\end{aligned}
\]

From the first quarter point to the midpoint, choose $C=F_{k+1}$, obtained from $B$ by deleting $a$. For every agent $j$, the values at both ends of this interval are at least $v_j(F_{k+1})\wedge v_j(F_k\cap F_{k+1})$, so their linear interpolation is also at least this minimum. Since we may either keep $C$ unchanged or delete $b$ from it, we obtain
\[
L_j(C)\le v_j(F_{k+1})\wedge v_j(F_k\cap F_{k+1})\le\tilde v_j(x)
\quad(j\in[n]),
\]
while keeping $C$ unchanged gives $U_i(C)\ge v_i(F_{k+1})\ge\tilde v_i(x)$. Thus the quarter point marks the switch from shortening to $F_k$ to shortening to $F_{k+1}$. Interchanging $F_k$ with $F_{k+1}$ and $a$ with $b$ verifies the second half.

Every selected bundle and witness lies in $F\cup G$, the pool of each lottery in the edge's interior. At the original endpoints we retain the vertex values and witnesses.

\paragraph{Extending over higher-dimensional faces.}
Proceed in increasing dimension. Consider a face of dimension at least two, whose boundary values have already been defined. View the face as a closed unit ball, using the same identification for every agent. At each point $x$, take each agent's maximum over the boundary points within twice the distance from $x$ to the boundary. Explicitly, set
\[
\tilde v_i(x)=\max\bigl\{\tilde v_i(z):\|z\|=1,\ \|z-x\|\le2(1-\|x\|)\bigr\}.
\]
Use the same boundary region for every agent.

At a boundary point $x$, this region consists only of $x$, so the prescribed boundary value is preserved. As $x$ moves inward along a radius, the region expands until it contains the whole boundary; see \Cref{fig:virtual-face-extension}. The maxima are attained because these regions are nonempty and compact. Small changes in $x$ leave every point of either region close to a point of the other, and near the center the region is already the whole boundary. Uniform continuity of the boundary values therefore makes the extension continuous.

\begin{figure}[htbp]
\centering
\begin{tikzpicture}[font=\small,
  faceboundary/.style={draw=black!45,fill=black!3,line width=.7pt},
  distancecircle/.style={draw=orange!80!black,dashed,line width=.8pt},
  selectedboundary/.style={draw=blue!65!black,line width=1.8pt},
  point/.style={circle,fill=black,inner sep=1.7pt}]
  \begin{scope}
    \node[font=\small\bfseries] at (0,2.35) {On the boundary};
    \draw[faceboundary] (0,0) circle[radius=1];
    \draw[black!25] (0,0) -- (1,0);
    \fill[black!40] (0,0) circle[radius=1pt];
    \node[below=3pt,text=black!60] at (0,0) {$0$};
    \fill[blue!65!black] (1,0) circle[radius=3pt];
    \node[above right=3pt] at (1,0) {$x$};
  \end{scope}
  \begin{scope}[shift={(4.8,0)}]
    \node[font=\small\bfseries] at (0,2.35) {In the interior};
    \draw[faceboundary] (0,0) circle[radius=1];
    \draw[black!25] (0,0) -- (.6,0);
    \draw[distancecircle] (.6,0) circle[radius=.8];
\draw[selectedboundary] (.6,-.8)
      arc[start angle=-53.130102,end angle=53.130102,radius=1];
    \fill[black!40] (0,0) circle[radius=1pt];
    \node[below=3pt,text=black!60] at (0,0) {$0$};
    \node[point,label={[label distance=2pt]below:$x$}] at (.6,0) {};
  \end{scope}
  \begin{scope}[shift={(9.6,0)}]
    \node[font=\small\bfseries] at (0,2.35) {At the center};
    \draw[faceboundary] (0,0) circle[radius=1];
    \draw[distancecircle] (0,0) circle[radius=2];
    \draw[selectedboundary] (0,0) circle[radius=1];
    \node[point,label={[label distance=2pt]below:$x=0$}] at (0,0) {};
  \end{scope}
\end{tikzpicture}
\caption{The dashed circle has center $x$ and radius $2(1-\|x\|)$, which is zero in the first panel. As $x$ moves toward the center, the highlighted part of the boundary expands from a single point to the whole boundary. Each agent's virtual valuation at $x$ is the maximum of her values over the highlighted part.}
\label{fig:virtual-face-extension}
\end{figure}
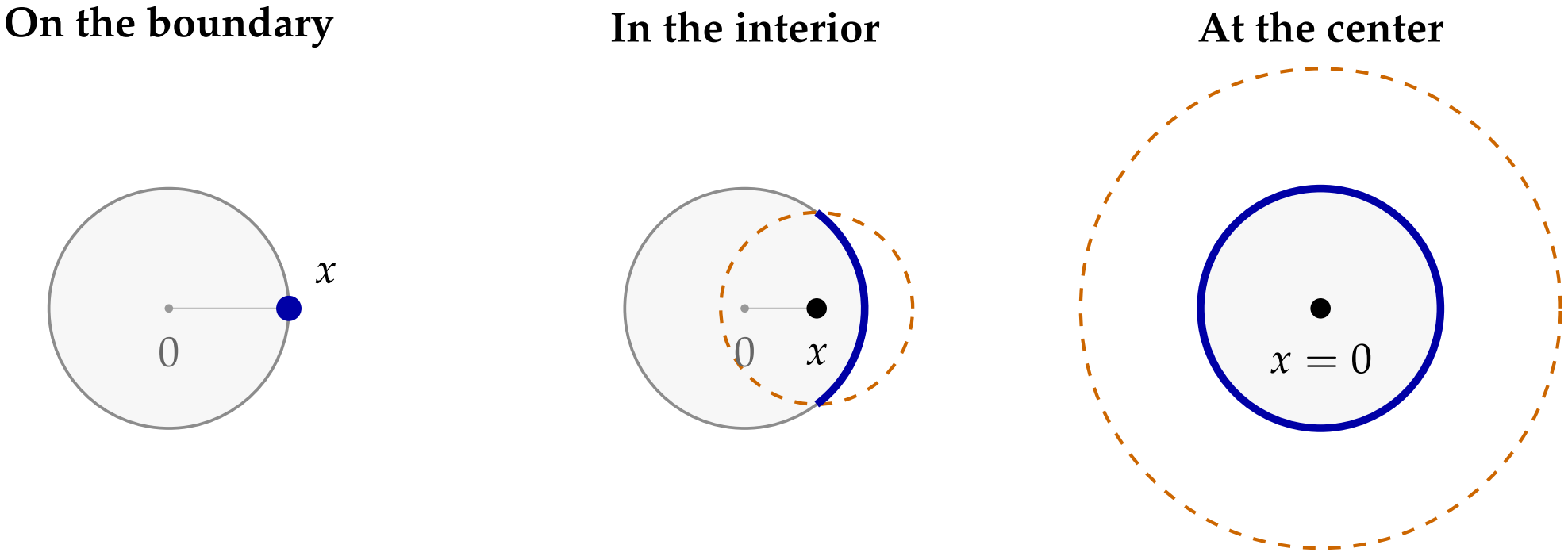

To obtain witnesses at an interior lottery $x$ for owner $i$, choose a boundary point $z$ attaining her maximum. Then
\[
\tilde v_i(z)=\tilde v_i(x),\qquad
\tilde v_j(z)\le\tilde v_j(x)\quad(j\in[n]).
\]
Retain the bundle and witnesses supplied at $z$ for owner $i$. Every lower bound remains valid because the virtual values can only increase, while the owner's upper bound remains valid because her value is unchanged. The same argument preserves the shortening guarantee. Since $x$ is in the interior of this face, its pool contains the pool of every boundary point, so the retained bundles lie in $P(x)$.

Repeating this construction over all faces gives a continuous $\tilde v_i$ on the whole simplex. The extensions agree on shared boundaries, and the witness guarantees hold for every lottery and every owner.
\end{proof}

This construction uses a single placeholder for the possible dummy item in a position's pool. When combining positions, replace each used placeholder by the dummy item in its position's pool; these items are distinct because the pools are disjoint.

\subsection{From an envy-free lottery to a balanced allocation}
\label{subsec:heterogeneous-conversion}

We first show how to turn an envy-free point of the auxiliary complex into the desired allocation. The following lemma uses the bundle guarantees of the virtual valuations and holds for any number of agents.

\begin{lemma}[From an envy-free lottery to a balanced allocation]
\label{lem:heterogeneous-conversion}
Let $n\ge1$ agents have valuations $v_i:2^M\to\R$ on a set $M$ of $m>n$ items. Put $q=\lceil \nicefrac{m}{n}\rceil$ and $d=nq-m$, let $D$ consist of $d$ dummies, and write $\calC=\calC_{n,q-1,1}(M,D)$. Use the virtual valuations $\tilde v_i$ supplied by \Cref{lem:continuous-scores}. For $\xi\in\calC$, write $\xi_s$ for its marginal bundle lottery at position $s$, representing its possible dummy by $\star$. Assign position $i$ to agent $i$.

If there exists $\xi\in\calC$ such that
\[
\tilde v_i(\xi_i)
\ge\tilde v_i(\xi_j)
\qquad(i,j\in[n]),
\]
then there exists a balanced $\EFoneone$ allocation of $M$.
\end{lemma}

\begin{proof}
Fix a point $\xi\in\calC$ satisfying the stated inequalities. Choose compatible partial allocations representing its supported vertices, as permitted by \Cref{def:configuration-complex}. Their pools are pairwise disjoint, and each contains at most one dummy. For each agent $i$, put
\[
\tau_i=\tilde v_i(\xi_i)
=\max_s\tilde v_i(\xi_s).
\]

\paragraph{Choosing partial bundles.}
For each agent $i$, apply \Cref{lem:continuous-scores} to her marginal lottery $\xi_i$ to obtain a bundle $B_i$ and witness subsets $F_i^-,F_i^+\subseteq B_i$ of size $q-1$. For every $i,j$,
\[
v_i(F_j^-)\le \tilde v_i(\xi_j)\le\tau_i
\le v_i(F_i^+).
\]
A short bundle itself supplies both witnesses. Replace any dummy placeholder by the dummy item in that position's pool. The resulting bundles lie in the disjoint pools fixed above, have sizes $q-1$ or $q$, and contain at most one dummy each. This replacement leaves all witness values unchanged.

\paragraph{Completing the allocation.}
We keep each bundle with its chosen owner and continue to write $B_j$ for agent $j$'s bundle as it is modified. At every stage, we preserve
\[
L_i(B_j)\le\tau_i\quad(i,j\in[n]),\qquad
U_j(B_j)\ge\tau_j\quad(j\in[n]).
\]
These inequalities hold for the selected bundles by the witnesses above. They ensure that every observer can reduce another agent's bundle to value at most her threshold, while each owner can retain value at least her threshold, in both cases by deleting at most one item.

First allocate all unused real items. If $\ell$ selected bundles are short, the selected bundles contain $nq-\ell$ augmented items in total, and exactly $\ell$ augmented items remain unused. Append each unused real item to a different short bundle. For a short bundle, the entire bundle was both the lower and upper witness. After appending an item, deleting that item recovers the former bundle and therefore preserves both inequalities. All real items are now allocated; any unused dummies can be left unallocated.

Next remove all dummies from the bundles. Every previous witness becomes either the whole real bundle or that bundle with one real item removed: a deletion of a dummy simply becomes no deletion. Since dummy items do not affect values, both inequalities remain valid. The real bundles are still pairwise disjoint and cover $M$, but their sizes may now be $q$, $q-1$, or $q-2$.

We will repair each bundle of size $q-2$ by transferring one item from a bundle of size $q$. To do this, first observe that every $q$-item bundle $B_j$ can lose a suitable item while preserving the inequalities. If it was already full when selected, it contained no dummy, since it still has $q$ real items. The shortening guarantee in \Cref{eq:score-shortening} provides a subset $C_j$ of size $q-1$ with $L_i(C_j)\le\tau_i$ for every $i$ and $U_j(C_j)\ge\tau_j$. We may therefore transfer the unique item of $B_j\setminus C_j$. Otherwise, $B_j$ became full when we appended a real item to a short bundle containing no dummy. Transferring that appended item restores the selected short bundle, which already satisfied the inequalities.

Conversely, a bundle $B_j$ of size $q-2$ must have been selected as a short augmented bundle containing a dummy and must have received no additional item. Its entire real bundle therefore still supplies both witnesses: $v_i(B_j)\le\tau_i$ for every $i$, and $v_j(B_j)\ge\tau_j$. It can receive any item from another bundle, because deleting the received item recovers $B_j$. Thus the transfer preserves the inequalities for both the donor and the recipient.

Since $m>n(q-1)$, there are more bundles of size $q$ than of size $q-2$. Transfer one suitable item from a distinct $q$-item bundle to each $(q-2)$-item bundle. Every donor and recipient now has size $q-1$. The resulting complete allocation $A$ has $n-d$ bundles of size $q$ and $d$ bundles of size $q-1$, so it is balanced, including when $d=0$. Owners and thresholds have remained fixed, and the preserved inequalities give
\[
U_i(A_i)\ge\tau_i\ge L_i(A_j)\qquad(i,j\in[n]),
\]
which proves $\EFoneone$.
\end{proof}

\subsection{From virtual valuations to position scores}
\label{subsec:heterogeneous-position-scores}

We now aggregate the agents' valuations into one score per position. We use the following classical matrix decomposition.

\begin{lemma}[Birkhoff--von Neumann theorem]
\label{lem:birkhoff-von-neumann}
Every square matrix with nonnegative entries and all row and column sums equal to one is a convex combination of permutation matrices.
\end{lemma}

The next lemma isolates the preference argument of \citet{JojicPaninaZivaljevic2021}, using the adaptation to continuous valuations in \citet{DupreIgarashi2026}. In our application, equalizing the scores guarantees the existence of a point of $\calC$ that is almost envy-free according to the virtual valuations.

\begin{lemma}[Scores for approximate envy-freeness]
\label{lem:almost-envy-free-scores}
Let $Z$ be a topological space of bundles, and consider $n\ge1$ agents with continuous valuations $v_i:Z\to\R$. Let $Y\subseteq Z^n$ be invariant under permutations of coordinates, with the subspace topology. A point $y=(y_1,\ldots,y_n)\in Y$ specifies a bundle $y_s$ at each position $s$.

For every $\varepsilon>0$, there is a continuous map $c^\varepsilon:Y\to\R^n$ that respects position relabeling and satisfies $\sum_{s=1}^n c_s^\varepsilon(y)=n$ for every $y\in Y$, with the following property. If there is a point $y\in Y$ such that
\[
c_1^\varepsilon(y)=\cdots=c_n^\varepsilon(y),
\]
then there is a point $z=(z_1,\ldots,z_n)\in Y$ that, with bundle $z_i$ assigned to agent $i$, satisfies
\[
v_i(z_i)>v_i(z_j)-\varepsilon
\qquad(i,j\in[n]).
\]
\end{lemma}

\begin{proof}
Fix $\varepsilon>0$. We give each agent one unit of weight to distribute among positions whose bundles are within $\varepsilon$ of her favorite. Write $v_i^*(y)=\max_s v_i(y_s)$ and $[a]_+=\max\{a,0\}$, and define
\[
\alpha_{is}^{\varepsilon}(y)=
\frac{[\varepsilon+v_i(y_s)-v_i^*(y)]_+}
{\sum_{s'=1}^n[\varepsilon+v_i(y_{s'})-v_i^*(y)]_+},
\qquad c_s^{\varepsilon}(y)=\sum_{i=1}^n\alpha_{is}^{\varepsilon}(y).
\]
Here $\alpha_{is}^{\varepsilon}(y)$ is agent $i$'s weight on position $s$, and $c_s^\varepsilon(y)$ is the total weight that position receives.

For each agent, a bundle attaining $v_i^*(y)$ contributes $\varepsilon$ to the denominator, so the denominator is at least $\varepsilon$. Thus the weights are well-defined, nonnegative, and sum to one for each agent. The functions $v_i(y_s)$ are continuous in $y$, as is their finite maximum $v_i^*(y)$; hence the weights and scores are continuous. The definition also gives
\[
\alpha_{is}^{\varepsilon}(y)>0
\quad\Longrightarrow\quad
v_i(y_s)>v_i^*(y)-\varepsilon.
\]
Permuting the bundles leaves each agent's maximum and denominator unchanged and permutes her weights in the same way. It therefore permutes the columns of $\alpha^\varepsilon$ and the coordinates of $c^\varepsilon$, as required. Since each of the $n$ agents contributes one unit of weight, the scores sum to $n$.

Now suppose the scores are equal at $y$. Each score must equal one. The matrix $\alpha^\varepsilon(y)$ has one row per agent and one column per position, with nonnegative entries and every row and column summing to one. It is therefore doubly stochastic.

By \Cref{lem:birkhoff-von-neumann}, write $\alpha^\varepsilon(y)$ as a convex combination of permutation matrices, and choose one with coefficient $\beta>0$. For each agent $i$, let $z_i$ be the bundle at the position selected by row $i$ of this permutation matrix. Every position is selected exactly once, so $z=(z_1,\ldots,z_n)$ is a reordering of $y$. Since $Y$ is invariant under coordinate permutations, $z\in Y$.

If row $i$ selects position $s$, then $\alpha_{is}^\varepsilon(y)\ge\beta>0$, and hence $v_i(z_i)>v_i^*(y)-\varepsilon$. Every bundle $z_j$ is a coordinate of $y$, so $v_i^*(y)\ge v_i(z_j)$. Consequently,
\[
v_i(z_i)>v_i^*(y)-\varepsilon
\ge v_i(z_j)-\varepsilon
\qquad(i,j\in[n]),
\]
which proves the claimed pairwise comparisons.
\end{proof}

We now finish the proof of \Cref{thm:heterogeneous-all-m}. Equalization and a limiting argument will give a point of $\calC$ satisfying the comparisons in \Cref{lem:heterogeneous-conversion}.

\begin{proof}[Proof of \Cref{thm:heterogeneous-all-m}]
If $m\le n$, give each agent at most one item; every fairness comparison can retain the empty set. For $m>n$, use the parameters $q,d$, the dummy set $D$, and the $(n-1)$-connected auxiliary complex $\calC=\calC_{n,q-1,1}(M,D)$ fixed at the start of the section.

Recall that $\Delta$ is the probability simplex on the $(q-1)$-item subsets of $M\cup\{\star\}$, and use the virtual valuations $\tilde v_i:\Delta\to\R$ from \Cref{lem:continuous-scores}. The assignment of a marginal lottery $\xi_s$ to a point $\xi\in\calC$ is linear on each face: it averages the bundles at position $s$, with dummies replaced by $\star$, using the probabilities that $\xi$ assigns to the vertices. Define
\[
\mu:\calC\to\Delta^n,\qquad
\mu(\xi)=(\xi_1,\ldots,\xi_n),
\qquad Y=\mu(\calC).
\]
The map $\mu$ is continuous and respects position relabeling. Its image $Y$ is invariant under coordinate permutations and consists of the tuples of marginals associated with points of $\calC$.

For every $\varepsilon>0$, apply \Cref{lem:almost-envy-free-scores} on $Y$ with the agents' virtual valuations $\tilde v_i$. The resulting scores $c^\varepsilon:Y\to\R^n$ give a continuous equivariant map $c^\varepsilon\circ\mu:\calC\to\R^n$. Since $n$ is a prime power and $\calC$ is $(n-1)$-connected, \Cref{lem:equalizing-scores} gives a point of $\calC$ at which these scores are equal. Thus $c^\varepsilon$ has an equalizing point in $Y$.

The conclusion of \Cref{lem:almost-envy-free-scores} supplies a point $z_\varepsilon\in Y$. Choose a point $\xi^\varepsilon\in\calC$ with $\mu(\xi^\varepsilon)=z_\varepsilon$, and denote its marginals by $\xi_s^\varepsilon$. Then
\[
\tilde v_i(\xi_i^\varepsilon)
>\tilde v_i(\xi_j^\varepsilon)-\varepsilon
\qquad(i,j\in[n]).
\]
Since $\calC$ is compact, along a sequence $\varepsilon\downarrow0$ we may pass to a subsequence on which $\xi^\varepsilon\to\xi\in\calC$. Continuity of the marginal maps and the virtual valuations gives
\[
\tilde v_i(\xi_i)
\ge\tilde v_i(\xi_j)
\qquad(i,j\in[n]).
\]
Thus $\xi$ satisfies the inequalities in \Cref{lem:heterogeneous-conversion}, which gives the desired balanced $\EFoneone$ allocation.
\end{proof}

\begin{corollary}[Goods and chores]
\label{cor:heterogeneous-monotone}
For a prime-power number of agents and every number of items, balanced EF1 exists for arbitrary nondecreasing valuations and for arbitrary nonincreasing valuations. More generally, if each agent's valuation is either nondecreasing or nonincreasing, there is a balanced allocation in which every agent satisfies EF1: envy can be eliminated by removing at most one item from the envied bundle when her valuation is nondecreasing, or from her own bundle when it is nonincreasing.
\end{corollary}

\begin{proof}
Apply \Cref{thm:heterogeneous-all-m}. For an agent with a nondecreasing valuation, restore the item removed from her own bundle in each comparison. For an agent with a nonincreasing valuation, restore the item removed from the other bundle. Monotonicity preserves the inequality.
\end{proof}

\section{Envy-Freeness up to Swaps}
\label{sec:exchange}

In many applications of fair division, balancedness is not merely a desirable property (such as a fairness criterion alongside $\EFoneone$). It may be an exogenous restriction on the problem, so that bundles of other sizes have no value or meaning. For example, suppose the items represent $m=nq$ people who must be partitioned into $n$ groups of size $q$ to perform a task requiring exactly $q$ people. The value of a bundle represents how well that task is performed. In this case, bundles of size less than $q$ have no value, as the task cannot be performed. An agent might therefore evaluate only bundles of size $q$, or assign every smaller bundle an arbitrarily low value such as $-\infty$. In such cases, the definition of $\EFoneone$ becomes vacuous: if agent $i$ envies agent $j$, removing one item from $j$'s bundle renders that bundle useless and eliminates the envy.

In such cases, it makes sense to define a fairness notion that compares only bundles of the correct size. Such notions have been considered in the literature \citep{CaragiannisNarang2024,BogomolnaiaEtAl2025,ManchoEtAl2025,EcheniqueEtAl2025}. The most well-studied is called $\swapEF$.

\begin{definition}[Envy-freeness up to $t$ swaps]
Assume that $m=nq$ and every bundle has size $q$. For an integer $t\ge1$, an allocation is $t$-$\swapEF$ if, for every $i,j$ with $v_i(A_i)<v_i(A_j)$, there are sets $X\subseteq A_i$ and $Y\subseteq A_j$, with $1\le |X|=|Y|\le t$, such that
\[
v_i((A_i\setminus X)\cup Y)\ge v_i((A_j\setminus Y)\cup X).
\]
\end{definition}

Although $1$-$\swapEF$ allocations are known to exist under additive valuations, they need not exist for general valuations. The next result gives the exact bundle-size threshold for a universal guarantee under arbitrary valuations.

\exchangethreshold*

\begin{proof}[Proof of \Cref{thm:swap}(i)]
If $q=0$, all bundles are empty and there is no envy. If $1\le q\le t$, exchanging the entire bundles eliminates any envy.

It remains to consider $t<q\le2t$. Fix agents $i,j$ with $v_i(A_i)<v_i(A_j)$, and choose $X\subseteq A_i$ and $Y\subseteq A_j$ of size $\lfloor q/2\rfloor$. Exchanging $X$ and $Y$ gives agents $i$ and $j$ the bundles
\[
(A_i\setminus X)\cup Y
\qquad\text{and}\qquad
(A_j\setminus Y)\cup X,
\]
respectively. Alternatively, starting from the original allocation, exchange $A_i\setminus X$ and $A_j\setminus Y$. These sets have size $\lceil q/2\rceil\le t$, and this exchange gives the same two bundles to the opposite agents. Both exchanges are allowed, so one gives agent $i$ her weakly preferred bundle and eliminates her envy.
\end{proof}

\begin{proof}[Proof of \Cref{thm:swap}(ii)]
Fix $q\ge2t+1$. A simple probabilistic method argument gives a common valuation for which no balanced allocation is $t$-$\swapEF$. We then add a function of bundle size to make the valuation strictly monotone and submodular while preserving every comparison relevant to swaps. The resulting valuation will also be normalized.

\medskip\noindent\textbf{The random valuation.}
Let $M$ be a set of $m=nq$ items. For each set $S\subseteq M$ of size $|S|=q$, choose $\rho(S)$ independently and uniformly from $(0,1)$. Put $\rho(S)=0$ for all other sets, and give every agent the common valuation $\rho$.

\medskip
\begin{claim}[Probability for a fixed allocation]
\label{claim:swap-probability}
There is a constant $\eta>0$, depending only on $q$, such that, under the common valuation $\rho$, every allocation $A=(A_1,\ldots,A_n)$ into $q$-item bundles satisfies
\[
\Pr(A\text{ is }t\text{-}\swapEF)
\le \exp\!\left(-\eta\binom n2\right).
\]
\end{claim}

\begin{proof}
First reveal the values $\rho(A_1),\ldots,\rho(A_n)$. These are distinct with probability one, so we may relabel the agents so that $\rho(A_1)<\cdots<\rho(A_n)$. Keep these values fixed. The values of all other $q$-item sets remain independent and uniformly distributed on $(0,1)$.

For each pair $i<j$, call a $q$-subset $T\subseteq A_i\cup A_j$ \emph{mixed} if it contains items from both bundles. Let $\mathcal E_{\{i,j\}}$ be the event that every mixed $T$ satisfies
\begin{equation}
\label{eq:obstruction}
\begin{aligned}
\rho(T)&<\tfrac12 &&\text{if }|T\cap A_i|>q/2,\\
\rho(T)&>\tfrac12 &&\text{if }|T\cap A_j|>q/2.
\end{aligned}
\end{equation}
This event prevents every allowed swap from eliminating $i$'s envy. Indeed, a swap of $1\le k\le t$ items gives each agent a mixed bundle containing $q-k>q/2$ items from her original bundle. Thus the new bundles $T_i,T_j$ satisfy $\rho(T_i)<1/2<\rho(T_j)$, and agent $i$ still envies agent $j$.

All $q$-subsets of $A_i\cup A_j$, except $A_i$ and $A_j$, are mixed, giving $\binom{2q}{q}-2$ sets. Their values remain independent and uniform on $(0,1)$. The event imposes at most one inequality on each value, satisfied with probability $\nicefrac{1}{2}$; sets split equally between the bundles impose none. Multiplying these probabilities gives
\[
\Pr\!\left(\mathcal E_{\{i,j\}}\mid \rho(A_1),\ldots,\rho(A_n)\right)
\ge \eta:=2^{-(\binom{2q}{q}-2)}>0.
\]

Different agent pairs involve disjoint collections of mixed sets: each mixed set intersects exactly two original bundles, which determine its pair. Their values are independent, so the obstruction events are conditionally independent.

If $A$ is $t$-$\swapEF$, none of the obstruction events can occur. Hence
\[
\Pr\!\left(A\text{ is }t\text{-}\swapEF\mid \rho(A_1),\ldots,\rho(A_n)\right)
\le(1-\eta)^{\binom n2}
\le\exp\!\left(-\eta\binom n2\right).
\]
The bound does not depend on the revealed values, so it also holds unconditionally.
\end{proof}

\medskip\noindent\textbf{Ruling out all balanced allocations.}
There are at most $n^{nq}$ allocations, since each of the $nq$ items can be assigned to one of $n$ agents. By \Cref{claim:swap-probability} and the union bound,
\[
\Pr(\text{some balanced allocation is }t\text{-}\swapEF)
\le \exp\!\left(nq\log n-\eta\binom n2\right)<1
\]
for all sufficiently large $n$: with $q$ and $\eta>0$ fixed, the negative quadratic term dominates $nq\log n$. Thus, for every sufficiently large $n$, some realization of $\rho$ admits no balanced $t$-$\swapEF$ allocation.

\medskip\noindent\textbf{The final valuation.}
Fix such a realization of $\rho$, and define
\[
f(S)=(2m+1)|S|-|S|^2,
\qquad
v(S)=f(S)+\rho(S).
\]
For any two $q$-item sets $S,T$,
\[
v(S)-v(T)=\rho(S)-\rho(T),
\]
since $f$ is constant on sets of the same size. Every allowed swap preserves bundle sizes, so $v$ and $\rho$ give the same comparisons both before and after a swap. Hence no balanced allocation is $t$-$\swapEF$ under the common valuation $v$.

It remains to verify the following properties.
\begin{itemize}
\item \emph{$v$ is normalized.} Both $f$ and $\rho$ vanish on the empty set, so $v(\varnothing)=0$.

\item \emph{$v$ is strictly monotone.} For $S\subseteq M$ and $x\in M\setminus S$,
\[
v(S\cup\{x\})-v(S)>2(m-|S|)-1\ge1,
\]
because $f(S\cup\{x\})-f(S)=2(m-|S|)$ and $\rho$ takes values in $[0,1)$.

\item \emph{$v$ is submodular.} For any $S,T\subseteq M$, put $a=|S\setminus T|$, $b=|T\setminus S|$, and $c=|S\cap T|$. The linear terms cancel because $|S|+|T|=|S\cup T|+|S\cap T|$, so
\[
\begin{aligned}
f(S)+f(T)-f(S\cup T)-f(S\cap T)
&=(a+b+c)^2+c^2-(a+c)^2-(b+c)^2\\
&=2ab.
\end{aligned}
\]
If neither set contains the other, $a,b\ge1$, so this quantity is at least $2$. Since $\rho$ takes values in $[0,1)$,
\[
\rho(S)+\rho(T)-\rho(S\cup T)-\rho(S\cap T)>-2.
\]
Adding the two bounds gives
\[
v(S)+v(T)\ge v(S\cup T)+v(S\cap T).
\]

If one set contains the other, this inequality holds with equality.
\end{itemize}
\end{proof}

\section{Discussion}

The main remaining question is whether balanced $\EFoneone$ allocations always exist for heterogeneous valuations and an arbitrary number of agents. This remains open even for nondecreasing valuations. Interestingly, when $n\mid m$, it suffices to establish balanced EF1 existence for this class, as shown in Appendix~\ref{app:monotone}.

A natural approach would be to combine our recursion for arbitrary numbers of agents with our construction for heterogeneous valuations. With identical valuations, the recursion coordinates the different groups through a common value and postpones the conversion to a deterministic allocation until the end. The heterogeneous construction instead keeps track of a separate comparison threshold for each agent together with an assignment of owners. An allocation that is fair within one group may still leave agents in another group envious of its bundles. Extending the recursive approach would therefore require controlling these comparisons across groups while preserving continuity as the available items change. Our current recording functions do not retain this information.

Finally, the swap result highlights a distinction between EF1 and swap envy-freeness: even for identical strictly monotone submodular valuations, no fixed number of swaps guarantees existence for all common bundle sizes.

\section*{AI Methodology Statement}

All results in this paper were derived through a series of interactions with GPT (primarily 5.6 Sol and 6 Astra at Max effort). The initial interaction which commenced the project was a prompt to the LLM asking it to extend the result of \citet{Dupre2026} to work beyond three agents, which led to the LLM deriving a version of the prime-power, identical valuations proofs. The remaining results were derived through many subsequent interactions with the authors, asking the LLM to generalize its initial results in various ways, to simplify its proofs by considering different topological arguments and fixed-point theorems, and to prove companion theorems, such as generalizing the results to achieving $\swapEF$ rather than $\EFoneone$, which led to the results from \Cref{sec:exchange}. The authors also used GPT and Claude models in order to aid in the writing and polishing of the document.

\printbibliography

\clearpage
\section*{\centering Appendix}
\appendix
\crefalias{section}{appendix}
\section{Proofs of the Topological Lemmas}
\label{sec:topology-proofs}

We prove the three topological statements used in the main text, restating each result before presenting the external tools and its proof. As in the preliminaries, we identify a simplicial complex with its geometric realization when discussing continuous maps.

\subsection{Equalizing scores}

In this subsection, we prove \Cref{lem:equalizing-scores}.

\equalizingscores*

The proof uses the following connectivity form of Volovikov's theorem \citep{Volovikov1996}, also stated in \citet[Section~3.1, proof of Lemma~1]{IgarashiMeunier}.

\begin{proposition}[Volovikov's theorem, connectivity form]
\label{prop:volovikov-connectivity}
Let $p$ be prime, let $r\ge1$ and $d\ge0$ be integers, and put $G=(\mathbb Z/p\mathbb Z)^r$. Suppose $G$ acts continuously on a finite $d$-connected simplicial complex $K$ and on a space $S$ homeomorphic to the sphere $S^d$. If neither $K$ nor $S$ contains a point fixed by every element of $G$, then there is no continuous $G$-equivariant map $K\to S$.
\end{proposition}

The fixed-point hypothesis here is weaker than freeness: an individual nonidentity group element may fix points, provided no point is fixed by the entire group.

\begin{proof}[Proof of \Cref{lem:equalizing-scores}]
Let $c:K\to\R^k$ be the continuous equivariant score map in the lemma. Write $k=p^r$ and identify the $k$ coordinate positions with the elements of $G=(\mathbb Z/p\mathbb Z)^r$. Each translation on $G$ permutes these positions, so $G$ is a subgroup of $S_k$. We restrict the given actions and the equivariance of $c$ to this subgroup. Translations act transitively on the positions: any position can be sent to any other.

Suppose, for a contradiction, that $c(K)$ avoids the diagonal $\{(a,\ldots,a):a\in\R\}$. Its orthogonal complement is
\[
W_k=\left\{z\in\R^k:\sum_{s=1}^k z_s=0\right\}.
\]
Let $\pi:\R^k\to W_k$ be the orthogonal projection, which subtracts the mean of the coordinates. The kernel of $\pi$ is the diagonal, so $\pi(c(x))\ne0$ for every $x\in K$. Projection followed by normalization therefore defines a continuous map
\[
f:K\longrightarrow S(W_k),\qquad
f(x)=\frac{\pi(c(x))}{\|\pi(c(x))\|},
\]
where $S(W_k)$ is the unit sphere in $W_k$. Both projection and normalization commute with coordinate permutations, so $f$ is $G$-equivariant.

We check the fixed-point hypotheses of \Cref{prop:volovikov-connectivity}. If a point $x\in K$ were fixed by every element of $G$, then $c(x)$ would also be fixed by every translation. Transitivity would make all its coordinates equal, contrary to the assumption that $c(K)$ avoids the diagonal. Thus $K$ has no point fixed by all of $G$. Similarly, the only vector in $W_k$ fixed by all translations is zero, so $S(W_k)$ has no such fixed point either.

Finally, $W_k$ has dimension $k-1$, so $S(W_k)$ is a $(k-2)$-sphere. Since $K$ is $(k-2)$-connected, \Cref{prop:volovikov-connectivity} with $d=k-2$ rules out the map $f$. Hence $c(K)$ meets the diagonal, giving a point at which all scores are equal.
\end{proof}

\subsection{Equivariant extension}

In this subsection, we prove \Cref{prop:cellular-extension}.

\equivariantextension*

The proof uses a standard extension argument, adapted to preserve equivariance; see \citet[Lemma~4.7]{Hatcher2002} for the version without a group action.

\begin{proof}[Proof of \Cref{prop:cellular-extension}]
\noindent\textbf{(i) Existence.} Write $G=S_p$. No nonidentity element of $G$ can send a nonempty simplex $F$ of $K$ to itself: it would permute the vertices of $F$ and hence fix their average, contradicting freeness. Thus, after choosing an extension on one simplex, we can use the group action to define it unambiguously on every simplex in its orbit.

Since $L$ is $(h-1)$-connected, it is nonempty. Choose one representative from each orbit of vertices of $K$, assign it any point of $L$, and prescribe the images of the other vertices by equivariance. This gives the required map if $h=0$.

For $1\le r\le h$, suppose a continuous equivariant map has been defined on every simplex of dimension less than $r$. Choose one representative $F$ from each orbit of $r$-simplices. The map is already defined on $\partial F$, an $(r-1)$-sphere, and connectivity of $L$ allows an extension $f_F:F\to L$. For each $\sigma\in G$, define the map on $\sigma F$ by
\[
f(\sigma x)=\sigma f_F(x)\qquad(x\in F).
\]
On the boundary of $\sigma F$, this agrees with the map already defined, by equivariance. Distinct $r$-simplices meet only in lower-dimensional faces, so the extensions agree on their overlaps and glue to a continuous equivariant map. Continuing through dimension $h$ constructs the desired map $K\to L$.

\medskip\noindent\textbf{(ii) Homotopy.} Assume that $L$ is $h$-connected. Apply the construction from part~(i) to $K\times[0,1]$, with the equivariant maps $f_0,f_1$ prescribed on $K\times\{0,1\}$ and with $G$ acting trivially on the interval. Extend over the products $F\times[0,1]$ in increasing dimension $r$ of $F$, starting with $r=0$. For an $r$-dimensional simplex $F$, the product $F\times[0,1]$ is homeomorphic to a closed $(r+1)$-dimensional ball, with boundary
\[
(\partial F\times[0,1])\ \cup\ (F\times\{0,1\}).
\]
The map is already defined on $\partial F\times[0,1]$ by induction and on $F\times\{0,1\}$ by $f_0,f_1$, with agreement where they meet. This boundary is an $r$-sphere, so $h$-connectivity of $L$ supplies an extension for every $r\le h$. Transport the extensions by the group action and glue them as above. The result is the required equivariant homotopy. Taking the product with $[0,1]$ adds one dimension, which explains the additional degree of connectivity.
\end{proof}

\subsection{Pathwise separation}
\label{sec:aak-diffs}

In this subsection, we prove \Cref{lem:pathwise-separation}.

\pathwiseseparation*

We use the following separation result of \citet[Claim~5.4, detailed version]{AAK2026}. It applies to a specific complex $P_p$, whose precise construction is not needed here. Besides the separation property stated below, we use only that $P_p$ is a finite $(p-1)$-dimensional simplicial complex with a free simplicial $S_p$-action.\footnote{The space $P_p$ is constructed in their Section~2.3. Lemma~2.10 and the proof of Lemma~2.28 show that it can be represented as a finite simplicial complex whose simplices are permuted by $S_p$. We rescale both interval coordinates to $[0,1]$, replacing their rectangle by the unit square.}

\begin{proposition}[AAK's rectangle separation result]
\label{prop:aak-rectangle}
For every prime $p$, there is a finite $(p-1)$-dimensional simplicial complex $P_p$ with a free simplicial $S_p$-action having the following property. Let $G_p=S_2$ if $p=2$, and let $G_p=A_p$, the group of even permutations, if $p$ is odd. Suppose
\[
F:P_p\times[0,1]\times[0,1]\longrightarrow\R^p
\]
is continuous and $G_p$-equivariant, with trivial actions on both intervals and coordinate permutations on $\R^p$. Assume that
\[
F_s(y,0,\tau)<0<F_s(y,1,\tau)
\qquad(y\in P_p,\ \tau\in[0,1],\ s\in[p]).
\]
Then the set
\[
Z_F=\{(u,\tau)\in[0,1]^2:F(y,u,\tau)=0
\text{ for some }y\in P_p\}
\]
meets every continuous path from the left side $\{0\}\times[0,1]$ to the right side $\{1\}\times[0,1]$ of the unit square.
\end{proposition}

\begin{proof}[Proof of \Cref{lem:pathwise-separation}]
Since $P_p$ has dimension $p-1$ and a free simplicial $S_p$-action, while $K$ is $(p-2)$-connected, \Cref{prop:cellular-extension} gives a continuous $S_p$-equivariant map
\[
\Phi:P_p\longrightarrow K.
\]

Fix any continuous path
\[
\gamma:[0,1]\longrightarrow J\times[0,1],\qquad
\gamma(\tau)=(j(\tau),t(\tau)),
\]
with $t(0)=0$ and $t(1)=1$. Following its graph coordinate while letting the target value vary independently gives the map
\[
F(y,u,\tau)=T\bigl(\Phi(y),j(\tau),u\bigr),
\qquad (y,u,\tau)\in P_p\times[0,1]^2.
\]
It is continuous and $S_p$-equivariant, hence $G_p$-equivariant, and inherits the required boundary signs from $T$. Thus \Cref{prop:aak-rectangle} applies.

The path in the unit square
\[
\eta(\tau)=(t(\tau),\tau)
\]
joins its left and right sides, so it meets $Z_F$. Consequently there are $\tau_0\in[0,1]$ and $y_0\in P_p$ such that
\[
0=F(y_0,t(\tau_0),\tau_0)
 =T\bigl(\Phi(y_0),j(\tau_0),t(\tau_0)\bigr).
\]
Thus $\gamma(\tau_0)\in Z$. Since $\gamma$ was arbitrary, this proves the required separation.
\end{proof}

\section{Equivalence to Monotone Valuations}
\label{app:monotone}

If balanced $\EFoneone$ allocations of $m$ items to $n$ agents exist for all combinatorial valuations, it certainly implies existence for the subclass of all monotone (non-decreasing) valuations; notice that for the latter, $\EFoneone$ reduces to the simpler criterion of EF1 as removing an item from an envious agent's bundle no longer helps remove envy. In this section, we observe that, surprisingly, the converse holds too when $n\mid m$, making the existence of balanced $\EFoneone$ allocations for arbitrary combinatorial valuations and the existence of balanced EF1 allocations for monotone valuations equivalent. An immediate implication is that, when $n\mid m$, it would suffice for future work to settle the remaining case of non-prime-power number of agents with heterogeneous valuations with the monotonicity restriction. 

\begin{proposition}\label{prop:equivalent-to-monotone}
Fix $n\ge1$ agents and $m\ge0$ items with $n\mid m$. Balanced $\EFoneone$ allocations exist for every profile of arbitrary valuations if and only if balanced EF1 allocations exist for every profile of nondecreasing valuations.
\end{proposition}
\begin{proof}
One direction follows because $\EFoneone$ coincides with EF1 for nondecreasing valuations. Conversely, put $q=\nicefrac{m}{n}$; the case $q\le1$ is immediate. Given arbitrary valuations $v_i$, add a common constant so all values are positive, and define
\[
w_i(S)=\max\bigl(\{v_i(F):F\subseteq S,\ |F|=q-1\}\cup\{0\}\bigr).
\]
These valuations are nondecreasing. By assumption, they admit a balanced EF1 allocation $A$, with $|A_i|=q$ for every $i$. Monotonicity allows each EF1 comparison to delete exactly one item $b\in A_j$, so
\[
\max_{a\in A_i}v_i(A_i-a)=w_i(A_i)\ge w_i(A_j-b)=v_i(A_j-b).
\]
Deleting an item $a$ attaining the maximum and the item $b$ certifies $\EFoneone$ for the original valuations.
\end{proof}

\section{Proofs for Balanced Partitions and Graph Applications}
\label{sec:applications-proofs}

The bounds on value spread follow directly from the identical-valuation
theorem. For the two graph applications, we first record a stronger
conclusion supplied by its construction: before dummy items are removed,
the values obtainable by deleting exactly one item from each part
bracket a common threshold.

\begin{lemma}[Exact deletion before removing dummy items]
\label{lem:applications-exact-deletion}
Let $k,q\ge2$, let $M$ be a set of real items, and let $D$ be a set of fewer than $k$ neutral dummy items, with $|M|+|D|=kq$. For every common valuation $v$ that ignores dummy items, there are a partition $B_1,\ldots,B_k$ of $M\cup D$ and a number $t$ such that $|B_s|=q$, $|B_s\cap D|\le1$, and
\[
\min_{x\in B_s}v(B_s-x)\le t\le\max_{x\in B_s}v(B_s-x)
\qquad(s\in[k]).
\]
\end{lemma}

\begin{proof}
The construction in \Cref{sec:identical-any-n} supplies an equitable $(k,q-1,1)$-compatible lottery for every $k$. Applying \Cref{lem:lottery-to-integral} gives precisely these inequalities on the augmented $q$-item parts, before the final removal of dummy items. Each part contains at most one dummy by the same lemma.
\end{proof}

\subsection{Balanced partitions with bounded value spread}

\applicationdiscrepancy*

\begin{proof}
Apply \Cref{thm:identical-all-n} to $f$. In its balanced partition, each value $f(A_s)$ is within $L$ of every
value obtainable from $A_s$ by deleting at most one item. Hence the common threshold satisfies $|f(A_s)-t|\le L$, proving spread at most $2L$. If $f$ is nondecreasing, every deletion value is at most $f(A_s)$ and at least $f(A_s)-L$, so $t\le f(A_s)\le t+L$. The nonincreasing case follows by applying this argument to $-f$.

For sharpness of the constant two, let $M=\{a,b,c,d\}$. Set $f(\varnothing)=f(M)=0$, give every odd-cardinality set value one, and give a two-element set value two if it contains $a$ and zero otherwise. Each single-item addition joins an odd-cardinality set of value one
to an even-cardinality set of value zero or two, so adding one item
changes $f$ by at most one. Every balanced bipartition consists of complementary pairs, exactly one containing $a$, and has spread two. For sharpness of the monotone constant, take two items with additive values one and zero and partition them into two singletons.
\end{proof}

\subsection{Sharp balanced density partitions}

\applicationdensity*

\begin{proof}
Put $\alpha=(r-1)/r$. If $r=1$ and $s=0$, all parts are singletons and the asserted bound is zero. Otherwise the augmented part size used below is at least two, so \Cref{lem:applications-exact-deletion} applies. For a set $S$ of real vertices, use the valuation $v(S)=|E(G[S])|/(|S|+1)$ and extend it by ignoring dummy items.

First suppose $s=0$. Every part has $r$ real vertices.
Writing $d_S(x)$ for the number of neighbors of $x$ in $S$,
the value after deleting $x\in S$ is
\[
v(S-x)=\frac{|E(G[S])|-d_S(x)}{r}
=\rho(S)-\frac{d_S(x)}r\in[\rho(S)-\alpha,\rho(S)].
\]
The common exact-deletion threshold therefore puts every density in $[t,t+\alpha]$.

Now suppose $s>0$, put $q=r+1$ and $\beta=r/(r+1)$, and add $k-s$ dummy items. Each augmented part has size $q$ and contains at most one dummy, so its real part has size $r$ or $q$. For a $q$-vertex real part, the same calculation gives exact-deletion values in $[\rho(S)-\beta,\rho(S)]$. For an $r$-vertex real part, deleting a real vertex gives $\rho(S)-d_S(x)/r$, and deleting its dummy gives $|E(G[S])|/(r+1)=\rho(S)-\rho(S)/(r+1)$. These all lie in $[\rho(S)-\alpha,\rho(S)]$, since $d_S(x)\le r-1$ and $\rho(S)\le(r-1)/2$. This also holds for $r=1$, when all these values are zero. Consequently the small densities lie in $[t,t+\alpha]$ and the large ones in $[t,t+\beta]$. This proves the bound $\beta$ for every mixed-size case.

It remains to improve the bound when $s=1$ and $r\ge2$.
Set $\varepsilon=1/(2r(r+1))$ and apply
\Cref{lem:applications-exact-deletion} to
$v_\varepsilon(S)=v(S)+\varepsilon|S|$, still counting only real vertices.

We first show that the resulting partition's unperturbed exact-deletion
intervals have a common intersection. Every set remaining after one
deletion has $r-1$ or $r$ real vertices, so its value under $v$ is an
integer multiple of $1/(r(r+1))$.
If the unperturbed intervals had no common intersection, two of them
would be disjoint, with a gap of at least $1/(r(r+1))$.
Under the perturbation, each endpoint increases by an amount between
$\varepsilon(r-1)$ and $\varepsilon r$, so this gap can shrink by at
most $\varepsilon$. Since $\varepsilon<1/(r(r+1))$, the two intervals
would remain disjoint, contradicting the existence of a common
perturbed threshold. Thus the unperturbed intervals contain a common
number $t$.

Suppose this partition's density spread exceeds $\alpha$. There is only one large part $B$. The bounds above show that $B$ must have the maximum density $b$, and some small part $A$ has minimum density $a$. Moreover, $\alpha<b-a\le\beta$. Both densities lie on the grid with step $1/(r(r+1))$, and $\beta-\alpha=1/(r(r+1))$, so $b-a=\beta$. The inequalities $a\ge t$ and $b\le t+\beta$ force $t=a$. Writing $e(A)=|E(G[A])|$ and similarly for $B$, the equality gives $re(B)-(r+1)e(A)=r^2$. Thus $r$ divides $e(A)$, so $a$ is a nonnegative integer and $e(B)=(r+1)a+r$.

If $a\ge1$, the unperturbed lower endpoint for $B$ is $b-\beta=a$: every deletion value is at least $a$, and its interval contains $a$. Its perturbed lower endpoint is therefore $a+\varepsilon r$. A real deletion from $A$ has perturbed value at most $a+\varepsilon(r-1)$. Its dummy deletion has value
\[
\frac{r}{r+1}a+\varepsilon r
=a-\frac{a}{r+1}+\varepsilon r
\le a+\varepsilon(r-1),
\]
because $\varepsilon<a/(r+1)$. The perturbed intervals for $A$ and $B$ are disjoint, a contradiction.

Hence $a=0$. The small part $A$ is edgeless. The large part $B$ has $r$ edges, and deleting some vertex leaves
value zero under $v$, so that vertex is incident to all $r$ edges. Thus $B$ induces the star $K_{1,r}$. Every small-part density lies in $[0,\alpha]$. Transfer a leaf $z$ of this large star to the edgeless small part $A$. The old large part becomes an $r$-vertex star of density $\alpha>0$, and the new large part has density $d_A(z)/(r+1)$. If $d_A(z)\le r-1$, every density is now in $[0,\alpha]$. If $d_A(z)=r$, the new large part is again $K_{1,r}$, and the number of edgeless small parts has decreased by one. Repeat whenever an edgeless small part remains. After at most $k-1$ transfers, either the desired bound holds or every small part has positive density, hence density at least $1/r$. In the latter case the spread is at most $\beta-1/r\le\alpha$. This proves the upper bound in all cases.

For sharpness when $s=0$, or $s=1$ and $r\ge2$, use the star $K_{1,N-1}$. Every part not containing its center has density zero, and a part
containing the center with $h$ vertices has density $1-1/h$. Putting the center in an $r$-part attains $\alpha$, and no balanced partition does better.

For $s\ge2$ and $r\ge2$, use $K_{N-1}$ together with one isolated vertex. If the isolate is in a large part, that part has density $r(r-1)/(2(r+1))$, while another large part lies entirely in the clique and has density $r/2$. All remaining densities lie between these, so the spread is $\beta$. If the isolate is in a small part, the minimum density is $(r-1)(r-2)/(2r)$ and a large clique part has density $r/2$, giving spread $3/2-1/r\ge\beta$. Finally, if $r=1$ and $s>0$, the complete graph $K_N$ has singleton density zero and pair density $\nicefrac{1}{2}$, and both sizes occur. This attains the asserted bound $\beta=1/2$ and completes the proof.
\end{proof}

\subsection{Equal-parameter induced subgraphs}

\begin{proof}[Proof of \Cref{thm:applications-parameters}]
Put $q=\lfloor N/k\rfloor\ge2$ and discard $N-kq$ vertices. The case $k=1$ is immediate by taking any $q-1$ vertices. For $k\ge2$, apply \Cref{lem:applications-exact-deletion} without dummy items to the function $f(S)=P(G[S])$ on the remaining $kq$ vertices. It gives $q$-vertex parts whose exact-deletion intervals intersect. All endpoints are integers, so the intersection contains an integer $t$.

For each part $A_s$ and each $x\in A_s$, the parameter condition gives $P(G[A_s-x])\in\{P(G[A_s])-1,P(G[A_s])\}$. Thus every integer in that part's exact-deletion interval is attained by a deletion, in particular $t$. Delete one vertex attaining $t$ from each part. The remaining sets all have order $q-1$ and parameter value $t$. Exactly $(N-kq)+k\le2k-1$ vertices have been omitted. Independence number, clique number, and chromatic number are integer-valued and satisfy the stated deletion condition.

\end{proof}
For comparison with \citet[Proposition~2.3]{CaroYuster2009},
let $g_P(s)$ denote the number of possible values of $P$ on
$s$-vertex graphs. The deletion condition implies $g_P(s)\le s+1$, by repeatedly deleting vertices down to the empty graph. \citet[Proposition~2.3]{CaroYuster2009} guarantee two disjoint induced $s$-vertex subgraphs with equal $P$ when $N-2s+2>g_P(s)$. Taking $s=\lfloor N/3\rfloor$ satisfies this condition: writing $N=3s+j$ with $j\in\{0,1,2\}$ gives $N-2s+2=s+j+2>s+1$. This is a comparison to their generic bound; their paper also gives stronger parameter-specific conclusions, including a near-half-order bound for matching number.
\end{document}